%% file: main.tex
\documentclass[11pt]{article}
\usepackage[T1]{fontenc}
\usepackage{iftex}
\ifPDFTeX\usepackage[utf8]{inputenc}\fi
\usepackage{lmodern,microtype}
\usepackage[margin=1in]{geometry}
\usepackage{amsmath,amssymb,mathtools}
\usepackage{booktabs,longtable,array}
\usepackage{graphicx,float,enumitem}
\floatstyle{ruled}
\newfloat{algorithm}{tbp}{loa}
\floatname{algorithm}{Algorithm}
\floatstyle{plain}
\usepackage{hyperref,xurl}
\hypersetup{hidelinks,pdfauthor={Naoki Shibata},pdftitle={Vulformer: Memory-Adaptive LLM Inference through Joint Buffer Resizing and CPU--GPU Execution}}
\makeatletter
\newcommand{\subsubsubsection}{\@startsection{paragraph}{4}{\z@}{2.2ex plus .5ex minus .2ex}{.8ex plus .2ex}{\normalfont\normalsize\bfseries}}
\makeatother
\title{Vulformer: Memory-Adaptive LLM Inference through Joint Buffer Resizing and CPU--GPU Execution}
\author{Naoki Shibata\\Proof of Search K.K.}
\date{Revised preprint draft: December 27, 2026}
\begin{document}
\maketitle
\begin{center}
\small\textbf{Preprint; not peer reviewed (revision 62).}
\end{center}

\begin{abstract}
Large language model (LLM) inference on commodity GPUs requires efficient allocation of limited video memory (VRAM) between key--value (KV) caches and computational workspaces, whose relative demands change during inference. Existing approaches to dynamic GPU memory reconfiguration include virtual memory management (VMM) and physical relocation of individually managed pages. We propose a memory-adaptive inference architecture that dynamically resizes both KV caches and computational workspaces by physically relocating variable-sized contiguous buffers without relying on application-controlled VMM or requiring the buffers to be organized into pages. This allows execution width to adapt to changing memory availability. By protecting memory regions and capacity required by outstanding execution rights, the proposed architecture also enables buffer reconfiguration while independent inference continues. When GPU memory is insufficient, individual layers' KV caches can be demoted to host memory, where the CPU performs the corresponding attention computations. To maintain GPU utilization during CPU attention, the architecture supports out-of-order layer execution across independent requests. We implement these techniques in Vulformer, a Vulkan-based inference engine, and evaluate them on GPUs from two different vendors. Experiments demonstrate dynamic redistribution of VRAM between workspaces and KV caches, successful execution of individual requests whose KV caches exceed available GPU memory capacity, and continued GPU execution during CPU attention. In a matched two-GPU workload, concurrent buffer maintenance reduces total execution time by 22.6\% relative to globally synchronized maintenance.
\end{abstract}

\input{sections/introduction.tex}
\input{sections/related_work.tex}
\input{sections/design.tex}

\input{sections/implementation.tex}
\input{sections/evaluation.tex}
\input{sections/discussion.tex}

\section{Conclusion}\label{sec:conclusion}
We presented three complementary technical contributions for memory-adaptive inference on commodity hardware. Pageless buffer relocation (C1) enables joint resizing of individual contiguous KV and computational workspace buffers within a shared byte-range inventory, preserving the layout of valid contents as their capacity and location change. Canonical placement (C1.1) selects consistent targets independently of existing movable locations and source tiers, and Vulkan command reuse (C1.2) separates compatible recorded compute commands from current operand locations. Concurrent buffer maintenance (C2) realizes joint changes in GPU buffer capacity, placement and CPU/GPU residency, allowing inference to continue through host attention when GPU capacity is insufficient. It establishes and retains a movement plan that protects the storage and capacity required by outstanding execution rights, including authorized work not yet submitted, and moves eligible buffers when the planner finds a feasible layout and obtains the required authorization. Device-local workspace transitions, tier changes and growth of mapped host storage extend this contract. Out-of-order layer execution (C3) forms compatible cohorts, allows independent cohorts to pass CPU-attention dependencies, regroups completed CPU results and reserves layer-specific resources for their continuations. The execution grants shared by C2 and C3 connect maintenance to ongoing inference, including when buffer locations and execution width change. Together these mechanisms reconfigure storage and execution without application-controlled virtual memory remapping or requiring users to predict a suitable allocation in advance.

The evaluation establishes actual reconfiguration and continued inference under the tested conditions. For pageless buffer relocation (C1), physical ranges released from workspace subsequently hold KV; automatic width completes more mixed tasks than fixed 512-row prefill. Demanding approximately 4-GB replays take 81--110 ms from planning to copy completion with host-assisted cycle cutting. The canonical tier planner (C1.1) chooses the same target in 384 source-state variations. Two fixtures on the RTX 5060 Ti, using F32 and Q10 KV respectively, confirm compatible compute-recording reuse after workspace relocation (C1.2). For concurrent buffer maintenance (C2), two single requests finish through host residency even when their valid KV caches cannot fit on the GPU, three identified ordinary-scope GPU copy operations take 1.12--8.91 ms, and directed two-device tests show progress before older authorized downstream work retires. In one matched two-device workload (two paired runs, 64-row ceiling), ordinary concurrent maintenance completes the same work in 22.6\% less elapsed time than forced full drain, although per-request maximum delivery intervals are not improved. Global repair remains necessary for some layouts, and earlier full-scope events show that waiting for outstanding work can dominate physical copy costs. For out-of-order layer execution (C3), calibrated GPU traces establish peer progress during CPU attention. The selective versus uniform CPU-layer placement controls use the same out-of-order scheduler in both arms and differ in realized concurrency; they do not isolate a scheduling speedup.

The mechanisms together demonstrate a practical alternative to fixed memory configurations on resource-constrained hardware. A subsequent Vulkan implementation uses the compressed interval planner of our companion study~\cite{shibata-interval-relocation} to execute the same kind of protected layout changes (Appendix~\ref{app:copy-details}). This integration illustrates how the copy algorithm can change while the inference engine retains control of placement, authorization and publication. The effect of this change on end-to-end serving performance remains to be measured. Broader matched comparisons, isolates of migration-churn reduction and out-of-order scheduling speedup, and performance-model-based selection of width, placement and admission are directions for further work.

\section*{Acknowledgments}
OpenAI's ChatGPT was used extensively to draft and revise the text throughout this manuscript. OpenAI's Codex was used to assist in software implementation and experimental evaluation. The research objectives and technical design were directed by the author, who takes full responsibility for the contents of this paper.

\clearpage
\appendix
\input{sections/appendix_copy.tex}
\input{sections/appendix_packing.tex}
\input{sections/appendix_repair.tex}
\input{sections/appendix_execution.tex}

\clearpage
\input{sections/references.tex}
\end{document}

%% file: sections/introduction.tex
\section{Introduction}\label{sec:introduction}

The increasing availability of open-weight large language models (LLMs) has created growing demand for inference systems capable of operating on a wide range of computing platforms, from large-scale data centers to personal computers equipped with commodity graphics processing units (GPUs). In large-scale inference services, a principal objective is to reduce the computational cost per request by maximizing serving throughput while satisfying prescribed latency requirements, and hardware resources can be provisioned according to the anticipated workload~\cite{ref2,distserve}. In contrast, users of commodity computing hardware typically seek to execute their preferred models using the hardware already available to them~\cite{ref5,ref6}. Limited video memory (VRAM) capacity can restrict not only the number of requests processed concurrently but also the context length achievable for an individual request. An important objective in this setting is therefore to make effective use of the available hardware as workloads change, without requiring users to estimate memory demand and repeatedly adjust inference parameters.

One of the major challenges is managing the memory required to store the attention key and value vectors generated during inference, collectively referred to as the key--value (KV) cache. Prompt processing (\emph{prefill}) populates this cache, and subsequent token generation (\emph{decode}) reads and extends it~\cite{d2l-kv}. Paged KV management reduces memory reservation waste by allowing KV caches to grow through the allocation of additional pages without moving their existing contents~\cite{ref2}. Virtual memory management (VMM) provides an alternative that preserves contiguous virtual addresses while dynamically allocating physical memory~\cite{vattention}. However, KV caches also compete for GPU memory with computational workspaces (temporary buffers holding intermediate values and other calculation data), particularly when processing many input tokens simultaneously during prefill. Permanently reserving large workspaces can substantially restrict the achievable context length on commodity GPUs, whereas permanently reserving small workspaces can limit inference performance. Recent studies have investigated elastic memory allocation using VMM~\cite{ellm,elastic-kv,trtllm-kvcm2} and heterogeneous execution across the host central processing unit (CPU) and GPU to accommodate KV caches beyond GPU memory capacity~\cite{ref23,apex}. SGLang's recent Unified Memory architecture also enables sub-pools of different types of inference state to be dynamically resized and relocated through physical copying~\cite{sglang-unified-design,sglang-arena202611}. Its relocation mechanism exploits the freedom to rearrange individual pages within each sub-pool. For example, when repositioning an intermediate sub-pool, it leaves live pages already within the new boundaries at their existing locations~\cite{sglang-floatband-code}. This approach also synchronizes page movement with in-flight GPU forwards. However, the documented movable arena excludes captured computational workspaces, and its protection rules are based on page users rather than the changing execution layouts of independently advancing CPU--GPU traversals. This raises the question of whether physical relocation can be employed more generally to dynamically resize individual inference buffers, including those that are not organized into pages, while maintaining efficient heterogeneous execution.

We propose an inference architecture that redistributes GPU memory between KV caches and computational workspaces as execution width changes, while preserving the resources promised to ongoing inference. For example, reducing the number of token rows processed together can release workspace for a growing cache. A currently idle range may still be needed by an authorized operation waiting for a CPU result. The engine must therefore decide which ranges it can reuse from the execution rights it has granted.

Three mechanisms implement this design. Pageless buffer relocation (C1) manages each variable-sized buffer as a contiguous range at the application level. Concurrent buffer maintenance (C2) uses outstanding execution rights to determine which ranges must stay fixed and when a new layout can take effect. Out-of-order layer execution (C3) uses the same resource information to advance ready requests while others wait for CPU attention. Concurrent maintenance also applies to entirely GPU-resident KV, and out-of-order execution can operate with a fixed layout.

\begin{description}[leftmargin=1em,labelsep=.5em,style=nextline,font=\normalfont\bfseries]
\item[C1. Pageless Buffer Relocation (Section~\ref{sec:vra}).] Unlike page-based relocation mechanisms, the proposed method directly manages individual variable-sized contiguous buffers and preserves their internal data layout during relocation. Whenever a buffer needs to grow or shrink, the planner considers a new layout of the entire managed GPU memory space, including KV caches and non-paged computational workspaces, while keeping protected ranges fixed. This enables workspace capacity and execution width (the number of token rows that can be processed together) to adapt to changing KV demand without relying on application-controlled VMM. The system realizes the new layout by physical copying, using otherwise available device ranges and temporary host storage to control movement costs under memory pressure. The general algorithmic problem of in-place interval relocation is studied separately~\cite{shibata-interval-relocation}; C1 concerns the inference-specific storage and capacity-reconfiguration mechanism.
\begin{description}[leftmargin=1.3em,labelsep=.4em,style=nextline,font=\normalfont\bfseries]
\item[C1.1. Canonical Placement (Section~\ref{sec:canonical-placement}).] The CPU/GPU residency and relative layout of movable buffers are determined jointly from logical demand and available resources, not from their current placement. A completed migration therefore does not itself change the desired configuration; this controls repeated promotion (moving KV from host to GPU memory) and demotion (the reverse).
\item[C1.2. Vulkan Command Reuse (Section~\ref{sec:command-reuse}).] By passing operand addresses and applicable lengths as GPU-kernel arguments, the proposed method separates compatible recorded compute sequences from the buffers' current locations. Vulkan secondary command buffers store reusable portions of a command sequence that can be invoked from a separately prepared primary command buffer. This makes it possible to retain compatible computations after relocation rather than repeatedly recording them.
\end{description}
\item[C2. Concurrent Buffer Maintenance (Section~\ref{sec:scoped-repair}).] When the required buffers cannot all fit in VRAM, the engine can continue inference by demoting the KV caches of selected layers of individual requests to host memory and performing their attention on the CPU. A common placement decision determines the capacities and locations of the GPU buffers together with the destination tiers of the KV caches. To implement that decision while inference is running, the planner accounts for both submitted operations and authorized future work. It estimates a layout, closes conflicting admissions to establish a definitive plan, retains the plan and obtains the required resources, then transfers and relocates the affected data before publishing the new layout. If the definitive plan cannot be established, those admissions can reopen. When a feasible local plan is found and secured, independent inference can continue. The same procedure also supports resizing and relocation within GPU memory without demotion.
\item[C3. Out-of-Order Layer Execution (Section~\ref{sec:wave}).] When different requests have CPU-resident KV at different layers, waiting for all CPU results together can leave the GPU idle despite other requests being ready. We form execution groups (cohorts) of compatible token work, allow ready cohorts to overtake cohorts waiting for CPU attention, and combine compatible completed CPU results into new physical groups at their destination layers. Layer-specific reservations secure the capacity required by authorized continuations without necessarily assigning their physical slots in advance. A completed CPU result can acquire an available compatible slot or wait for a deferred grant without blocking other ready work. The reservations also identify the resources that C2 must preserve.
\end{description}

The three contributions have different purposes: C1 provides a flexible storage representation and placement mechanism, C2 realizes safe changes of the storage and execution configuration, and C3 schedules inference around heterogeneous computation dependencies. Canonical placement (C1.1) and Vulkan command reuse (C1.2) are supporting techniques for C1. The shared execution grants connect maintenance and execution.

We implement the proposed architecture in a C++ inference engine named \emph{Vulformer}, using Vulkan for cross-vendor GPU execution, and evaluate it on Intel Arc A770 and NVIDIA GeForce RTX 5060 Ti GPUs, each equipped with 16 GB of VRAM. For pageless buffer relocation (C1), service traces identify workspace byte ranges subsequently occupied by KV. Automatic execution-width adjustment completes 24/24 mixed tasks under a 12,288-MiB managed budget, compared with 20/24 using a fixed width of 512 token rows during prefill. The canonical tier planner returns the same target in 384 source-state variations (C1.1); two fixtures (32-bit floating-point and Q10 quantized KV) on a physical RTX 5060 Ti confirm correct reuse of the same compatible secondary recording after its workspace operand moves (C1.2). For concurrent buffer maintenance (C2), two individual requests whose valid KV caches exceed available GPU capacity complete through host residency under a 6,144-MiB managed budget. Three identified ordinary-scope GPU copy operations take 1.12--8.91 ms. One matched two-device workload (two paired runs with a 64-row ceiling) completes in 22.6\% less elapsed time using concurrent maintenance instead of forced full drain (waiting for all authorized work before maintenance). Directed tests observe device-local workspace publication and successor progress before authorized downstream work retires. Calibrated execution traces confirm that independent GPU computations proceed while other requests await CPU attention (C3). The selective and uniform CPU-layer placement controls further characterize responsiveness under different placement policies, without isolating the scheduling effect of C3. These results characterize both the benefits and costs of reconfiguring inference on existing hardware without requiring users to determine a suitable memory configuration in advance.

%% file: sections/related_work.tex
\section{Background and Related Work}\label{sec:related}

The final length of a generated response is generally unknown when a request arrives. Allocating physical memory for a contiguous KV array at its maximum possible length can leave substantial capacity unused; allocating less can require copying existing entries when the array grows. Independently growing and finishing requests also leave differently sized free gaps. This is a problem of how capacity is acquired and managed, not an inherent defect of contiguous addressing. Established solutions include application-level paged KV and low-level virtual memory management (VMM), which accommodate growth through different allocation and address-translation mechanisms~\cite{ref2,vattention}.

GPU command reuse adds a second requirement. The host central processing unit (CPU) prepares commands specifying computations, resource bindings, transfers and synchronization. Vulkan stores them in a command buffer that can be submitted repeatedly when its validity and synchronization requirements are satisfied~\cite{vulkan-spec}; retaining commands for later execution is conceptually similar to OpenGL display lists~\cite{opengl-lists}. CUDA Graphs likewise separate the definition of operations and dependencies from repeated execution~\cite{cuda-graphs}. We use \emph{replay} for executing recorded GPU work without rebuilding the corresponding recording on the CPU. This reduces preparation overhead, not the numerical computations themselves, and differs from reusing cached KV values. Buffer contents can change while recorded addresses remain valid, whereas changing an embedded address or launch property can require an update or a new recording~\cite{cuda-graphs}. Memory management must therefore satisfy both capacity demand and the recording's fixed execution assumptions.

Paged KV divides a request's logical token sequence into fixed-token-count blocks. A per-request \emph{block table} maps them to storage blocks, and attention locates each token through its block and within-block offset. This indirection buys more than reduced reservation waste: another block extends a history without moving its earlier entries, scattered free blocks remain usable, and requests can share prefix blocks until copy-on-write separates their updates~\cite{ref2}. A contiguous array cannot generally obtain these properties merely by changing its allocator; extending it may copy its valid prefix, and independent branches need an additional sharing mechanism. Pages thus provide useful units of allocation, ownership and sharing, not just lookup overhead. They can also support command reuse: recorded pointers name stable KV-pool and metadata buffers, while page assignments and lengths change inside those buffers. FlashInfer uses a preallocated workspace for dynamically updated scheduling metadata while choosing compatible CUDA Graphs~\cite{flashinfer}. Paging does not make every launch shape compatible, but it avoids changing recorded pointers merely because a request acquires another block. The trade-off is the runtime's mapping maintenance and an attention interface that follows those mappings.

VMM instead separates the virtual addresses visible to a kernel from the physical backing that supplies their bytes. An application can reserve a large contiguous virtual range without allocating all of its backing immediately, then map separately allocated backing into that range as demand grows. Hardware address translation maintains contiguous kernel-visible addresses even when the backing is not adjacent; vAttention applies this approach to KV~\cite{vattention}. Growth within the reserved range need not change the array address used by recorded commands, although other execution assumptions must still remain compatible. Application-controlled VMM mappings and application-level KV block tables are different layers, and both approaches use hardware virtual memory. VMM availability, mapping granularity and cost depend on the platform. The following four comparisons therefore examine the managed objects, growth/movement mechanism and execution interface, including whether temporary calculation storage participates in capacity management.

\subsection{SGLang Unified Memory Pool}\label{sec:related-sglang}
\paragraph{Motivation and storage organization.}
Hybrid language models combine attention layers that retain their entire histories, sliding-window layers that retain only recent tokens, and recurrent layers that maintain a fixed-size state for each active request. Their capacity requirements respond differently to context length and the number of concurrent requests. If each state type has a separately sized GPU memory pool, the exhaustion of one pool can limit service even when another has room. SGLang's Unified Memory addresses this problem by allowing state pools to expand and contract within one common byte arena~\cite{sglang-arena202611}.

The architecture retains two levels of allocation. Each sub-pool occupies a contiguous range of the arena and serves a particular class of state. Within an attention sub-pool, entries group the relevant layers' data for one token, and a page holds multiple such entries. Recurrent state uses per-request slots. Each sub-pool has its own fixed allocation geometry, so a state slot need not have the same byte size as an attention page. In the documented layout, the outer sub-pools grow inward from opposite ends of the arena; intermediate sub-pools can be repositioned between them. Consequently, a free page within one pool is immediately available to that pool but is not necessarily available to enlarge its neighbor.

\paragraph{Reallocation of capacity among sub-pools.}
To transfer capacity between these different allocation geometries, SGLang uses physical copies in addition to page allocation. The capacity planner first attempts to satisfy new demand without movement, then considers compaction of the outer sub-pools, and finally considers repositioning the intermediate sub-pools. The outer sub-pools can consolidate capacity by copying occupied boundary pages into interior holes. Intermediate sub-pools likewise retain allocation units: a new span is selected, occupied pages already within that span retain their physical locations, and occupied pages outside it move to available page locations inside it. The implementation of this operation is documented directly in the source~\cite{sglang-floatband-code}; the example in the architecture description illustrates moving a single window page to release a boundary region~\cite{sglang-arena202611}. Thus even repositioning an intermediate sub-pool does not require preserving the relative physical offsets of its pages. For a disjoint destination span all live pages must move, but their physical order is still not a semantic requirement. Feasibility is evaluated on host-side metadata before constructing the executable movement plan, accounting for fixed regions and outstanding transfers~\cite{sglang-unified-design}. The purpose of compaction is to make capacity interchangeable across sub-pools while retaining page- or slot-based allocation.

\paragraph{Safe movement and recorded execution.}
The implementation also coordinates movement with outstanding GPU work. It tracks previous reads and writes, orders copying after conflicting writes, and can defer reuse of an old source until its existing readers have finished. Opportunistic maintenance avoids waiting for unfinished writers. These mechanisms allow page relocation during service rather than requiring a common stop before every move~\cite{sglang-unified-design}. Its opportunistic flush operates at overlap-scheduler processing points or idle, with a bounded number of moves and no wait for an unretired writer; it stops at such a writer or a fixed page. When an allocation requires wider rearrangement, urgent recovery settles pending forward batches across the bands, attempts a layout retaining network-held pages, and may wait for additional conflicting transfers before realizing a new layout. These stream-ordering operations are not necessarily a blocking host-side service drain. A request stores virtual token IDs that can remain unchanged as its pages move. The runtime resolves them to new physical IDs when preparing execution, rather than requiring the attention kernel itself to perform this virtual-to-physical ID conversion. Graph integration updates the location metadata before reuse~\cite{sglang-unified-design}. This is software-level identification within an arena, distinct from mapping independently allocated physical memory into a contiguous virtual address range using VMM.

\paragraph{Distinction from the proposed architecture.}
The fundamental difference is the unit of allocation and the layout invariant maintained during movement. SGLang resizes and relocates sub-pools of fixed-size pages or slots; it can change the physical arrangement of those units while preserving their logical identity. In C1, each stored layer of a request has contiguous KV arrays, and computational workspaces are themselves independently sized and relocatable regions in the same managed byte inventory. Relocating such a buffer preserves the relative byte offsets of its valid contents, rather than relying on an internal page or slot mapping. This permits the same allocation and relocation interface for non-paged buffers, without requiring them to be partitioned into a class-specific fixed-size allocation geometry. In the documented SGLang design, captured workspace and request-table storage are budgeted separately from the movable arena~\cite{sglang-arena202611,sglang-unified-design}. Our architecture can instead allocate newly required workspace capacity from memory previously occupied by KV, and return it to KV when the workspace is no longer needed. Workspace capacity, prefill width and the destination tier of individual layer KV caches are selected within a common capacity decision; host-resident KV is served by CPU attention rather than requiring it to be restored to the GPU for that operation. C3 then uses the readiness of layer operations to schedule the resulting heterogeneous computation. Both architectures use physical movement and synchronization. Their synchronization contracts also differ: SGLang can copy a page while earlier readers retain its original location, then defer reuse of the source. It coordinates schedule-stream writes with forward read-end events and page-use records. C2 instead selects a protected set from the live execution rights granted by the scheduler, including not-yet-submitted layer operations, parked GPU intermediates and CPU return paths. An eligible local plan can therefore retain entire buffers and their authorized users unchanged while rearranging the remaining objects. For width-only changes, the per-device last-use protocol can rebind shared workspace on an upstream GPU before an old traversal finishes downstream (Section~\ref{sec:local-width-transition}). This is a different unit of scheduling and capacity commitment, not an assertion that SGLang cannot move pages without pausing service.

These designs make different trade-offs. SGLang preserves the ability to extend an individual KV cache by acquiring pages without moving the earlier entries. Moreover, because physical page order is immaterial, repositioning a sub-pool can leave its overlapping live pages in place, reducing movement relative to copying the entire region. The page abstraction also supports block-level sharing. In our design, growth that requires a new buffer location may instead entail copying the valid contents with their relative offsets intact. This permits common management of independently resizable, non-paged buffers, but may move more data. Uninitialized spare capacity need not be copied, and buffers whose locations and capacities need not change can remain in place. A more general resizing interface is thus obtained at the cost of a different movement problem and its synchronization requirements. The kernel-facing representation also differs: our arrays use a current starting address and stride, whereas a paged execution interface needs page or slot location metadata. The finer allocation unit and independent old-page retention in SGLang can reduce copying and defer reuse without stopping readers; the fixed-range constraints of C2 can prevent an otherwise possible contiguous placement, and its wider fallback may be necessary. Conversely, C2 couples the decision to change workspace geometry or attention device with the outstanding layer continuations, rather than restricting reconfiguration to sub-pools of inference state. Neither the absence of page IDs nor relocation alone establishes a performance advantage. The comparison concerns the documented Unified Memory mechanism; its November 2026 description targets hybrid models and lists full-attention-only support as future work~\cite{sglang-arena202611}. It does not imply that all SGLang execution paths have the same restrictions.

\subsection{vToken}\label{sec:related-vtoken}
vToken addresses holes created when token-eviction policies discard individual KV entries but leave their pages partly occupied. It keeps PagedAttention, adds logical-token tracking and repacks surviving entries to release blocks. Mutable slot mappings preserve graph replay while KV tensors and captured input buffers remain stable~\cite{vtoken}. Shared-prefix blocks are conservatively excluded from relocation in the reported implementation. The movement preserves retained KV; a separate policy decides which tokens to discard.

Our design reorganizes contiguous regions for growth and joint KV/workspace demand even when no history token is discarded. It changes array starting addresses rather than preserving a KV block interface through token/slot mappings. Conversely, ordinary contiguous addressing does not provide vToken's arbitrary token-liveness abstraction: supporting such eviction would need an additional logical-position contract. The two approaches share a concern with safe relocation and replay but solve different reclamation problems. vToken is therefore a direct precedent for relocation-compatible execution, not an implementation of the same pageless buffer relocation contract.

\subsection{NVIDIA Transformer Engine}\label{sec:related-te}
The Transformer Engine 2.15.0 Gemma tutorial combines non-paged KV with CUDA Graphs. Its wrapper preallocates buffers, fixes configured execution bounds and retains operand addresses across invocations~\cite{te-gemma}. Sequence progress within those bounds does not itself change the backing allocations. This example establishes that non-paged KV and recorded execution can already be used together.

Our design addresses the next constraint: the starting addresses and capacities of contiguous inference buffers may change while the service is running. Kernels receive current addresses through execution arguments, so an otherwise compatible compute recording need not fix the current layout. The difference is thus between replay over fixed buffers and replay across admissible buffer relocation, not between using and not using CUDA Graphs. Changes to recorded kernels, launch dimensions or fixed bindings can still require another recording. The comparison is limited to the documented example; it is not a statement that the whole Transformer Engine library cannot be combined with a different memory manager.

\subsection{eLLM}\label{sec:related-ellm}
eLLM directly addresses joint management of KV and activation memory. It introduces specialized virtual tensors for both, including variable-size activation segments, and redistributes physical chunks between their pools through VMM mappings. Its design also includes CPU buffering and phase-dependent scheduling~\cite{ellm}. It is therefore a direct precedent for treating temporary calculation storage and persistent KV as competing consumers of shared capacity; that objective is not new to our architecture.

The distinction is how that shared capacity is exposed to execution. eLLM manages tensor backing through VMM; our design explicitly relocates application-visible KV and workspace regions, then supplies their changed origins through protected execution arguments. In our architecture, common lifetime and recording-compatibility rules cover both buffer classes. The eLLM paper does not specify a command-reuse boundary for changing operand origins, so this comparison is not a claim that eLLM cannot replay GPU work. Our contribution concerns the joint region-management and execution interface, rather than the existence of variable-size temporary storage alone.

\begin{table}[htbp]
\centering\small
\caption{Close precedents and the proposed memory--execution interface. Rows describe inspected mechanisms, not inherent limits on extensibility.}\label{tab:closest-precedents}
\begin{tabular}{>{\raggedright\arraybackslash}p{0.18\linewidth}>{\raggedright\arraybackslash}p{0.23\linewidth}>{\raggedright\arraybackslash}p{0.23\linewidth}>{\raggedright\arraybackslash}p{0.24\linewidth}}
\toprule
Approach & Managed storage & Replay boundary & Relation to our design \\
\midrule
SGLang unified pool~\cite{sglang-arena202611,sglang-unified-design} & Resizable contiguous sub-pools of KV pages and state slots & Software ID resolution and refreshed location metadata & Rearranges pages within sub-pools; captured workspace outside movable arena \\
vToken~\cite{vtoken} & Surviving token slots in KV blocks & Stable tensors; mutable token/slot mappings & Reclaims token-eviction holes rather than growing heterogeneous regions \\
Transformer Engine example~\cite{te-gemma} & Preallocated non-paged buffers & Fixed operand addresses within configured bounds & Does not demonstrate relocation of the backing buffers \\
eLLM~\cite{ellm} & KV and activation virtual tensors sharing physical capacity & VMM-backed tensors; changed-origin replay protocol not specified & Direct joint-capacity precedent; uses mappings rather than copied region relocation \\
TensorRT-LLM~\cite{trtllm-kvcm2,trtllm-workspace} & Elastic state pools; eager workspace reclamation & Stable virtual pool addresses; graph workspace unchanged by reclamation & Uses VMM for elastic pools; different joint-resizing interface \\
Our architecture & Individually resizable contiguous KV and non-paged workspaces & Current addresses in arguments; compatible compute retained & Preserves internal data layout while changing buffer location and capacity \\
\bottomrule
\end{tabular}
\end{table}

\subsection{TensorRT-LLM elastic pools and workspace reclamation}\label{sec:related-trtllm}
TensorRT-LLM's KVCacheManagerV2 supports heterogeneous attention and recurrent-state pools with dynamically adjustable quotas. Its design explicitly treats changing a pool's base address as incompatible with previously captured CUDA Graphs and instead grows or shrinks device backing within reserved virtual address ranges. Page locks and readiness/completion events coordinate outstanding accesses and movement between memory tiers. A suspended request's stored history can be migrated to the host and retrieved on resumption~\cite{trtllm-kvcm2}. This is a particularly close precedent for elastic inference state, safe movement and captured execution.

TensorRT-LLM also implements workspace reclamation on supported eager execution paths: after several underfilled forward passes, excess workspace is released subject to a warmup capacity floor. Its documentation distinguishes this reclamation from CUDA-graph workspace, which remains unchanged~\cite{trtllm-workspace}. The two mechanisms therefore address both sources of memory demand but through different interfaces. In contrast, C1 uses explicit range relocation and updated execution arguments to jointly resize individual KV and workspace buffers, including buffers used by compatible recorded computations. The difference is the scope and representation of reconfiguration, not the existence of elastic pools or workspace reclamation. It entails different copy and synchronization costs.

\subsection{Recorded execution in paged-KV engines}\label{sec:related-recording}
Paged-KV engines also retain recorded computation; command caching is not an alternative to paging. The relevant comparison is the \emph{reuse boundary}: the recorded unit, the values that may change without replacing it, and the changes that require a different unit. vLLM supports both full-model CUDA Graphs and piecewise graphs, leaving unsupported operations outside capture. Its dispatcher matches execution descriptors to compatible captured shapes, with padding where applicable and eager execution when no graph fits~\cite{vllm-graphs-design}. Thus component-level reuse and reuse across different logical batches already have precedents.

FlashInfer provides a concrete paged-attention interface rather than a complete serving policy. Its published design separates dynamic CPU-side planning from GPU attention execution captured in CUDA Graphs. It reserves workspace sections at fixed addresses for scheduling metadata and partial outputs, sized using upper bounds on demand; the serving framework chooses a compatible captured graph for the current KV configuration~\cite{flashinfer}. Updating the plan within these bounds allows the computation to adapt to changing histories without replacing the captured workspace. This separates logical KV changes from recording identity.

Backing replacement is a different issue. When an address is embedded directly in a captured kernel argument, replacing the buffer requires a compatible graph update or another recording~\cite{cuda-graphs,flashinfer}. This is distinct from updating metadata inside stable storage and is not a limitation inherent to paged KV.

Vulkan distinguishes queue-submitted primary command buffers from secondary command buffers that a primary invokes~\cite{vulkan-spec}. Our shared recording cache retains \emph{compute secondary command buffers}, not a complete primary submission. A primary supplies invocation-specific argument publication, copies and synchronization and invokes selected secondaries. Relocation can therefore change the primary's preparation without discarding compatible compute. A secondary may contain several dispatches, as in compiled attention; it is not necessarily one kernel. Table~\ref{tab:recorded-execution} compares the inspected layers without equating a Vulkan secondary with either a full or piecewise CUDA Graph.

\begin{table}[htbp]
\centering\footnotesize
\caption{Recording and mutation boundaries. vLLM is a serving engine; FlashInfer is an attention-library interface. They are complementary comparison layers, not interchangeable engines. See the cited graph mechanisms in the text.}\label{tab:recorded-execution}
\begin{tabular}{>{\raggedright\arraybackslash}p{0.15\linewidth}>{\raggedright\arraybackslash}p{0.25\linewidth}>{\raggedright\arraybackslash}p{0.24\linewidth}>{\raggedright\arraybackslash}p{0.24\linewidth}}
\toprule
Boundary & vLLM graph execution & FlashInfer attention & Our architecture \\
\midrule
Retained unit & Full-model or piecewise CUDA Graph & Attention invocation captured by its caller & Compute secondary; primary composition is separate \\
Changing state & Inputs and metadata within capture-compatible storage & Scheduling metadata updated within reserved buffers & Current KV/workspace origins supplied through protected arguments \\
Shape handling & Compatible descriptors, padding and eager fallback & Compatible graph and bounded workspace capacity & Exact fixed-property checks; compatible retained capacity; new recording on miss \\
Storage replacement & Embedded addresses must remain valid or be updated & Reserved workspace addresses underpin graph compatibility & Movable operands may change origin; fixed roots, bindings and geometry still constrain reuse \\
\bottomrule
\end{tabular}
\end{table}

Our architecture extends recording-compatible execution to jointly resized and relocated contiguous KV and workspace regions. Current-address arguments, exact compatibility checks and independent execution lifetimes preserve reusable compute components as those regions' capacities and origins evolve. The contribution is this region-management and compute-reuse contract integrated with canonical placement and concurrent buffer maintenance; LRU retention, address indirection and partial computation caching are established ingredients. The cache experiments test the adequacy and cost of the implementation, not a cache-hit or throughput advantage over vLLM or FlashInfer.

\subsection{Heterogeneous CPU--GPU execution: NEO, APEX and OmniServe}\label{sec:related-neo-apex}

Moving frequently accessed KV to host memory need not entail transferring its entire contents back to the GPU on every token. FlexGen demonstrated placement across GPU, CPU and disk, with CPU attention as an alternative to repeated KV transfers~\cite{ref5}. PowerInfer exploits activated-neuron locality across CPU and consumer GPU~\cite{ref6}; Na et al.'s FlexInfer selects phase-specific CPU/GPU execution policies~\cite{ref22} (distinct from the VMM-based FlexInfer framework in the vTensor work). NEO and APEX are particularly relevant because they address online CPU/GPU inference when GPU memory limits the usable batch size. They make the CPU a computational resource for attention, not merely a backing store. Their choice of decode attention rather than model-weight projections follows a bandwidth-versus-compute argument: decode attention repeatedly reads request-specific KV, has comparatively low arithmetic intensity, and does not need model weights; keeping projections and FFNs on the GPU preserves shared weight access across batched requests. A CPU attention call transfers the newly needed vectors and its output, not the entire resident KV on each token. Both papers motivate this division of labor by using the freed VRAM to increase the batch of GPU linear operations, rather than primarily by extending the maximum context of one request.

\paragraph{NEO: request-level residency and asymmetric pipelining.}
NEO~\cite{ref23} places a prefilled request's KV entirely in either GPU memory or host memory (Section~3.1 of its paper). For host-resident requests it executes decode attention on the CPU and retains the linear projections on the GPU; prefilling runs on the GPU. The policy can change the residency of an ongoing request. At each iteration the scheduler evaluates capacity for growing histories and swaps requests out or back in as appropriate (Section~3.2). NEO also overlaps layer-by-layer transmission of freshly produced KV with computation, but the unit transferred at a time does not change the request-level residency classification. Its asymmetric pipeline distributes work between two sub-batches with different CPU and GPU demands, including GPU prefill in one of them, and selects between this strategy and GPU-only execution using estimated throughput.

\paragraph{APEX: asynchronous overlap.}
APEX~\cite{apex} extends NEO to address decode-heavy workloads where splitting the batch can make GPU projections inefficient. In the asynchronous overlap mode (Section~3.3), GPU linear operations use a unified batch, and attention branches according to the CPU/GPU assignment of requests. A CPU attention result is synchronized at the designated post-attention point of the layer in a subsequent batch cycle. If it remains pending, the GPU proceeds with its other work and repeats the check at the corresponding point in the next iteration. Its scheduler operates on GPU and CPU decode queues and chooses an execution strategy according to workload and profiled performance (Section~3.4). Partial progress of CPU requests is accounted for. The paper describes this request classification and layer-wise execution but does not describe independently selecting the residency tier of each layer within one request. In Section~6 it states that the implemented CPU scheduler batches work for one layer per iteration and identifies a multi-layer CPU attention task pool as future work, noting the additional storage required for simultaneous intermediate values. C3 instead schedules independent cohort frontiers and funds ready CPU returns at their own destination layers under changing workspace and residency grants.

\paragraph{OmniServe: layer-wise attention piggybacking.}
OmniServe~\cite{omniserve} co-serves latency-sensitive and best-effort requests. It offloads the KV of overflowing best-effort requests and performs their attention on the CPU. When the GPU subsequently executes the corresponding layer for ongoing work, it can join the completed CPU attention results to the inputs of the dense operations. Its asynchronous queues and request-and-layer-indexed residual store preserve the outstanding intermediate values; its scheduler adjusts the number of piggybacked requests per layer using a latency model. Thus both asynchronous layer-level progress and merging ready CPU results into a later GPU batch have direct precedent. Its documented residency policy moves request histories between tiers at token boundaries. We address a different reconfiguration problem: independently placed layer histories and resizable contiguous workspaces, with exact resource claims that constrain concurrent physical relocation.

\paragraph{Distinction from the proposed architecture.}
We also execute attention where the corresponding KV resides, but permit independent residency decisions for each stored layer of each request during prefill and decode. This finer granularity matters when a single request is large relative to available VRAM: freeing a small amount of memory need not relocate all of its KV to the host. In the absence of sufficient independent requests to hide the host work, whole-request offload exposes CPU attention and host/device boundaries at every relevant layer, whereas selective per-layer placement exposes them only at the offloaded layers. The benefit depends on the layer geometry, context length, host bandwidth and extra transfers; neither policy is necessarily faster under a sufficiently large batched workload. Jointly managed workspace capacity provides an additional alternative to moving history. In turn, per-layer placement makes the locations and timings of CPU dependencies heterogeneous across requests, and pending CPU computations and their intermediate values constrain subsequent resizing and relocation. Our approach combines layer-level readiness and regrouping of CPU returns with this dynamic capacity and maintenance protocol. The scope of a fundable pure tier transition can be local to affected users, and changes to memory placement and the corresponding execution bindings are coordinated. Section~\ref{sec:method} develops the challenges arising from this design. NEO and APEX establish the previously demonstrated benefits of CPU attention, dynamic assignment and computation overlap; a comparison of throughput or latency against their optimizers is outside our current evaluation.

\paragraph{Independent heterogeneous execution.}
DualPace~\cite{dualpace} gives CPU-resident decode requests an independently scheduled host engine that can execute decode locally or enlist the GPU for dense operations. Its separation of CPU and GPU scheduling offers a further precedent for independent progress and heterogeneous cooperation. Our problem differs in the unit of reconfiguration: individual layer histories and GPU workspaces are resized or relocated as part of one managed layout, and the readiness and lifetime of the corresponding layer continuations constrain that layout. Independent CPU/GPU progress is not itself the contribution.

\subsection{Other Related Work}\label{sec:related-other}

\paragraph{Runtime execution reconfiguration.}
LoongServe adapts sequence parallelism and migrates KV across serving instances~\cite{loongserve}. Hetis redistributes attention at head granularity across heterogeneous GPU clusters~\cite{hetis}, and ReMP changes tensor and pipeline parallelism during service while retaining reusable KV~\cite{remp}. These systems demonstrate that runtime changes to execution configuration and memory placement are established research directions. Our reconfiguration changes the capacities and locations of individual contiguous inference buffers within a managed GPU memory space and connects those changes to per-layer CPU/GPU execution, rather than changing distributed model-parallel topology.

\paragraph{Paged storage, residency and retained information.}
PagedAttention provides incremental allocation, noncontiguous storage and block-level sharing~\cite{ref2}. LayerKV studies layer-wise management and offloading~\cite{ref25}. H2O and Scissorhands select which history to retain, while KIVI reduces its numerical representation~\cite{ref12,ref13,ref14}. These works distinguish storage organization, memory location, token retention and encoding. Our architecture changes the storage/execution interface; it does not introduce a new token-importance or KV-quantization policy. Shared pools or a separate allocator can also manage workspaces in a paged engine: paging does not inherently require permanently isolated KV and workspace capacities. The question is which allocation, sharing and execution properties the combined design preserves.

\paragraph{Virtual memory and elastic capacity.}
vAttention retains contiguous kernel-visible KV arrays through dynamic backing mappings, and vTensor provides virtual tensors with extension and prefix-management operations~\cite{vattention,vtensor}. Their contiguous kernel interfaces are important precedents. GMLake uses virtual-memory stitching for general DNN memory pools~\cite{gmlake}, showing that the allocator problem extends beyond KV.

Newer systems also combine dynamic capacity with graph reuse. Prism's kvcached exposes elastic tensors while preserving compatibility with existing attention kernels and CUDA graphs~\cite{prism}. Elastic KV Cache lends prefill reserve to KV and returns it before prefill, using hysteresis and graph-compatible VMM; its tested workload also finds that smaller prefill chunks can recover capacity at little latency cost~\cite{elastic-kv}. TideCache redistributes backing among heterogeneous caches behind fixed virtual addresses and coordinates selective host transfers with graph replay~\cite{tidecache}. Flexible capacity plus reusable execution is therefore not a sufficient distinction by itself.

Our approach permits contiguous arrays' starting addresses to change through explicit copying and execution arguments, rather than preserving them through application-managed VMM remapping. Here, \emph{physical relocation} means copying between application-visible ranges, not controlling hardware physical addresses. The driver still uses virtual memory, and application-level pageless storage does not imply physically contiguous VRAM or elimination of hardware pages. The difference is how the storage interface accommodates growth and movement. Copy traffic, temporary coexistence of old and new storage, and pauses are costs that VMM may avoid in some cases. No performance advantage follows merely from not using VMM.

\paragraph{Compaction in latency-sensitive serving.}
Section~3.1 of the original PagedAttention paper explicitly considers compaction and judges it impractical for performance-sensitive serving because of the size of KV caches; it also notes that compaction of preallocated request regions does not itself provide the sharing required by decoding algorithms~\cite{ref2}. Paging is therefore a deliberate way to avoid bulk relocation during growth, not merely an unnecessarily complex substitute for contiguous allocation. Our approach revisits that design trade-off by separating data movement from service-wide quiescence. The protected-region-aware packer and scoped protocol in Section~\ref{sec:method} establish a constructive condition under which independent requests need not stop submitting while selected contiguous buffers are relocated. This addresses the scope of synchronization, not the disappearance of copy traffic or the automatic reproduction of paged sharing. Movement frequency, cumulative copying, queue contention and the longest affected token intervals still determine which serving regimes benefit.

\paragraph{Physical compaction and reference repair.}
Memory reallocation under fragmentation is a longstanding problem: Baker and Coffman analyze relocation for inserting new variable-sized blocks and show that minimizing movement cost in the general problem is computationally hard~\cite{baker-coffman-compaction}. Garbage collectors likewise use compaction while preserving fixed objects; for example, Spoonhower et al. support pinned objects within a hybrid copying collector~\cite{spoonhower-gc}. Packing around immovable ranges is therefore an established geometric constraint.

CompactGpu provides incremental, parallel in-place GPU heap compaction with object-pointer repair~\cite{compactgpu}. Its Section~3 explicitly requires no other GPU code to run during a pass: internal parallelism is different from coexistence with inference submission. Vulkan Memory Allocator (VMA) supports incremental passes with byte/allocation limits, lets the application reject individual moves, and permits defragmentation to proceed asynchronously with other Vulkan/VMA use~\cite{vma}. Rejected moves may reduce packing quality. VMA reserves destinations, but the application recreates resources, copies contents, establishes completion and refreshes moved device addresses; documented moves preserve allocation size. Partial movement and asynchronous integration are therefore established precedents, not distinctions claimed here.

Burns et al.~\cite{burns-inplace} use dependency graphs to preserve unread source data during in-place reconstruction of version differences. Hofmann and R\"unger~\cite{hofmann-runger} study irregular all-to-all redistribution with bounded auxiliary storage, while Fich et al.~\cite{fich-permute} address element-level in-place permutation. Our separate study~\cite{shibata-interval-relocation} develops compressed planning for interval relocation, maintaining minimum logical writes in the unstaged execution model and enabling parallel execution under scratch constraints. It addresses how to generate and execute a given relocation mapping; the present paper instead determines, authorizes and publishes such mappings for jointly resizable inference state while CPU and GPU operations remain in flight. The evaluated implementation adapts established cycle cutting to device and host scratch under these maintenance constraints (Appendix~\ref{app:copy-details}).

The architectural distinction is the use of a protected-range-aware placement and publication protocol in an inference engine that jointly resizes KV and workspaces. Its protection set comes from outstanding execution rights; independent work may continue to enter while affected storage is being rearranged, and compatible recordings use the newly published addresses.

In our architecture, protected ranges and changing KV/workspace capacities are explicit inputs to a constrained greedy placement procedure. The inference protocol retains exact reservations and source generations across devices, preserves committed history and unfinished users, and publishes new addresses within a defined compute-reuse boundary. These contracts turn a selected layout into safe inference execution rather than leaving those obligations to an unspecified application. The comparison distinguishes a fully drained service, a held physical execution boundary, and a request-local grant that preserves independent submission. Continued submission does not by itself imply simultaneous copy/compute execution on one GPU; our contribution is the joint capacity, inference-specific synchronization and replay protocol (C1 and C2) in which established packing techniques are used. The quadratic metadata bound for our packing procedure characterizes its planning cost.

\paragraph{Migration stability and canonical target placement.}
Avoiding repeatedly reversing movements is an established concern in tiered memory. TPP, for example, reduces unnecessary page migration by using page activity to introduce hysteresis into promotion decisions~\cite{tpp}. The idea of a memory representation independent of allocation or update history has also been investigated in history-independent data structures, with the objective of preventing physical representations from revealing previous operations~\cite{naor-history}. Those techniques address different problems from dynamically reconfiguring inference memory. Our canonical placement (C1.1) uses the current logical inference demand to determine both the residency of the individual KV-owning layers and a joint buffer layout; changes made while realizing that target do not themselves change the desired allocation. It addresses the feedback between migration decisions and resizing requirements, rather than filtering page-access observations or providing a history-independent security guarantee. Section~\ref{sec:canonical-placement} defines this fixed-target property and describes its use in the current inference residency policy.

\paragraph{Address indirection and recorded execution.}
Vulkan buffer device address allows shaders to access memory through device addresses~\cite{vulkan-spec}. CUDA Graphs support parameter updates, and FlashInfer uses mutable scheduling data in preallocated device memory~\cite{cuda-graphs,flashinfer}. Address indirection is therefore a mechanism on which the architecture builds. Recorded bindings must remain valid, updates must be ordered, and the selected computation must still match the recording. Foundry persists execution context with deterministic memory layouts for serving cold start~\cite{foundry}; our setting instead concerns repeated address changes during an ongoing service. A consistent CPU/GPU placement policy is not the same as preserving fixed buffer addresses.

\begin{table}[htbp]
\centering\small
\caption{Additional memory-management precedents and their documented scope.}\label{tab:memory-positioning}
\begin{tabular}{>{\raggedright\arraybackslash}p{0.19\linewidth}>{\raggedright\arraybackslash}p{0.23\linewidth}>{\raggedright\arraybackslash}p{0.23\linewidth}>{\raggedright\arraybackslash}p{0.23\linewidth}}
\toprule
Approach & Storage mechanism & Management scope & Relation to this paper \\
\midrule
PagedAttention~\cite{ref2} & Blocks translated by attention & KV allocation and sharing & Growth and sharing advantages remain comparison targets \\
GMLake~\cite{gmlake} & VMM stitching & General DNN memory pools & Allocator flexibility through mappings \\
\mbox{vAttention} / \mbox{vTensor}~\cite{vattention,vtensor} & VMM-backed contiguous tensors & Dynamic KV backing & Alternative to explicit copying for contiguous operands \\
\mbox{CompactGpu} / \mbox{VMA}~\cite{compactgpu,vma} & Data movement and reference/resource repair & GPU objects or Vulkan allocations & Physical-rearrangement building blocks \\
Foundry~\cite{foundry} & Deterministic execution context/layout & Graph materialization and cold start & Different lifecycle objective for address/execution coordination \\
Our architecture & Relocatable arrays and current-address arguments & KV plus variable workspaces & Dynamic region placement with compatible live replay \\
\bottomrule
\end{tabular}
\end{table}

\paragraph{Batching and execution granularity.}
Orca establishes iteration-level and selective batching~\cite{ref1}; vLLM combines serving with flexible KV management~\cite{ref2}; Sarathi introduces chunked prefill with a single prefill chunk and accompanying decodes~\cite{sarathi-original}, and Sarathi-Serve addresses prefill/decode interference through chunking and scheduling~\cite{ref3}; and SGLang integrates structured programs with prefix reuse~\cite{ref4}. BatchGen is especially relevant because its sequence coroutines support regrouping, host-backed state and phase-dependent GPU staging buffers~\cite{ref11}. For example, BatchGen can combine completed attention minibatches for subsequent expert computations, while its host-backed paged KV is staged to the GPU for attention. Our runtime similarly groups compatible work, but the question here is its interaction with CPU attention, changing contiguous storage and recorded-command compatibility. The companion paper examines the coroutine interface.

\paragraph{Resource declarations and future uses.}
Explicit access privileges, dependence analysis and asynchronous task execution are established in general-purpose heterogeneous runtimes such as Legion~\cite{legion}. LLM serving systems also allocate execution and KV capacity when selecting upcoming token work, while OmniServe controls the number of returning CPU requests per layer according to predicted latency~\cite{omniserve}. The layer-specific reservations of C3 enable independent execution and are also inputs to the concurrent maintenance protocol (C2): the layer-specific claims on rows, buffers and bindings, including those of authorized but unsubmitted work, determine the physical regions and capacity that must remain available across a maintenance operation. This is a specialization to reconfigurable pageless inference memory, not the introduction of resource reservations or task dependence tracking in general.

\paragraph{Memory-constrained scheduling and deployment.}
Jaillet et al. analyze online scheduling with KV constraints and hindsight comparisons~\cite{ref20}, while Ao et al. study endogenous KV growth and WAIT/Nested WAIT policies~\cite{ref21}. Their theoretical objectives differ from the runtime correctness and empirical stability considered here; our policy has no corresponding optimality or regret guarantee. Petals studies collaborative inference across machines~\cite{ref8}. Our implementation uses portable GPU execution but does not evaluate distributed fault isolation. Integer activation and decomposition methods also have prior art~\cite{ref28,ref29,ref30,ref27}; kernel improvements are not attributed to the memory architecture without controls.

Taken together, these precedents establish elastic allocation, physical compaction, graph reuse, runtime execution reconfiguration and heterogeneous computation. The question addressed in this paper is more specific: how to jointly resize individual contiguous KV and computational workspace buffers without application-managed VMM remapping, while retaining compatible recorded GPU compute and coordinating current memory layout with the readiness and lifetimes of layer operations across the CPU/GPU boundary. Section~\ref{sec:method} presents pageless buffer relocation (C1), concurrent buffer maintenance (C2) and out-of-order layer execution (C3) as complementary solutions. Protected-region placement, physical relocation and address parameterization are enabling techniques for this integration.

%% file: sections/design.tex
\section{Proposed Method}\label{sec:method}

\subsection{Overview of the proposed architecture}\label{sec:method-overview}
\subsubsection{Resource constraints and the three contributions}

As discussed in Section~\ref{sec:introduction}, an important challenge in LLM inference on commodity computing hardware is to accommodate dynamically changing memory requirements within a limited hardware configuration. For example, Qwen3-30B-A3B-Instruct-2507 supports a context length of 262,144 tokens and comprises 48 layers with four KV heads of dimension 128~\cite{qwen3-report}.\footnote{The exact updated model configuration, including its 262,144-token capacity, is available at \url{https://huggingface.co/Qwen/Qwen3-30B-A3B-Instruct-2507/blob/main/config.json}.} Storing its entire KV cache at 16-bit precision therefore requires 24 GiB of memory for a single request, excluding model weights and computational workspaces. This constraint is particularly important for personal use of LLM-based coding agents, where a single request may require a long context containing source code, conversation history, and results of multiple tool invocations. In such applications, efficiently processing a single long-context request can be more important than maximizing aggregate throughput across concurrent requests. Reducing request concurrency alone is insufficient when even one request exceeds the available capacity. Even with quantization, permanently reserving computational workspaces sufficient to process 512 token rows simultaneously during prefill may substantially limit the achievable context length. The limited capacity must therefore be shared not only among requests, but also between persistent KV caches and temporary computational storage.

To address this challenge, we propose a memory-adaptive architecture in which workspace capacity, KV capacity, residency and effective execution width are treated as coupled decisions. Here, execution width means the maximum number of token rows that can be processed together using a computational workspace; a physical row corresponds to one token position in the packed inputs to GPU kernels, rather than to one request. The first contribution, pageless buffer relocation (C1), provides dynamically resizable contiguous KV caches and computational workspaces within a common memory inventory. For example, the engine can narrow prefill to make more VRAM available to growing KV caches. If those requirements still cannot be accommodated, concurrent buffer maintenance (C2) supports demoting selected layer caches to host memory and establishes the storage transitions necessary to continue inference. When capacity becomes available, workspace capacity can be restored and KV caches promoted. Out-of-order layer execution (C3) then addresses the resulting CPU/GPU execution dependencies: an independent request can advance past a request waiting for CPU attention at a particular layer. C1, C2 and C3 are developed in Sections~\ref{sec:vra}, \ref{sec:scoped-repair} and~\ref{sec:wave}, respectively. The combination lets the engine respond to available hardware capacity without requiring a fixed allocation in advance.

The runtime of our inference engine, Vulformer, consists of modules that can operate concurrently, for example to prepare commands, execute GPU work, compute attention on the CPU and process completions. Most runtime decisions, including memory placement, admission and execution authorizations, are made by a single module called the \emph{coordinator}. Centralizing these decisions avoids conflicting choices by independently operating modules. Some local decisions are still made concurrently, subject to the shared resource reservations and storage lifetime constraints. This is the implementation organization used to coordinate the three techniques.

We use \emph{grant} for an explicit authorization together with the resources reserved for its work; a funded operation is one for which the required capacity and execution resources have been secured. When all operations, transfers and references covered by a grant have completed or been released, the grant is said to have settled. A \emph{cohort} is a group of token rows processed together, potentially belonging to multiple requests; its logical traversal membership and the physical groups formed at individual layers are distinguished in Section~\ref{sec:wave-formation}. Transfers of data from GPU memory to host memory are called device-to-host (D2H) transfers; transfers in the opposite direction are host-to-device (H2D) transfers. We use \emph{layer frontier} to denote how far a group of requests has advanced through the model's sequence of layers.

\subsubsection{Basic principle of pageless buffer relocation (C1)}

SGLang's Unified Memory redistributes capacity among sub-pools of fixed-size allocation units by compacting pages (Section~\ref{sec:related-sglang}). C1 instead changes the capacities and locations of individual contiguous buffers, preserving the relative offsets of their valid contents. Whenever one buffer must grow, the planner considers the entire managed memory layout, including non-paged workspaces, and changes the locations of the necessary movable buffers. The same storage interface therefore supports both KV growth and changes of execution geometry without application-managed VMM remapping.

Each request's KV cache at each physical KV-owning layer is a distinct placement unit; a cache shared by logical layers is counted once. The units can have different head counts, dimensions and history lengths. The placement planner jointly considers these differently shaped units across all layers on each device, together with workspace and other buffers. This permits capacity to pass between different classes and layers without fixed sub-pool geometries.

Physical copying replaces the allocation indirection that makes paged KV convenient. Vulkan command reuse (C1.2) allows a compatible compute recording to receive the current buffer addresses as arguments rather than being discarded merely because those buffers have moved.

\subsubsection{Basic principle of concurrent buffer maintenance (C2)}

When a growing KV cache or workspace cannot be accommodated in the current GPU layout, the engine selects a jointly feasible configuration of buffer capacities, locations and residency. If GPU capacity remains insufficient, selected layer caches may be demoted to host memory; subsequent attention for those caches is performed on the CPU. For example, when three of 32 equally sized layer caches must leave the GPU, the engine can retain GPU attention at the remaining layers rather than moving the entire request. Canonical placement (C1.1) supplies a consistent desired configuration; C2 establishes whether and how that configuration can be installed during inference.

To avoid stopping unrelated inference whenever a buffer changes, C2 distinguishes the regions and capacity needed by already authorized computations from the remaining movable resources. The planner first estimates whether the transition is possible, briefly closes the conflicting entrances to establish an exact plan, and retains that plan and its resource reservations until it can carry out the necessary copies and publish the new layout. Independent computations can continue if the planner finds a suitable protected-region layout and secures its resources. The same mechanism applies to relocation and resizing that require no CPU demotion.

\subsubsection{Basic principle of out-of-order layer execution (C3)}

NEO, APEX and OmniServe already exploit CPU attention and overlap CPU/GPU computation, with CPU/GPU classification at request granularity (Section~\ref{sec:related-neo-apex}); layer-wise KV offloading itself also has precedent~\cite{ref25}. The additional execution problem here arises from independently selecting the tier of each layer cache of each request. Table~\ref{tab:layer-placement-example} illustrates distinct CPU dependencies along three traversals. A waits for CPU attention at layers 2 and 4, B at layer 4, while C can use GPU attention throughout. Advancing the three in lockstep would impose A's dependencies on B and C.

\begin{table}[!htbp]
\centering\small
\caption{Illustrative per-request, per-layer KV residency and attention device selection, not a measured workload. G denotes GPU and C denotes CPU; the table does not specify the devices used for the other operations in each layer.}\label{tab:layer-placement-example}
\begin{tabular}{lccccc}
\toprule
Request & Layer 1 & Layer 2 & Layer 3 & Layer 4 & Layer 5\\
\midrule
A & G & C & G & C & G\\
B & G & G & G & C & G\\
C & G & G & G & G & G\\
\bottomrule
\end{tabular}
\end{table}

Out-of-order layer execution (C3) combines independent execution frontiers and return-capacity grants tied to the current memory configuration. An eligible execution group (a \emph{cohort}) can overtake a cohort waiting for CPU attention, and compatible completed CPU results can be regrouped at their destination layer. Asynchrony and regrouping of completed CPU results are established techniques; C3 adapts them to layer-specific CPU/GPU residency, changing workspace geometry, and the requirement to preserve unfinished traversals' live storage and future device visits. These same execution obligations determine which regions C2 may relocate. C3 does not require relocation to be in progress: the independent frontiers and ready-return rules also apply with a fixed layout.

\subsubsection{Integration of the three contributions}

Workspace width affects available KV capacity, while KV placement changes future CPU dependencies and return-storage requirements. Independently optimizing either choice can undo the other's decision or invalidate a still-authorized operation. The planner uses \emph{canonical placement} (C1.1) to choose a consistent target for the same logical demands and constraints, without preferring a movable buffer simply because of its current tier or address (Section~\ref{sec:canonical-placement}).

\begin{figure}[!htb]
\centering
\includegraphics[width=\linewidth]{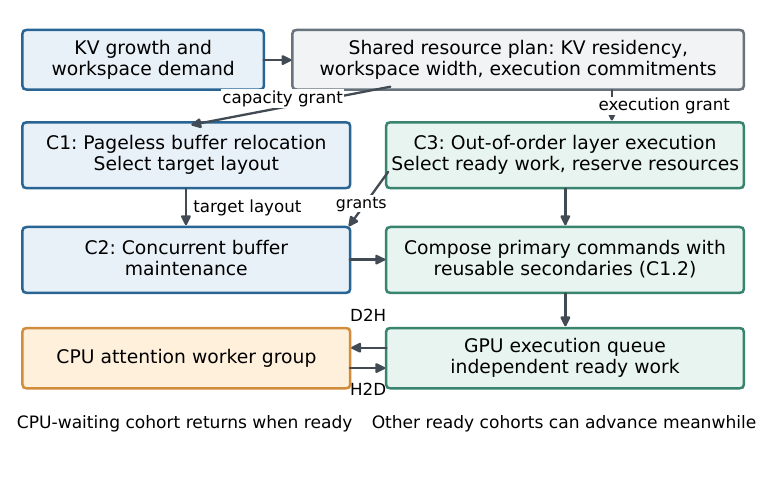}
\caption{Three contributions linked by shared resource and lifetime constraints. C1 selects a layout and provides pageless buffer relocation and reusable recordings; C2 establishes a safe maintenance scope, moves eligible buffers and publishes the new layout. C3 schedules independently ready work around CPU attention dependencies. Execution commitments constrain C2, while published layouts and available capacity constrain C3.}
\label{fig:architecture}
\end{figure}

The three mechanisms share a resource plan that accounts for both available storage and execution commitments. C1 selects the desired configuration, C2 determines and carries out a safe transition, and C3 determines which inference operations are ready and can secure the resources they require. These are distinct responsibilities, not three serial phases of every inference operation. A traversal awaiting CPU attention can retain intermediate activation values (such as the residual connection's input) in GPU memory, and an idle device can still have authorized future visitors. Thus the protected ranges for maintenance are derived from execution rights, not instantaneous device activity. C2 can change the remaining ranges while C3 continues compatible work; the same mechanism makes device-local width transitions possible. Figure~\ref{fig:architecture} summarizes this relationship.

\subsection{Pageless Buffer Relocation (C1)}\label{sec:vra}

This section describes the storage representation, adaptive sizing policy and mechanisms that support reconstruction of contiguous buffer layouts: physical relocation, canonical placement (C1.1), and Vulkan command reuse (C1.2). The separate question of when a new layout may be installed without stopping unrelated inference is addressed by concurrent buffer maintenance (C2) in Section~\ref{sec:scoped-repair}. Section~\ref{sec:wave} then develops out-of-order layer execution (C3).

\subsubsection{Overview of pageless buffer relocation}\label{sec:vra-overview}

C1 takes established contiguous allocation, packing and physical copying as building blocks. Its departure from page-based compaction is to make the individual buffer, not the page or fixed-geometry sub-pool, the unit of capacity reconfiguration. This enables independently sized contiguous KV and workspace buffers to share an inventory, rather than requiring every class to adopt a page allocation geometry. Kwon et al.~\cite{ref2} considered compaction impractical in performance-sensitive LLM serving because of the size of KV caches. The relevant cost is not merely the copy time: a service-wide drain can also wait for unrelated inference.

We use \emph{reconfiguration} for changing buffer capacities, locations, residency and the associated execution configuration; \emph{relocation} specifically denotes moving valid buffer contents between storage ranges. \emph{Maintenance} comprises the planning, authorization, data movement where necessary, layout publication and retirement required to implement a reconfiguration safely. \emph{Concurrent buffer maintenance} allows independent inference to proceed when the requisite scope and capacity can be established; it does not imply simultaneous copy and computation on a single GPU queue. Scoped relocation is its range-limited physical-movement mechanism. Pageless describes the application-level allocation interface, not the absence of hardware or driver memory pages.

Pageless buffer relocation (C1) is the storage foundation of the proposed architecture. Canonical placement (C1.1) selects a consistent target; Vulkan command reuse (C1.2) retains compatible GPU computations across changes of operand locations. This storage contract defines what may be resized or moved, and how the valid payload and invocation semantics are preserved. Concurrent buffer maintenance (C2) applies that contract to ongoing inference under restrictions derived from authorized execution.

\subsubsection{Contiguous buffer representation}\label{sec:memory-design}\label{sec:requirements}

The storage contract is that a retired KV or workspace range becomes available to any compatible buffer class, subject to actual backing boundaries, alignment and lifetimes. Unlike resizing a fixed-unit sub-pool, growing a workspace can directly consume space previously occupied by a layer cache. The planner considers the actual capacities of all relevant objects, including temporary coexistence of old and new allocations during a transition. The same range manager handles these differently shaped objects without a KV storage-page table or application-controlled virtual-memory remapping.

A physical KV owner is the actual stored cache, possibly shared by several logical layers. Each request's owner has its own contiguous strided K/V arrays (or corresponding compressed multi-head latent attention (MLA) arrays), capacity and committed token length. Storage demand reflects the layer's geometry and residency independently of other layers. Quantization blocks and attention tiles determine numeric encoding and execution granularity, not allocation ownership. Workspaces have independently chosen byte capacities and alignments. Live intermediate values must be preserved, whereas uninitialized capacity needs no copy.

An execution captures a binding describing its buffer and layout, and a lifetime reference (\emph{lease}) that prevents that storage from being reclaimed while it is still needed. A \emph{generation} identifies a particular version of a binding or allocation. When a replacement becomes usable, \emph{publication} makes the new binding available to subsequent operations without invalidating old users; \emph{retirement} releases old storage after its final user completes. This contract is needed for both the physical rearrangement and the recording-reuse mechanism; the supporting lifetime bookkeeping is given in Appendix~\ref{app:execution-details}.

When an allocation changes location or capacity, the old and target layouts identify the valid byte ranges to preserve; new unused capacity needs no copy. The movement procedure takes the corresponding source/destination intervals, together with the regions protected by outstanding work and the temporary storage granted by C2. This interface separates choosing and safely publishing an inference layout from realizing the underlying interval relocation. The general relocation algorithm is described in our companion study~\cite{shibata-interval-relocation}. Appendix~\ref{app:copy-details} describes the copy procedures used in the evaluation and a subsequent Vulkan implementation of the compressed planner.

\subsubsection{Adaptive resizing of KV and workspaces}\label{sec:coordinated-placement}

Chunked prefill, elastic KV capacity and dynamically managed activation storage have established precedents~\cite{ref3,elastic-kv,ellm,trtllm-workspace}. The contribution here is to couple the effective execution width to the actual sizes and relocation of individually managed physical buffers and to per-layer KV residency. A smaller scheduling limit by itself would not release a permanently allocated wide workspace.

\paragraph{Capacity-adaptive prefill workspaces.}\label{sec:adaptive-width}
The configured row limit is a ceiling rather than a permanent reservation. The placement planner prices candidate workspace geometries and each request's committed and authorized future KV and attention demand on every device. It considers a narrower funded workspace before revising CPU/GPU residency. Existing grants retain their exact rows and storage. When capacity returns, width can recover to a larger feasible value after accounting for contiguous-fit constraints, impending work and old/new coexistence. A recovery margin derived from saved workspace and capped at 64 MiB avoids reacting to every transient release. The policy is feasibility-oriented, not an online throughput optimizer; demoting a layer can sometimes be faster than narrowing the workspace.

At unchanged geometry, private attention capacity can be added by scoped KV repair. Changing shared width instead changes the backing and geometry of activations, bridge buffers, decode banks, slot scratch and staging jointly. The local workspace transition (Section~\ref{sec:local-width-transition}) retains the funded decision but permits device-local publication when its direct-path conditions hold. Wider boundaries remain necessary in the current implementation for certain joint changes such as required KV compaction. Active prefill selected for CPU residency can require narrowing before that destination is published, so a narrow episode need not yet involve CPU attention. Retained history of completed requests alone does not trigger that rule. Section~\ref{sec:width-results} evaluates the width policy, and Section~\ref{sec:lwt-service} compares the scope policies during service.

\input{sections/canonical_placement.tex}

\subsubsection{Vulkan Command Reuse (C1.2)}\label{sec:command-reuse}

Vulkan command reuse (C1.2) addresses an execution cost of pageless buffer relocation: relocating an inference buffer should not incur the additional CPU cost of reconstructing GPU computations whose kernels and execution geometry have not changed. The challenge is that the physical operands, the order in which requests enter a computation, and the execution geometry can vary independently. We separate mutable invocation data from the reusable part of a recorded computation and normalize the latter's logical input layout.

\paragraph{Separating reusable computation from submission-specific commands.}
Vulkan allows a CPU program to record commands for subsequent GPU execution in two levels of command buffers~\cite{vulkan-spec}. A primary command buffer can be submitted to a device queue and can invoke previously recorded secondary command buffers. Each secondary records its own required pipeline and binding state and dispatch commands. It is not itself submitted to a queue. Consequently, several different primary recordings can invoke the same compatible secondary recording, subject to the command buffer's execution and lifetime requirements.

This separation is useful because a GPU submission includes both repeated numerical computation and submission-specific work. For example, the sequence of projection kernels may be identical across two invocations, while the required transfer regions, synchronization dependencies and selected attention computations differ. Rather than retain only complete submissions, our engine records reusable compute sequences as secondary command buffers and composes the primary from them, together with the current copies and dependencies. A changed copy source may require a new primary but need not cause the numerical kernel sequence to be recorded again. This avoids spending CPU time recording identical dispatches and their fixed state on each occurrence; it does not cache the computed results. The GPU still executes every required operation.

Our bounded, shared least-recently-used (LRU) cache retains these compute secondaries and their compatibility metadata. A compatible invocation obtains a retained recording and references it in the primary; if none exists, the required compute sequence is recorded and may be retained for subsequent use. The LRU policy ranks lookup entries by recency and limits the retained inventory without discarding a recording still referenced by a prepared or outstanding submission. A currently compatible primary or retained secondary can also be reused directly without a shared-cache search. The primary/secondary mechanism and LRU themselves are established techniques. Their role here is to make command reuse independent of the changing placement of inference buffers and, within the compatibility rules below, of the requests currently executing.

\paragraph{Parameterizing the operands.}
GPU address parameters, mutable replay metadata and partial recordings are established mechanisms~\cite{vulkan-spec,cuda-graphs,vllm-graphs-design,flashinfer}. Paged engines can update token-slot metadata for compatible recordings; SGLang can resolve current page or slot locations in execution preparation (Section~\ref{sec:related-sglang}). C1.2 uses this general separation for independently relocatable contiguous KV \emph{and non-paged workspace} operands. Its kernels obtain current operand origins and applicable lengths from protected invocation arguments. The current operand address is therefore not the identity of the recording. The invocation frame itself must remain accessible through a compatible recorded binding or argument root, and its contents must not be overwritten while an outstanding execution reads them. After publication, new invocations supply the new origins; previously authorized work retains its valid old addresses and argument frame. Changes of launch geometry, kernel choice or fixed bindings still require compatible variants.

\paragraph{Canonical execution ordering.}\label{sec:recording-retention}
Dynamic batching introduces another source of unnecessary key diversity: a physical cohort can contain equivalent row shapes in different caller orders. The compiled backend therefore orders decode members before prefill members, then orders prefill members by increasing row count, breaking ties by stable admitted-slot order. For example, a general row-layout normalization maps the two prefill-width vectors $(32,8,16)$ and $(16,32,8)$ to $(8,16,32)$. This illustrates the normalization; the current cohort entrance policy constrains a cohort's prefill portion to one member (Section~\ref{sec:wave-formation}).

Normalizing the signature alone would be incorrect: the invocation must also follow the resulting permutation. For each physical member position, the implementation arranges the member-dependent arguments, including applicable KV origins, row ranges and input/output mappings, to describe the corresponding logical request. The operands used by each dispatch must agree with the normalized span layout. The inverse mapping associates each result with its original request. Hence two cohorts with compatible normalized geometry can invoke the same recorded sequence even when the original order and identities differ. The underlying requests retain their exact token positions, committed history and execution grants; these are checked independently of command-cache lookup. This normalization is distinct from canonical placement, which selects storage targets.

\paragraph{Lookup and compatibility.}
The shared backend cache covers direct computation, quantized projection and ordinary or compiled attention recordings. It first locates candidates using the recording kind and an immutable dispatch fingerprint (a hash of the applicable recorded properties). It then checks the recording's full compatibility; a fingerprint match alone is not sufficient. The device/backend identity, fixed pipeline and kernel revisions, dispatch dimensions, fixed bindings and applicable shader parameters are properties of the recording. Member roles and ordered widths remain part of the relevant span geometry. For quantized projections, the ordered tile pipelines, conversion and scratch dependencies also matter. A compiled attention recording includes a compatible KV writer, attention reader and, where applicable, reduction sequence; lookup can choose the smallest compatible recorded attention capacity covering the current demand. Different types of computation fix different subsets of these properties. There is thus no single universal key consisting only of the total row count or of the vector of member widths.

Current movable operand addresses, caller-order variation removed by normalization, and logical request identities need not distinguish otherwise identical recorded compute sequences. The fixed argument-root binding and other actual recorded properties, however, remain part of the compatibility boundary. A hit pins the selected recording and supplies the current protected invocation arguments. The separate ownership checks permit the lookup to survive relocation and compatible workspace replacement. Appendix~\ref{app:execution-details} documents additional retention and lookup details.

\paragraph{State diversity and bounded caching.}\label{sec:cache-state-space}
For $r$ ordered cohort members with positive row counts $m_i$ and a physical-row ceiling $M_{\max}$, an elementary upper description allows $M_{\max}^r$ independent choices. The row-capacity constraint gives
\begin{equation}
\begin{aligned}
 \#\{(m_i):m_i\ge1,\ \textstyle\sum_i m_i=M_{\max}\}&=\binom{M_{\max}-1}{r-1},\\
 \#\{(m_i):m_i\ge1,\ \textstyle\sum_i m_i\le M_{\max}\}&=\binom{M_{\max}}{r}.
\end{aligned}
\label{eq:cohort-diversity}
\end{equation}
For $1\le r\le M_{\max}$, even exactly 512 rows and four ordered members allow 22,108,415 layouts before normalization. Sorting removes distinctions arising only from permuting compatible members. For a given decode prefix and total prefill width, the single-prefill-member rule removes the internal partition of that width between multiple prompts. These choices regularize the input to the lookup; capacity-compatible attention variants can further cover several logical sizes. The counts are not numbers of distinct recordings: projection lowering can share shapes and other fixed recording properties can introduce additional distinctions. A finite cache is intended to retain recurrent compatible sequences, rather than enumerate every possible layout. Even a large cache with no eviction cannot avoid compulsory recordings of previously unseen signatures. Section~\ref{sec:cache-results} reports the observed reuse.

\input{sections/scoped_repair.tex}

\input{sections/local_width.tex}

\input{sections/wave.tex}

%% file: sections/canonical_placement.tex
\subsubsection{Canonical Placement (C1.1)}\label{sec:canonical-placement}\label{sec:placement}

Moving the KV cache of a physical storage-owning layer from GPU memory to host memory is called \emph{demotion}; the reverse is \emph{promotion}. A tier change also changes the device executing subsequent attention on that cache. These operations are costly because they copy the valid history and must respect the outstanding users of the storage and the corresponding execution path. Shared physical caches are moved as indivisible units, even if several semantic layers use them.

\paragraph{Why placement must have a stable target.}
Repeated migration between memory tiers is a known problem in tiered memory systems. For example, TPP adds hysteresis to page promotion by taking recent use into account, reducing unnecessary transfers of pages that would soon be demoted again~\cite{tpp}. In inference, a related problem arises even when the active requests and model are unchanged. A transient release of GPU capacity can make promotion seem attractive if it is considered independently of the workspace needed by the next authorized operation. Restoring that workspace can then require demoting the same KV cache. An analogous instability can occur if a cache's old reserved but unused capacity changes how much its prospective replacement is charged. A placement policy that repeatedly responds to its own intermediate states can therefore spend resources on migration without changing logical demand or advancing inference.

History-independent representations are an established concept~\cite{naor-history}; source-independent target selection is therefore not a new general principle. We propose \emph{canonical placement} specifically for coupled KV residency and workspace reconfiguration, so that the migration's own intermediate occupancy does not alter its desired target. Rather than deciding whether individual buffers should move based on the currently occupied locations, the placement planner constructs a common target for the entire managed inventory. Consider the tuple
\[
 X=(\mathcal{K},\mathcal{W},\mathcal{B},\mathcal{F},\pi),
\]
where $\mathcal{K}$ describes eligible physical KV-owning units, their stable logical identities, valid history and authorized growth horizons; $\mathcal{W}$ describes the required workspaces and other pending demands for the selected execution layout; $\mathcal{B}$ describes the per-device and per-resource budgets and compatible backing geometries; $\mathcal{F}$ describes fixed allocation constraints; and $\pi$ is the configured placement policy. The planner derives a target $T=C(X)$ consisting of destination residency and relative buffer offsets, or reports that its search has not found a feasible target. In contrast, the current placement $S$ includes the source tiers, old buffer origins, spare reservations, transfer generations and partly completed transitions. These determine how to realize the target and which grants are currently safe, but do not change the canonical target's priorities or destination charges.

In particular, if a partial or complete transition changes $S$ to $S'$ while $X$ remains unchanged, a new target calculation returns the same $C(X)$. An already canonical layout requires no further movement under unchanged inputs. This is a fixed-point property of target selection: it prevents a migration from creating a contradictory target merely by changing its own source occupancy. It does not require every intermediate executable layout to be identical to the target. The actual protected ranges imposed by outstanding execution rights can delay a transition or constrain the layout that a scoped grant can realize. Any definitive plan must account for these constraints when it is funded. A change in logical demand, the selected width, compatible backing capacity or fixed constraints can legitimately change the target; the property is not a guarantee against oscillation under changing workloads.

The distinction between logical target and transition resources is important. Old movable sources and their unused spare capacity are accounted for as transition inventory, rather than as parameters that give their current tier a preferred position in the final layout. Required destination demand is priced using the same admitted horizon and geometry irrespective of the current provider. Optional growth runway is funded only after the required destination set, rather than being allowed to displace an otherwise fitting required cache. An outstanding workspace or other required capacity claim is included even if its computation has not begun. Thus, a demotion that creates the expected workspace capacity does not itself authorize a competing promotion into that capacity.

\paragraph{Example of a canonical residency policy.}
The current implementation uses the following deterministic, replaceable policy to determine the residency component of the joint target. Its heuristic objective is to retain as many attention operations on the GPU as practicable, thereby reducing recurring CPU-attention bridges. It is not a predictor of the fastest placement. In particular, a large KV unit does not have to be preferred solely because moving it to CPU would have high transfer cost.

For each request, each independently stored physical KV layer contributes one unit $i$. Its required GPU destination charge $c_{ij}$ is calculated by the capacity owner for each applicable resource $j$ (including the selected device and memory pool), using the authorized history horizon, the K/V geometry and alignment requirements. A unit may contain different key and value geometries, and different layers need not have the same geometry. Let $a_i$ be the number of semantic attention layers that share this physical owner, and let $b_j$ be the corresponding resource budget after the applicable non-KV requirements have been taken into account. For positive budgets, the greedy priority is the normalized dominant charge per consumer,
\[
 p_i=\frac{1}{a_i}\max_j \frac{c_{ij}}{b_j}.
\]
Smaller values are preferred, while every required resource is tested independently for feasibility. Equal priorities are resolved by required destination size in the implementation's logical allocation units, number of consumers and stable logical owner identity. A physically incompatible or intrinsically unfundable candidate cannot be selected. The optional configured long-context CPU preference is disabled by default.

The greedy selection is not applied as a separate memory-budget problem at each layer. It compares the eligible frontiers of all physical-layer groups sharing the relevant resource budgets. Within a group for the same stored layer, device and pool, a unit with a strictly larger logical history-ordering extent must not be GPU-resident when a smaller extent is CPU-resident. Equal extents may reside in different tiers. The implementation compares logical length buckets (rounded using a fixed token quantum); these are ordering keys, not independently relocatable KV pages. The announced ordering extent is distinguished from the extra token horizon used to price growth. This frontier prevents a larger history from displacing a smaller one within the same layer merely because they happened to start in different tiers. Eligible candidates are considered in increasing charge priority, with a bounded exchange refinement that can retain more semantic layers or the same number with less required capacity.

The resulting tier assignment is tested together with the actual workspace, attention and pending admission requirements by the canonical interval packer (Section~\ref{sec:packing}). Scalar capacity alone is insufficient to establish a feasible contiguous layout. If required physical placement is refused, the refinement removes the next eligible large GPU destination on the implicated pool in canonical order, including any strictly larger peers at that layer's ordering frontier, and repeats the joint feasibility test. It retains the actual required demand and stable obstacles, rather than choosing a new, incompatible budget from the old addresses. Fixed CPU layers and inactive host histories are not opportunistic promotion candidates. Optional promotion that cannot yet acquire a complete safe grant is deferred, without suppressing required repair.

For instance, consider two requests with different context lengths that use the same physical layer and a budget sufficient for the smaller required KV unit but not both. Under this policy, the shorter history is selected for GPU residency whether it starts on the GPU or on the CPU. If the larger history happens to occupy the GPU, the migration sequence differs, but the desired assignment does not. Across layers, distinct cache geometries and shared workspace demands can lead to different tiers for those requests (as illustrated in Table~\ref{tab:layer-placement-example}). A long request may keep most layers on the GPU while demoting some layers; a shorter request may retain all its layers there. The scheduler consequently encounters different CPU dependencies for different requests, allowing a ready request to advance while another waits for host attention. The placement heuristic does not deliberately assign CPU work to stagger layer dependencies; C3 exploits the heterogeneity that results from capacity-driven placement.

\paragraph{Policy versus transition.}
Admission, growth, movement and maintenance that affect shared resources are authorized against the common resource plan. Planning and transfer preparation need not occur under a global lock. A funded plan retains the exact destination and source rights through completion; physical mechanisms may report a refusal or defer until their readers retire, but do not independently select a different tier. A required change can broaden the maintenance boundary, and genuinely changed demand can justify replanning. A performance-oriented policy could select a different width or even prefer demotion despite the availability of a narrower all-GPU configuration. Canonical placement is the stability discipline that such a policy can retain for a fixed set of logical inputs. The current policy targets feasible, consistent execution; it does not claim a globally optimal residency allocation or latency improvement from every individual migration.

The source-level regression for required residency permutes four input units and enumerates all sixteen initial CPU/GPU assignments (384 combinations), also varying obsolete source charges, retained runway and physical-owner generations while preserving logical destination demand. It checks the identical target tiers for both greedy selection and required-capacity refinement. This exercises source independence of the tier policy, not the performance of a full service or the uniqueness of every possible physical packing. The larger system uses the same canonical destination inputs for interval placement, with fixed constraints and stable logical tie-breaking.

%% file: sections/scoped_repair.tex
\subsection{Concurrent Buffer Maintenance (C2)}\label{sec:scoped-repair}

Consider a request waiting for a CPU attention result. Can the engine give its idle GPU workspace to another request? The answer depends on what the scheduler has already authorized. If a continuation holds a right to that range, maintenance must preserve it until the right retires. If the continuation holds a capacity reservation without a fixed address, the planner must still leave enough space for it. This distinction connects scheduling (C3) to placement (C1).

The canonical rule in C1.1 selects a target. Concurrent buffer maintenance (C2) determines whether it can install that target while honoring outstanding rights. It reserves the ranges and resources for the move, waits for conflicting users to retire and publishes the new layout after the copies complete. This protocol applies both to GPU-only changes and to moving selected layer caches to the host for CPU attention.

\subsubsection{Maintenance requirements}\label{sec:compaction}

Concurrent buffer maintenance can use scoped relocation, that is, physical movement under a range-limited grant, when a feasible plan is found and its resources can be secured. Its contribution is not simply packing around immovable objects or performing a copy asynchronously. Both have established precedents in memory management, including VMA~\cite{vma}; SGLang also coordinates page movement and reuse with outstanding GPU work (Section~\ref{sec:related-sglang}). Our problem is to resize individual contiguous KV and computation buffers and change the device executing attention while a heterogeneous inference schedule is in progress. With out-of-order layer execution (C3), requests can be at different layers, CPU attention can complete independently, and an already authorized traversal can still require a future GPU visit. Even in GPU-only execution a prepared or authorized operation can still require a currently idle range. A sound maintenance boundary must account for these outstanding execution rights, including future accesses of work that is already authorized but has not yet reached the relevant layer or device, not merely the operations currently running on the GPU. This is essential both to selecting an executable target in advance and to allowing independent computations to continue through maintenance.

We address this by deriving a protected set and a movable set from the selected scope of inference, and retaining the authority needed to execute the joint KV/workspace placement until publication. The required \emph{quiescence} is absence of conflicting users, not necessarily absence of all inference. A \emph{repair scope} describes the permitted movable objects, fixed regions and restrictions on new work. A \emph{movement grant} retains the corresponding source owners, exact destination ranges and generations. An admissible layout is not by itself permission to write.

\paragraph{Protection and capacity planning include authorized future work.}\label{sec:authorized-future-work}
The maintenance planner distinguishes physical operations that have been submitted, work whose execution has already been authorized but whose relevant operations have not yet been submitted, and merely prospective work that has not received an execution grant. Only examining current GPU activity would miss the second category. An authorized cohort has fixed logical members, token ranges, execution geometry and dependencies; an operation later in its traversal may read or write an allocation that is idle at the time of planning. A CPU-waiting traversal may similarly retain GPU activations and completion obligations for a future return. Reassigning these resources on the basis of their instantaneous inactivity could prevent already-accepted work from completing.

For memory reconfiguration, the planner derives two related inputs from these commitments:
\begin{itemize}[leftmargin=*,itemsep=3pt]
\item \emph{Physical access protection.} Issued and prepared operations, as well as future uses of already bound storage by an authorized traversal, retain the relevant ranges and generations, including KV, activations, workspaces, argument tables and transfer endpoints. Where the exact access interval is unknown, the containing allocation is conservatively protected or its owner must settle before movement. Changing a shared workspace's geometry also requires considering every still-authorized future device visit, including an unsubmitted entrance or a return from CPU attention.
\item \emph{Projected capacity demand.} The target layout must fund authorized KV appends and the execution resources needed by outstanding work, not just the valid bytes that have already been produced. Exact capacity claims whose physical banks are assigned later remain charged; an ordinary future layer intent without a grant is not by itself a reservation of a particular interval. This distinction prevents overcommitting future capacity without permanently pinning all conceivable future layer work.
\end{itemize}
The planner can therefore hold an old binding fixed for an unaffected operation, or retain a replacement plan that becomes executable only after its conflicting authorized users have retired. It cannot count a still-protected range as immediately free. A selected but withdrawable entrance that depends on the maintenance can instead be requeued at its unchanged token frontier, with its unsubmitted physical preparation released; an already-entered traversal keeps its authorized geometry and live state. This avoids attempting to wait for a continuation that cannot enter until the maintenance succeeds.

For example, suppose a request has committed 2,048 tokens and an already-authorized prefill chunk will append up to another 128. A relocation forecast made before that chunk runs must account for the resulting 2,176-token horizon, rather than treating 2,048 as the required final capacity. The implementation of a compacting width transition prices the next active token after the maximum authorized commit, subject to the execution limit; a shorter speculative commit can use a prefix of the same retained destination. The old payload is copied only after the relevant writers have settled. Similarly, a two-GPU traversal that has not yet reached the second GPU must retain the necessary old workspace geometry there even if its queue is empty. Section~\ref{sec:local-width-transition} uses that forward-looking dependency to decide when each device can change geometry.

This is the inference-specific maintenance contract of C2: the future demand and access obligations of selected but unfinished work are part of the placement decision, rather than discovered by waiting for a device-wide drain and only then planning the next configuration. C3 supplies the layer-specific reservations and bindings through which these obligations are made explicit (Section~\ref{sec:layer-resource-reservation}); C2 uses them as constraints on the maintenance plan.

\input{sections/packing.tex}

For a local repair the planner keeps unrelated requests' KV and existing workspaces fixed, including those needed by their authorized future operations. Only the affected request's selected KV regions become movable once its conflicting readers and writers retire. The new capacity may come from their rearrangement, from a selected demotion, or both. Table~\ref{tab:scoped-example} illustrates this interaction. A needs enlarged layer-$x$ K and V arrays and a new attention workspace of eight aligned units. The existing free ranges and A's changing arrays provide enough bytes in total but no complete contiguous placement. Demoting A's layer $y$ makes a further eight-unit extent available for the workspace, while B retains its GPU state and a separate CPU-resident layer. A's valid V data must be copied out before the overlapping K expansion is written. B's independent GPU work remains eligible using unchanged bindings.

\begin{table}[!htbp]
\centering\small
\caption{Illustrative local repair of heterogeneous inference state. Half-open intervals use arbitrary aligned byte-range units within one managed device inventory; fixed model storage is outside this example. Host KV is not GPU free space until its former GPU source has retired.}\label{tab:scoped-example}
\begin{tabular}{lll}
\toprule
Object & Before repair & After repair\\
\midrule
B: layer $g$ K and V & $[0,8),[8,16)$ & Unchanged (fixed)\\
A: layer $x$ K & $[16,20)$ & $[16,22)$\\
A: layer $x$ V & $[20,24)$ & $[24,30)$\\
A: new workspace & Not allocated & $[42,50)$\\
B: workspace & $[34,42)$ & Unchanged (fixed)\\
A: layer $y$ K and V & $[42,46),[46,50)$ & Host KV\\
B: layer $h$ KV & Host KV & Host KV\\
Free device regions & $[24,34),[50,52)$ & $[22,24),[30,34),[50,52)$\\
\bottomrule
\end{tabular}
\end{table}

\subsubsection{Maintenance planning and execution protocol}

\paragraph{The least restrictive applicable boundary.}
Instead of requiring every request to reach a common stopping point, the maintenance planner tries the following scopes under the selected capacity and tier target.
\begin{enumerate}[leftmargin=*,itemsep=2pt]
\item \emph{Request-local repair.} Only the affected request's conflicting entrance is closed. At unchanged execution width, growing GPU KV or funding a missing attention workspace for a CPU-returning request can use this route. Other requests may continue submitting with their unchanged KV and existing workspace bindings.
\item \emph{Physical-boundary repair.} When the local inventory is insufficient, new physical submissions are closed and issued operations settle. A logical traversal may be parked between layers with its exact token interval, rows, carried values and dependencies preserved. CPU attention and completion delivery can continue where their contracts permit. The service need not wait for every logical traversal to finish.
\item \emph{Full drain.} When the narrower boundaries cannot establish a safe and funded scope, the existing wider exclusive boundary is used. More regions may become movable, but permanently fixed storage and compatibility constraints still apply.
\end{enumerate}
All three routes use the same placement and copy mechanisms. Only the protected inventory and the execution restrictions differ. A direct shared-width transition has a further device-local last-use path, described in Section~\ref{sec:local-width-transition}; a joint change needing a broader repair retains the corresponding boundary.

\paragraph{From a capacity request to completed maintenance.}
Figure~\ref{fig:maintenance-protocol} shows the order of decisions and execution for a request-local repair. The protocol separates checking whether a change looks feasible from establishing the authority to perform it. It also separates the decision about the desired destination layout from the possibly much later execution of the copies. The same retained-plan principle applies with a different protected set at the wider boundaries described above.

\begin{enumerate}[leftmargin=*,itemsep=4pt]
\item \emph{Forecast without stopping inference.} A change of KV capacity, execution geometry or tier requires a new target. The planner first estimates whether the target can be realized under the applicable scope, using current logical demand, the authorized future work and its projected demand, and the anticipated release of selected resources. It does not yet have authority to write the candidate destinations. A negative forecast need not interrupt execution; a required repair may await a relevant change or try a wider scope.
\item \emph{Briefly close the relevant entrances and decide.} The runtime prevents new conflicting authorizations from changing the facts on which the decision depends, but allows previously authorized operations and their completion paths to settle. Unrelated entrances remain open for the local scope. Under this cutoff it checks the authoritative inventory, all outstanding execution commitments (including unsubmitted authorized work), their maximum authorized history ends and the protected owners. It captures the complete placement problem, including the requested workspace, KV capacities, anticipated evacuation sources and temporary resource demands. If the definitive decision fails, unpublished preparations are released and the relevant entrance can reopen without requiring a full drain. Thus a tentative estimate does not commit the engine to a pause.
\item \emph{Retain the decision and obtain its resources.} A successful decision identifies exact destination intervals, the selected changing sources and their observed generations. The runtime retains the plan instead of recalculating the layout each time an anticipated reader finishes. The registry reserves available destinations, prevents new conflicting ordinary uses of selected sources, and preserves the rights to conditional destinations expected after retirement. It acquires the necessary grants on every participating device. If a selected layer is to be demoted, the new host copy and transfer resources must be funded; the GPU source is not yet free. Completion of the transfer and the old source's last user hands the required freed intervals directly to the repair grant, without an intervening opportunity for another allocation to consume them. A fallible preparation can refuse before destructive copying starts; this releases unpublished reservations, but does not undo a separately completed and published tier change.
\item \emph{Execute the retained plan at the actual safe boundary.} Outstanding conflicting writers, readers and transfers must satisfy the source-access conditions before destructive copying. The accepted prefix of history, including any subsequently completed authorized writes, must be preserved. The copy lowerer determines an order that cannot overwrite unread live data and validates the complete read/write footprint, including scratch, against the retained grant. All required device copy programs and resources must be funded before the first destructive relocation. Independent computations keep using their protected bindings. A physical-boundary repair instead temporarily parks affected work at its logical layer frontier; a full drain settles the broader authorized scope.
\item \emph{Publish, retire, and resume.} On each device, completion of the copy permits publication of the new buffer origins, capacities and generations. A tier change also publishes the new device of attention. Old bindings remain protected until their last users retire; a destructive in-place move cannot reclaim a half-moved allocation on cancellation. The affected continuation waits until every required device result and dependent binding is available, then resumes with its original logical token interval and row geometry, revalidating or rebuilding any incompatible unsubmitted recording. The corresponding entrance is reopened. Independent work never has to adopt the changed bindings.
\end{enumerate}

\begin{figure}[!htbp]
\centering\small
\begin{tabular}{@{}p{0.19\linewidth}p{0.44\linewidth}p{0.29\linewidth}@{}}
\toprule
Phase & Maintenance of affected request A & Independent request B\\
\midrule
Forecast & Estimate fit of new KV/workspace layout & Eligible work proceeds\\
Cutoff and decision & Close A's conflicting entrance; establish target and protected ranges. On refusal, reopen A & Unchanged grants; remains eligible\\
Retain and fund & Reserve destinations; await conflicting old users and any demotion; retain exact plan & Current and future authorized ranges protected; compatible work permitted\\
Move & Execute dependency-ordered copies under the movement grant & Bindings unchanged; queue can serialize copies and compute\\
Publish and resume & Adopt new addresses/tier; retire old owners; resume A and reopen entrance & Continues with unchanged bindings\\
\bottomrule
\end{tabular}
\caption{Conceptual sequence of a successful request-local repair, with a pre-commit refusal branch at the decision stage. Rows denote ordered protocol phases, not measured time intervals. Preparation or grant refusal before destructive copying can also unwind unpublished claims. Independent work is eligible throughout, subject to its own dependencies and device queue availability.}
\label{fig:maintenance-protocol}
\end{figure}

\paragraph{Example of the sequence.}
In Table~\ref{tab:scoped-example}, the requested capacities for A's two growing arrays and new workspace cannot all be placed within the existing free and movable ranges. The selected target includes layer $y$ of A becoming CPU-resident. During forecasting, B may continue using its K/V and workspace. Even if B has not yet issued the operation that reads its GPU KV or uses its workspace, its outstanding authorization protects those ranges. The definitive local decision thus fixes B's ranges $[0,16)$ and $[34,42)$, reserves the applicable new ranges, and retains the requirement for $[42,50)$ to be handed to the repair after A's layer-$y$ evacuation. A's affected execution entrance is held, not B's. The old layer-$x$ V payload at $[20,24)$ is copied to its new range before the overlapping K growth is used. After the D2H transfer and old users have settled, $[42,50)$ can back A's new workspace. Publication then allows A to resume with its enlarged arrays, workspace and CPU-attention placement. B's CPU-attention result, if one becomes ready, still uses the normal CPU-return capacity and grant rules of C3; it cannot claim A's reserved ranges.

The forecast is useful because placement is heuristic and the inventory is changing while inference runs. The definitive plan is useful because otherwise a completion between planning and copying could allow another operation to consume the required range, or force unnecessary repacking. Holding the destination rights and source observations through execution avoids both problems. An actual invalidation or refused preparation may require a revised decision; the anticipated completion of a protected user does not. For a width change requiring compaction, the definitive placement is retained per compacted device, rather than recomputed as individual layers or transfers settle.

\paragraph{When headroom is sufficient.}\label{sec:local-headroom}
The key condition for avoiding a shared wait is that the local planner finds a complete compatible layout for the growing KV and required workspace within free and locally movable ranges, without using other requests' protected regions. Any conditional demotion ranges must be obtained after their old users settle. In addition, the complete copy footprint, including scratch, must be safe under the grant and every participating device must retain the resources necessary for copying and publication. When these conditions hold, only the affected request must wait for its conflicting users and the repair: there is no need for a service-wide drain or for closing independent requests' submission entrances. The condition is constructive, not a guarantee that the greedy planner will find every feasible layout. Aggregate free bytes alone cannot establish it because suitably aligned contiguous ranges may be unavailable. Appendix~\ref{app:repair-details} states the condition and its safety argument formally.

In this manner, C2 can safely change the physical layout without a compulsory barrier for every independent computation. Its interface to execution is the shared protection and publication contract, which is also used by out-of-order layer execution (C3). The guarantee concerns the absence of a compulsory common synchronization boundary when the scope is funded, not simultaneous copy and kernel execution: on a serialized GPU queue, otherwise independent work can still wait behind copies. The protocol is detailed in Appendix~\ref{app:repair-details}; Sections~\ref{sec:relocation-results} and~\ref{sec:inference-pause-results} separately evaluate the physical movement and the actual inference interruptions.

\subsubsection{Concurrent KV residency transitions}
Demotion and promotion themselves can be target-local when their destinations and transfer resources can be funded without rearranging other live objects. The maintenance protocol restricts the affected physical KV owners, waits for their conflicting old users, transfers their committed history, and publishes the new tier and address generation before subsequent attention uses it. A CPU-returning continuation retains its exact execution identity, live values and dependencies. Independent requests need not pause. A demotion releases GPU capacity only after transfer completion and retirement of the old users; freed intersections needed by a pending repair are transferred directly into its grant so another allocation cannot claim them first. This differs from the temporary host scratch in Appendix~\ref{app:copy-details}: moving a KV cache between tiers also changes subsequent computation. A pure tier change can release capacity without yet making a required contiguous workspace fit, in which case the broader repair routes in the preceding section are needed.

%% file: sections/packing.tex
\subsubsection{Protected-region-aware relocation}\label{sec:packing}

This placement step supports pageless buffer relocation (C1) and concurrent buffer maintenance (C2). Physical rearrangement is useful because the same operation can satisfy a change in the desired capacity of an individual KV array or computational workspace. Conventional placement around immovable regions and relocation for contiguous storage are established techniques~\cite{baker-coffman-compaction,spoonhower-gc,vma}. We use a common interval-packing procedure for both classes of inference buffers rather than proposing a new packing algorithm.

The inference-specific adaptation is the definition of the placement instance. For each physical KV owner and workspace selected for relocation or creation, the planner supplies the desired capacity including the authorized growth margin, the applicable alignment, and compatible device-buffer ranges. The objects may have different geometries even across layers of a single request. The candidate inventory combines free intervals with old intervals of selected movable buffers, excluding ranges protected by outstanding execution. Where a selected demotion is needed to fund the layout, its old GPU region is treated as conditional capacity until its transfer and source users have retired. Placement therefore considers the complete requested execution configuration, including capacity for temporary state, rather than compacting KV pages or optimizing their packing in isolation.

The implementation uses a deterministic two-pass fit heuristic with stable logical tie breaking; equivalent workspace slots may be matched to already selected intervals to avoid unnecessary exchanges. The result is either a complete compatible, aligned and disjoint layout around the protected regions, or a refusal. The algorithm is sound on success but neither complete nor a minimum-movement optimizer. Its quadratic metadata cost per captured instance does not depend on scanning the KV payload. Appendix~\ref{app:packing-details} provides the pseudocode, geometric constraints, example and complexity analysis. The inference-specific question is which buffers can be made movable and how the capacity promised by the returned layout can be used safely while other work continues; the following maintenance protocol addresses this question.

%% file: sections/local_width.tex
\subsubsection{Concurrent workspace reconfiguration}\label{sec:local-width-transition}

Concurrent buffer maintenance (C2) preserves the storage of unaffected traversals when moving selected ranges. Changing execution width introduces a different problem: a shared workspace may change its strides, bank layout, capacities and address arguments at the same time. A width change cannot be treated merely as a change of the maximum number of rows that may be scheduled. Conversely, a width change need not require all devices to reach the same execution frontier. In a multi-GPU pipeline, the last use of the old layout on an upstream device may precede that on a downstream device. The outstanding execution grants identify those frontiers, so C2 can install a replacement as each device becomes safe for the change; independent execution frontiers (C3) make the opportunity particularly apparent. Runtime changes of execution configuration have precedent in adaptive model-parallelism~\cite{remp}. Here the reconfigured resource is the independently sized inference workspace, under a retained joint memory grant that includes future visits and CPU returns. We call this mechanism a \emph{local workspace transition} (LWT). The ordinary scheduler's committed quota and each device's installed backing geometry are separate state.

\paragraph{Retaining one funded transition.}
Let \(w_o,w_n\) denote the old and new widths, and let \(L_{d,o},L_{d,n}\) denote their layouts on device \(d\). Each layout includes the exact byte ranges, alignments, strides, argument and conversion geometry, slot and bridge banks, and attention resources. A layout with more rows is not necessarily compatible with every smaller layout. Previously authorized jobs retain their exact row ranges and geometry, including unsubmitted starts, possible return visits and deferred CPU continuations. At the relevant authorization cutoff, the coordinator retains one funded transition across all participating devices. For each device it reserves the new destinations and completion resources, keeping the old ranges live until their respective last use. Its peak charge includes the union of old and new occupied ranges, newly required resources, and any temporary coexistence; the same backing range is not charged twice. A direct grant can overlap its own superseded workspace, but excludes KV movement. The two layouts must never use the same bytes with incompatible interpretations simultaneously. This permits releasing storage at a local boundary without duplicating a complete shared GPU workspace.

The decision is made before the first device switches. A refusal during preparation leaves the current layout available; after a device publishes, the runtime retains the funded transition until it settles, including during cancellation or a reversed width request. A reader wake causes the runtime to retry retirement of the retained grant, rather than choose new destinations. These rules extend the plan-and-commit separation of Section~\ref{sec:scoped-repair} to a changing execution geometry.

\paragraph{Local cuts and restricted continuation.}
For an authorized old-layout job \(j\), let \(V_d(j)\) denote whether it can still visit device \(d\), including an already-issued operation, a not-yet-submitted successor, or a possible return. Let \(U_d\) be the remaining old-layout resource users at that device, including prepared and submitted work, outstanding transfers, packed operations, bridge banks and CPU returns. A sufficient local switching condition is that no old job can still require the replaced layout on device \(d\), \(U_d\) is empty for the replaced ranges, and the funded grant and its compatibility and lifetime conditions remain valid. The implementation derives a conservative frontier from the earliest outstanding model unit of all old-layout jobs, including unsubmitted starts and successors, and checks the backend's remaining owners separately. For example, a GPU downstream of that frontier cannot change its layout just because no work has yet reached it. An upstream GPU may also retain a possible return for final output. The completion paths that release old references remain open. A current idle queue alone is not evidence of last use; this forward-looking test is the basis of the device-local cut.

For a direct expansion, the runtime installs the new layout on each device after its relevant old users retire, then publishes the larger ordinary scheduling quota after every participating device has switched. For a shrink it closes new ordinary authorizations at the funded cutoff and can release excess capacity on each device at its local last use, without waiting for all other devices. Only actually released ranges are available for unrelated allocations. Under the supported multi-GPU GPU-resident prefill path a single funded successor may enter a switched prefix, with row count bounded by both old and new quotas and its retained KV growth horizon. It advances to another device only after that device has installed its new layout. This is a restricted entrance under the specific transition grant, not unrestricted admission before global quota publication.

\begin{figure}[!htbp]
\centering\small
\begin{tabular}{@{}p{0.17\linewidth}p{0.24\linewidth}p{0.25\linewidth}p{0.24\linewidth}@{}}
\toprule
 & Before first cut & After upstream cut & After downstream cut\\
\midrule
GPU 1 & Old chunk uses \(L_{1,o}\) & Install \(L_{1,n}\); funded successor may start & New layout\\
GPU 2 & Old layout & Old chunk continues in \(L_{2,o}\) & Install \(L_{2,n}\); successor may enter\\
Quota & \(w_o\) & \(w_o\), restricted entrance & Publish \(w_n\)\\
\bottomrule
\end{tabular}
\caption{Conceptual device-local width transition in a two-device, nonfinal prefill traversal with no future upstream return. Columns represent ordered events, not equally spaced time intervals. The upstream device changes geometry after its last old use while the downstream device is still executing the old chunk. An eligible successor is funded and cannot use a device before its new layout is installed.}
\label{fig:local-width}
\end{figure}

Figure~\ref{fig:local-width} illustrates a permitted overlap rather than a guaranteed pattern for every request. A final output or CPU return may retain a reference to an upstream device and delay its cut. The direct path excludes added execution slots, joint pending admissions, and transitions requiring KV compaction or a forced global repair; those changes retain their respective broader commitment boundaries. A one-device transition cannot exploit progress on a different GPU. Independent work can still wait for actual conflicting users, and a direct width rebind does not imply simultaneous physical copy and compute. The result of the mechanism is a narrower synchronization obligation, not a universal upper bound on the width-transition duration.

\paragraph{Growing host-mapped execution storage.}\label{sec:host-mapped-growth}
An execution slot also consumes host-visible GPU argument frames, retained metadata and transfer staging. Increasing the number of slots or rows can exhaust these ranges even when sufficient device-local workspace is available. This is a capacity problem distinct from storing KV in ordinary host memory. Vulkan's host mapping provides a CPU pointer to a specified range of a device-memory allocation. The same allocation cannot be mapped again while its existing host mapping remains active~\cite{vulkan-spec}. Unmapping and remapping a larger range would invalidate the old host pointers and require retirement of their outstanding host users, even if unrelated GPU work need not stop. Mapping the whole allocation in advance avoids that particular remapping issue but does not supply additional backing when it is exhausted.

Persistent mapping and suballocation are established~\cite{vma}. The implementation extends its shared host-visible inventory by adding a new persistently mapped memory segment rather than extending or replacing an existing Vulkan mapping. The design-specific part is to fund the additional argument and staging storage in the same retained transition that changes workspace or slot capacity, preserving prior argument roots and users. The coordinator first describes the missing compatible ranges, including alignment, buffer-size limits, argument and staging requirements, and the existing owners. In the automatic-budget configuration with a shared system-memory arena, it can allocate an additional segment using a non-device-local memory type and heap. Allocation and mapping occur outside the backend and pool metadata locks. The segment is then appended to the common inventory and the exact required ranges are leased to the transition; older segments and their live pointers remain undisturbed. Those grants join the per-device capacity plan before publication and are retained through the corresponding resource lifetime. After retirement their ranges return to the shared inventory for later slot or width changes. Unused capacity in an appended segment may remain in the pool even if the candidate is subsequently withdrawn.

This process supplies additional backing without requiring adjacent host virtual addresses or simultaneous resizing of one mapped object. The implementation does not assume that host visibility alone identifies system memory: a host-visible device-local heap can also exist. Explicit host budgets, unified heaps and incompatible or separate argument/transfer pools retain their established limits. If growth cannot be funded, including allocation or mapping refusal, the coordinator can try a narrower configuration or defer it. This extension uses ordinary Vulkan allocation and host mapping, not application-controlled remapping of physical backing behind a contiguous GPU virtual address. Its significance for C2 is the coordination of host-accessible execution capacity with the retained workspace and KV grants, while existing authorized computations continue to reference their original storage.

%% file: sections/wave.tex
\subsection{Out-of-Order Layer Execution (C3)}\label{sec:wave}

\subsubsection{Overview of out-of-order layer execution}\label{sec:wave-overview}

CPU/GPU attention overlap is already implemented in NEO and APEX~\cite{ref23,apex}; OmniServe also joins completed CPU attention results to subsequent GPU work at the same layer~\cite{omniserve}, and BatchGen regroups independently advancing sequences~\cite{ref11}. C3 addresses the execution problem arising from layer-wise KV residency and resource reconfiguration: individual layers of a request may reside on different tiers, and storage capacity and execution geometry may change during unfinished traversals. A ready return at one layer can compete for workspace that another independent traversal or maintenance plan requires.

C3 combines four mechanisms: cohort formation, readiness-based out-of-order progression through model layers, physical regrouping of completed CPU-attention results, and layer-wise resource reservation. Its objective is to keep the GPU supplied with eligible work rather than make independent requests wait for a common layer or a CPU result. This is distinct from concurrent buffer maintenance (C2), which determines how storage can change safely while inference runs. Each authorized operation has an execution grant, meaning a permission to perform the specified work together with reservations for the storage and execution resources it requires. Grants refer to the current and, where applicable, retained successor layout. They both permit independent GPU progress and communicate the live regions and future visits that the maintenance planner of C2 must protect. Standard parallel CPU workers and ahead-of-demand command preparation support this execution model. The following sections describe the scheduling dependencies and develop these four mechanisms in turn.

\subsubsection{Design challenges and requirements}\label{sec:wave-requirements}

APEX's asynchronous overlap uses a unified GPU projection for CPU and GPU decode work, defers synchronization of the CPU result for a layer until the next batch cycle, and retries at the corresponding synchronization point of a later iteration if that result is not ready~\cite{apex}. Its implemented CPU attention work is batched at one layer per iteration; the paper identifies a finer-grained task pool spanning multiple layers and the associated intermediate-storage cost as future work. C3 does not organize readiness around a recurring iteration-wide layer sweep. Independently progressing cohorts can encounter CPU dependencies at different layers, and their continuations are selected according to dependencies and current capacity rather than the phase of a common batch cycle. The engine must retain intermediate values for these different frontiers and fund their return paths, including during a pending workspace or tier transition. OmniServe's piggybacking likewise advances CPU-dependent work by merging ready results at the matching layer of subsequent GPU iterations~\cite{omniserve}; admission of a ready CPU return in C3 is not contingent on the recurrence of a latency-sensitive GPU workload. Here the additional challenge is that future execution claims must remain valid when workspace buffers change location or capacity. This is the execution counterpart of the protected-region and target-local maintenance protocols of C2.

\subsubsection{Cohort formation}\label{sec:wave-formation}

In an ordinary batched inference engine, several requests can share a GPU matrix multiplication by combining token positions into the rows of its input matrix, while attention still uses the separate histories of the individual requests. We call such a group of work a \emph{cohort}. One member is a request with a specified contiguous range of token positions to process, not necessarily an entire request. A prefill member can occupy many rows, whereas a conventional single-token decode member occupies one row (multi-token prediction can use more). For example, an eligible mixed cohort of width 16 could contain one 14-token prompt chunk and two one-token decode members: three requests but sixteen input rows. The number and shape of cohorts depend on the execution width funded by the current memory configuration, not on a permanently reserved batch size.

We distinguish a \emph{logical traversal cohort}, selected before entry to the first model layer, from a \emph{physical cohort}, the compatible group of operations actually submitted at a particular layer. The traversal fixes each member's request identity, role, token range and logical row count through completion of that traversal. Subsequent arrivals and cancellations do not change an already executing traversal. Different logical cohorts can nevertheless be at different layer frontiers, and a physical cohort formed for returning CPU attention may contain members of several logical cohorts. Such physical regrouping does not change their logical membership or token ranges (Section~\ref{sec:wave-capacity}). This distinction lets the scheduler exploit ready GPU work without treating the original traversal as a permanently synchronized batch.

\paragraph{Formation rules and recording reuse.}
Chunked prefill and mixing prefill with decode to amortize projections, including restricting a mixed batch to a single prefill chunk, are established in Sarathi and Sarathi-Serve~\cite{sarathi-original,ref3}. In Vulformer, an additional objective is to reduce the variety of execution shapes for Vulkan command reuse (C1.2). A prefill-only traversal cohort contains one request, using its largest legal contiguous token range within the funded limit, remaining input and chunk boundaries. Consider a projection with $M$ input rows: splitting these rows between several prompts changes the member-dependent attention and position layout, even at equal $M$. Restricting the prefill part to one contiguous range removes this internal partition. Together with the canonical row/member ordering of Section~\ref{sec:command-reuse}, this reduces potential command-recording key diversity without abandoning wide projections. Short prompt tails and previously authorized ranges may leave rows unused.

Complete separation of prefill and decode would lose another opportunity: a small decode group often cannot amortize reading model weights as effectively as a wide projection. The scheduler groups eligible decodes with confirmed inputs when capacity permits; it does not wait for an absent request merely to fill the width. In the earlier measured combined-mode policy, if no active CPU KV exists, at least two prefill requests are runnable, and there are spare funded rows and a member slot, one compatible prefill range fills that decode prefix. It is selected from eligible initial or successor frontiers without pending placement; an already prepared range keeps its exact bounds. Otherwise the next cohort may contain only decode or only prefill. In the later residency-separated policy, GPU-KV and CPU-KV decode inputs can be grouped separately, and independent GPU-KV work need not be excluded because other requests have CPU KV. The intent of mixing is to amortize projection weight access in a shared matrix multiplication, not to combine different requests' attention histories. A pending decode result does not prevent an independent prefill entrance; after authorization, the selected traversal retains its exact membership and token ranges.

\subsubsection{Readiness-based out-of-order progression}\label{sec:wave-return}
In out-of-order layer execution, each request's logical token order, layer order, the preceding accepted KV prefix, and exact execution leases remain strict dependencies. Between independent cohorts, execution order is not fixed. At a CPU-attention layer the required inputs transfer to host storage; CPU workers compute attention and retain its output until the post-attention continuation can claim its GPU destination. A finished CPU result makes this continuation ready, rather than authorizing immediate use of arbitrary GPU workspace. Deferral of an unavailable CPU result is the established idea; the proposed execution rule couples independent layer frontiers to the per-layer residency and protection grants.

Unlike APEX's batch-cycle synchronization, the scheduler makes a readiness and capacity decision at each scheduling pass. It examines eligible frontiers: the boundaries of traversals whose next operation can run when its data and resources are available. A cohort waiting for a CPU result is skipped, not used as the head of a blocking GPU command stream. An independent cohort can enter at layer zero or advance at a later layer, even on the same device, if its activation, KV and resource grants permit it. It can thus overtake an earlier entered cohort. This ordering is out of order across independent traversals, not within a request and not preemption of already submitted GPU work. The logical cohort's membership remains frozen even if its ready members are executed in different compatible physical return groups. Completion notifications make a deferred frontier eligible for a later selection, without a timer- or whole-wave barrier.

Figure~\ref{fig:wave-timeline} shows an observed instance of this execution rule. Let $W_A=[t_s,t_r]$ be cohort A's CPU-dependency interval from CPU group submission to result reduction, and $\mathcal G_A$ the union of GPU intervals of independently eligible work on the same device. The part of the wait that is occupied by such work is
\begin{equation}
 h_A=\frac{|W_A\cap\mathcal G_A|}{|W_A|},\qquad |W_A|>0.
 \label{eq:wait-coverage}
\end{equation}
It depends on the ready-work supply, not just the number of bytes of CPU KV. If all requests reach the same unresolved CPU layer, $\mathcal G_A$ can be small. Selective host residency can instead leave GPU-only peers ready throughout part of the wait. This occupancy is not an end-to-end speedup fraction, and overlapping CPU waits must not be summed as disjoint device time. We measure conservatively attributed intervals rather than infer $h_A$ from sampled utilization.

\subsubsection{Physical cohort formation for CPU attention returns}\label{sec:wave-capacity}
When a request's KV cache at a given layer is in CPU memory, execution of that layer is separated into GPU operations that prepare the attention input, CPU attention, and GPU operations that consume the resulting attention output and continue the layer. After CPU attention, it is desirable to process several ready results together on the GPU, even if the requests did not start in the same logical cohort. Waiting for all members of an original traversal cohort to return would impose an artificial synchronization boundary and reduce the opportunity for out-of-order execution.

the scheduler therefore forms a separate physical return cohort at each applicable layer-submission opportunity. The candidates are requests for which the exact CPU result has already been published, whose GPU destination and operations are compatible, and for which the required rows, member capacity and other resources can be granted. For example, suppose that a member of logical cohort A and a member of logical cohort B have both completed CPU attention at layer $i$, but a third member of A has not. The first two can be grouped for the GPU continuation at $i$ without waiting for the third. After submitting the group, the scheduler reevaluates the set of ready results; if only one fits, it can submit that one without waiting to fill a cohort. Results at another layer are selected separately. GPU-KV work with ready dependencies can proceed even if no CPU return is ready at that layer. A request cannot advance past the unfinished post-attention operations of its own layer.

The physical row offsets of the returning members may differ from those of their original traversal, but their request identities, request epochs (distinct lifetimes of a request), and authorized token positions do not change. The return invocation binds the corresponding carried values and result destinations to the selected physical rows. Host results remain live through the last H2D read, and the GPU destination, invocation arguments and workspace remain protected through their last readers. The actual claim reserves those exact rows and endpoints before handoff; a busy resource delays only the affected continuation. The associated logical member completes its own layer and advances without moving to a new logical traversal cohort. In this manner, regrouping is a local execution decision under the resource reservation and lifetime rules, rather than a new admission or a global synchronization event. OmniServe already demonstrates the principle of post-attention piggybacking~\cite{omniserve}. The distinguishing concern here is that the physical return group may be admitted independently of a recurring GPU batch, with its exact resource grants validated against a layout whose capacities and addresses can change. This is the specific return mechanism of C3; its resource claims also supply the protection information needed for concurrent buffer maintenance (C2).

\subsubsection{Layer-wise resource reservation}\label{sec:layer-resource-reservation}
Independent layer frontiers introduce a resource management issue beyond the choice of which requests to batch. Two cohorts can reach a layer at different times, while a third awaits CPU attention. If a new operation consumes all of the capacity required by an outstanding operation's continuation, that continuation may be unable to advance even after its data become ready. Furthermore, physical relocation cannot regard an interval as free merely because the GPU is not currently accessing it. C3 therefore uses grants for the resource requirements of authorized operations, including later visits and returns that have not yet been submitted. The planner accounts for these commitments when choosing the width and KV configuration; it does not speculatively pin all resources for every possible future layer of every request.

At a physical layer group's admission, the runtime validates a complete claim covering its required execution resources: workspace row capacity, temporary computation and argument banks, transfer storage, and CPU-return capacity as applicable. A claim for a future phase can reserve capacity before the exact physical bank is usable; acquisition of that bank still depends on the retirement of its previous readers. Once assigned, an exact row interval is protected along with the values and bindings it holds. It cannot be borrowed by unrelated work merely because a CPU dependency delays its next access. Conversely, unavailable capacity prevents the operation from being handed to a worker; the retained work is reconsidered when the relevant owner retires, rather than occupying the submission worker while waiting for another operation that needs the same path. This separation of reservation from physical acquisition supports independent progress and supplies the future-use constraints for concurrent buffer maintenance (Section~\ref{sec:scoped-repair}). In particular, the maintenance planner must preserve the resources required by an authorized but not yet submitted visit, not just the regions accessed by commands already in the GPU queue. The reservation is not a lock on an entire layer or a permanent allocation for every active request: it identifies the outstanding work's specific claim on a reusable, dynamically sized workspace.

For a layer whose CPU-attention members can depart from the GPU workspace after pre-attention, the scheduler charges the required post-attention capacity without holding the physical computation bank idle throughout the CPU operation. The intermediate context has its own bounded storage. As CPU attention completion time is not known in advance, a ready return first attempts to acquire an already available, compatible physical slot at its destination layer. This attempt does not wait for an occupied bank. If the claim succeeds, the continuation can use that slot; otherwise the completed result and its original route remain retained, and the coordinator is responsible for granting the required exact resources on a subsequent resource-availability event. The completed result is eligible for deferred selection without redoing the CPU work, and unrelated ready groups can advance meanwhile. This differs from assigning every return a permanently occupied physical slot before CPU execution, and from allowing a ready result to use arbitrary storage without checking readers, bindings and existing claims. For mixed or shared intervals, the engine retains any still-required readers rather than releasing them prematurely. The maintenance planner observes both kinds of ownership: a capacity obligation without an assigned bank and the exact protected regions of a granted physical operation.

Reservation also influences the formation of new decode cohorts. At the scheduling boundary, the ready-return policy counts requests with completed CPU attention separately at each layer and reserves the maximum of these counts once in the applicable row and member budget. The remaining capacity is available for new decode members. For instance, two ready returns at layer $i$ and three at layer $j$ require a reservation of three return places in the shared budget, not five: the budget can be reused at different layers. This is a quota calculation, not an assumption that a wide returning prefill needs only one physical row. Each admitted physical return group must still obtain its exact row ranges and other required resources. Unfinished CPU attention does not consume a ready-return place; its already authorized live storage and future execution obligations remain protected. The available quota can change for future cohorts without shortening a previously authorized token range. If the ready-return reservation consumes all new-decode capacity, ready returns can proceed independently.

\subsubsection{Parallel CPU execution and command preparation}\label{sec:wave-workers}
A shared numerical worker pool and separate blocking completion paths are conventional runtime techniques. the scheduler uses them to expose independently ready CPU attention returns without occupying numerical workers with waits. The runtime also prepares compatible RMSNorm and compiled rotary-position commands ahead of demand based on a published cohort's geometry, using spare workers and the same bounded cache. Preparation neither authorizes speculative submission nor blocks execution waiting for a speculative recording. These measures support the workload and recording contracts above; they are not separate scheduling contributions.

The common resource authority connects these otherwise distinct obligations. out-of-order execution can hide host dependencies behind independent GPU work, while the address contract permits the selected execution to use currently published storage. Neither removes device-to-host and host-to-device transfer costs or device queue serialization. A direct width transition can use device-local publication and a restricted prefill successor (Section~\ref{sec:local-width-transition}); other required repairs may still impose their broader synchronization boundary. The common ready-work and lifetime contracts are what allow memory reconfiguration to proceed without violating the original traversal dependencies.

%% file: sections/implementation.tex
\section{Implementation and Validation}\label{sec:implementation}

The implementation realizes joint capacity and execution adaptation using C++ CPU and Vulkan execution components. A shared device inventory accommodates KV and variable workspaces, while the central decision module described in Section~\ref{sec:method-overview} manages most resource funding, scheduling, layout demand and movement authorization. CPU-resident layer histories use host attention, with GPU continuations subject to current workspace and execution grants. GPU-visible argument roots carry current operand addresses, while recorded Vulkan secondary command buffers encode compatible calculations. Numerical execution and completion have separate owners. Quantized weights, dynamic execution-slot and workspace growth, cancellation and history continuation use the same storage and lifetime contracts. The implementation realizes pageless buffer relocation (C1) with canonical placement (C1.1) in the common capacity planner and Vulkan command reuse (C1.2) in the backend. Concurrent buffer maintenance (C2) controls layout changes and tier transitions using the shared resource and lifetime authority. Out-of-order layer execution (C3) uses the readiness scheduler for cohort formation, independent progress and CPU-return regrouping, and supplies per-layer resource claims to that authority.

\subsection{Implementation and evidence scope}
Section~\ref{sec:method} abstracts the current storage and execution mechanisms. The appendices give implementation pseudocode, conditional safety arguments and resource bounds rather than a machine-checked refinement of every C++ operation and shader. Performance and capacity results follow two separately identified implementations: an earlier release and the later release including device-local workspace transitions and mapped-pool growth. Section~\ref{sec:evaluation} specifies the configurations and corresponding measurements; the supplementary evidence distinguishes normal serving runs, limited instrumentation and dedicated relocation replays.

The device-local width-transition and mapped-pool mechanisms are qualified separately in Section~\ref{sec:lwt-qualification}, with matched service timing in Section~\ref{sec:lwt-service}. Primary performance measurements use the normal Release. Separately identified observation builds add queue boundaries, native commit and result-delivery observations, physical buffer inventories and recording identities. Restricted scheduler/command traces add host-monotonic events for selected experiments. Normal and detail runs are not pooled as independent performance repetitions. Mechanism comparisons distinguish timing for equal observed work from pressure runs in which different policies produce different outcomes. Evidence for all reported tables is indexed in the supplementary source package, with complete raw evidence retained in the audits.

\subsection{Capacity failure before device failure}
The implementation was motivated partly by consumer-GPU deployments where excessive fixed context or execution capacity prevented startup and required another parameter choice. Anticipated memory shortfalls are handled through capacity forecasts and retained grants before authorizing execution. A wide layout is a candidate demand, not an unconditional allocation request; narrowing, host residency, admission delay or explicit refusal are alternatives. The engine cannot recover an arbitrarily lost device. Usable startup, processing capacity and speed are separate axes. Both primary managed budgets initialize in the present campaign. The evaluation additionally exercises complete execution beyond the GPU history capacity.

\subsection{Numerical checks, retention and reclamation}
Fresh qualification reruns nine software and three physical owner checks, including queued admission, shared workspace, independent prefill and three-stage functional wavefront controls. The latter includes a software third device, not three discrete GPUs. Each GPU completes three wide--idle--wide round trips, satisfying the fixture's full-vocabulary tolerance and final allocation checks. In the initial qualification, the Llama single-request experiment matches the independent CPU reference for all 32 generated token IDs in all 30 executions. For 320 teacher-forced full-vocabulary rows with identical prefixes, CPU and GPU top-1 agree in all 320; maximum $D_{\mathrm{KL}}(\mathrm{CPU}\Vert\mathrm{GPU})$ is $4.33\times10^{-6}$ nats. The separate registered lifetime ledger reports successful Close in all 117 rows. The ordinary-reader cold-width qualification also matches the independent CPU generation in all 30 executions. These finite checks establish the exercised numerical and ownership paths; they do not extrapolate bitwise agreement to arbitrary floating-point routes or all models.

\subsection{Qualification of device-local workspace transitions and mapped storage}\label{sec:lwt-qualification}
The local workspace transition (LWT) implementation extends the original code as described in Section~\ref{sec:local-width-transition}. The direct device-local path validates both the scheduler's last-use frontier and the backend's actual live workspace owners; it checks in particular that retained bridge leases have retired before rebinding. A held-bridge regression refuses publication while the lease remains borrowed and consumes the same plan after release. Held-downstream width tests exercise the upstream publication and restricted successor before the old downstream traversal finishes; each of two such tests passed 50 independent repetitions according to the development record. The mapped-pool regression exercises aligned range acquisition on an appended system-memory segment, reports missing contiguous capacity separately from aggregate free bytes, and checks refusal of an oversized growth request.

The development record also reports two five-minute physical-device pilots with Gemma 4 12B and 26B models, respectively. They observe active CPU KV and 21 and 14 local width-transition publications, with smoke-output agreement and final retirement of live requests and traversal claims. The 156 random software Vulkan cases report no failures and observe local publication in 73 cases; those random cases do not themselves witness publication while an older job is still live. Sections~\ref{sec:future-work-evidence} and~\ref{sec:lwt-service} supply directed physical-device witnesses and the matched service comparison on the later Release.

We also exercise mapped host-storage growth on each physical GPU using the later diagnostic build. An execution-slot increase adds 8,192 bytes to the pool, growing it from one to two mapped segments; a width increase adds a further 2,048 bytes and a third segment. Both preserve the old binding and host mapping. The width grant is subsequently reclaimed into the pool, and neither test increases device-local heap allocation. Preparation (allocation and mapping) takes 73.8 and 61.9 microseconds on RTX, and 14.0 and 6.7 microseconds on A770, for slot and width growth respectively. Segment publication takes less than one microsecond in all four observations. These are small directed fixtures, measuring preparation and publication separately; they verify the mapping-preservation contract rather than estimate the production frequency or upper bound of host-segment growth.

For historical context, the separate 600-s development comparison between the previous global width path and an intermediate LWT implementation used the same two-GPU layer allocation budget, 64-row ceiling, eight clients and Gemma 4 12B with multi-token prediction (MTP). The raw audit, now reanalyzed, records maximum width-shrink-only closure of 2.187 versus 0.265 s (264 and 315 closures), and p95 of per-request maximum SSE intervals of 2.418 versus 2.735 s (231 and 242 requests). The candidate's 12B run completed but the broader endurance campaign did not pass. These observations concern different revisions and a different workload from the matched current service comparison, and are not pooled with it. They illustrate that shorter particular maintenance intervals do not guarantee lower end-to-end token latency.

\subsection{Time and ownership measurements}
Independent repetitions are server processes or seed blocks, not individual tokens, commands or relocations. Host stages, GPU timestamp spans, admission gates and output delivery have different boundaries. Copy times use identified same-queue timestamp pairs. Proof of overlap with CPU attention additionally requires attribution to the selected request and a consistent GPU-to-host clock mapping. We conservatively shrink mapped GPU intervals by the calibration deviation. Missing or ambiguous intervals remain unobserved. Host selection alone is a weaker witness than physical submission, which in turn is weaker than attributed GPU execution.

Memory fields distinguish live payload, retained allocation, reserved pool and available capacity; peaks from separate snapshots are not added. Lookup counters distinguish optional secondary-cache searches from reuse of a current program without lookup. Queue timing is separated from host call duration and first-use preparation in Section~\ref{sec:performance-results}.

%% file: sections/evaluation.tex
\section{Evaluation}\label{sec:evaluation}

\subsection{Questions, configurations and evidence boundaries}
We evaluate the three principal technical contributions using complementary service experiments and mechanism-level observations. For pageless buffer relocation (C1), Section~\ref{sec:width-results} evaluates joint resizing and execution width. Sections~\ref{sec:canonical-results} and~\ref{sec:cache-results} examine canonical placement (C1.1) and Vulkan command reuse (C1.2), respectively. Section~\ref{sec:relocation-results} measures physical copying and placement costs common to C1 and C2. For concurrent buffer maintenance (C2), Sections~\ref{sec:single-capacity} and~\ref{sec:capacity-results} evaluate continuation beyond GPU KV capacity and admission with uncertain output length. Section~\ref{sec:maintenance-cost} compares ordinary maintenance and forced full drain, including device-local width transitions and protected future work. For out-of-order layer execution (C3), Section~\ref{sec:wave-results} examines attributed GPU execution during another request's CPU attention and the placement-policy control. The warm execution and limited external reference measurements characterize the integrated system (Section~\ref{sec:performance-results}). These experiments establish different properties of the three contributions; co-observation is not an isolated measurement of every mechanism.

The primary GPU is an RTX 5060 Ti; an Intel Arc A770 and an A770/RTX configuration provide device controls. Both discrete GPUs have nominal 16-GB VRAM. The host uses an AMD Ryzen 9 7950X (16 cores, 32 hardware threads), approximately 123 GiB of reported system memory and Linux 7.0.0-48-generic. The main serving model is Gemma 4 12B Instruct Q4\_K\_M with Q10 KV (the engine's quantized KV format), greedy decoding, 20 CPU threads and reasoning disabled. The principal managed GPU budgets are 12,288 and 14,720 MiB. Isolated width, numerical and single-request capacity controls use Llama 3.1 8B Instruct Q4\_K\_M with 32-bit floating-point (F32) KV and activations; the last reduces the managed budget to 6,144 MiB. Speculative/multi-token prediction is disabled. Automatic width has a 512-row ceiling; primary configurations explicitly select a 16,384-entry recorded compute cache per device. A separate continuous-service experiment includes a 4,096-entry configuration.

The earlier two measurement campaigns use the same Release (\texttt{d8a29bead}), with the ordinary compiled attention reader and two-bank pipeline with layer composition and prefill overlap when eligible. Mechanism controls match these settings because experimental admission and relocation options can otherwise alter pipeline selection. The later campaign uses Release \texttt{d113a8c61}, which includes the device-local workspace transitions and mapped host-segment growth of Section~\ref{sec:local-width-transition}. It supplies the direct joint-resizing trace, the matched two-GPU scope comparison, and supplementary mechanism fixtures. The latter campaign uses the same Gemma 4 12B Instruct Q4\_K\_M model with the ordinary runtime configuration, 16,384 cached recordings per device, 20 CPU threads, greedy generation with EOS enabled and no MTP assistant. Here EOS means end-of-sequence termination, and MTP denotes multi-token prediction. Its single-device managed budget is 9,728 MiB; its matched two-device budget is 4,864 MiB per GPU. We identify these campaigns separately rather than pool results across implementations. Dedicated relocation replays exercise two lowering paths outside inference, and diagnostic builds and fixtures are distinguished from normal service timing. The evidence package records effective configurations, measurement boundaries and repetitions.

Independent repetitions are processes or matched seed blocks (usually three); repeated requests within one process characterize warm execution, not independent restarts. The ordinary service timing includes initialization/first-use work as defined at each boundary. Normal runtime tuning is allowed and its effective budget and decisions are recorded. Time to first token (TTFT) is the time from the relevant submit or scheduled arrival to first output, and the native prefill span is first chunk entrance to final chunk exit, not a kernel-only timer. Server-sent events (SSE) deliver streamed output to the client. Inter-token latency (ITL) is measured at the stated native-event or client-stream boundary; a streamed output-bearing event may contain more than one token and need not correspond to a single native token commit. Detailed observer runs are identified separately from normal timing. Both fixed-window completion and censored tasks remain in the denominator. A residual 1-Hz GPU telemetry process ran during much of the measurement campaign; the timing includes this monitoring overhead, and the retained monitoring receipt identifies its scope (telemetry, not concurrent inference).

\begin{table}[!htbp]
\centering\small
\caption{Measurement provenance by result. E = earlier Release \texttt{d8a29bead}; L = later Release \texttt{d113a8c61}. Normal denotes service timing in the ordinary Release configuration (including runtime telemetry); detail denotes an instrumented or separately analyzed diagnostic. Mechanism fixtures and replays are not normal service repetitions.}\label{tab:evidence-provenance}
\begin{tabular}{@{}>{\raggedright\arraybackslash}p{.52\linewidth}p{.08\linewidth}>{\raggedright\arraybackslash}p{.32\linewidth}@{}}
\toprule
Result (section or table) & Release & Build / evidence class\\
\midrule
Width and history reuse, Section~\ref{sec:width-results} (excluding the joint-resize trace) & E & Normal service\\
Joint resizing, Section~\ref{sec:joint-resize-trace} & L & Normal service; separate inventory diagnostic\\
Canonical targets and tier transitions, Section~\ref{sec:canonical-results} & L & Planner fixture; inventory diagnostic\\
Cache and cohort shapes, Section~\ref{sec:cache-results} (before relocation witness) & E & Normal service; cohort/recording diagnostics\\
Physical relocation and recording reuse, Section~\ref{sec:relocation-replay-trace} & L & Directed RTX fixtures\\
Physical copying and placement cost, Section~\ref{sec:relocation-results} & E & Serving detail; separate copy-lowering and packing replays\\
Single-request capacity and admission, Sections~\ref{sec:single-capacity}--\ref{sec:capacity-results} & E & Normal service\\
Earlier scope controls, Tables~\ref{tab:scope-counts}--\ref{tab:gate-durations} & E & Normal service; identified detail events separately\\
Authorized work and local transitions, Section~\ref{sec:future-work-evidence} & L & Directed physical fixtures\\
Matched two-device service, Section~\ref{sec:lwt-service} & L & Normal service, two paired runs\\
CPU placement and calibrated peer progress, Section~\ref{sec:wave-results} & E & Normal service; separate detail runs and archived diagnostic reanalysis\\
Warm execution and external reference, Sections~\ref{sec:performance-results}--\ref{sec:external-reference} & E & Limited timing observer; common-client reference measurement\\
\bottomrule
\end{tabular}
\end{table}

\subsection{Pageless Buffer Relocation (C1): dynamic width and shared workspace}\label{sec:width-results}
The principal capacity-planning objective is a common inventory that can release temporary workspace to accommodate growing histories and reclaim workspace when memory pressure subsides. To exercise this behavior, we use the unknown-length workload described in Section~\ref{sec:capacity-results} at 12,288 MiB. All width configurations use adaptive residency with queued admission and the same task trace (AQ, adaptive queued admission; other policy labels are defined in Section~\ref{sec:capacity-results}). We contrast automatic width with fixed prefill aims of 128, 256 and 512 rows to illustrate the range of practical configurations within the measured implementation. Actual packed rows can be smaller for tails or mixed groups.

\begin{table}[!htbp]
\centering\small
\caption{Adaptive AQ with different prefill-width policies, RTX, 12,288 MiB. Three matched seeds, eight tasks each. TTFT is the median of process medians. All-task time is available only if every task finishes. All use the ordinary execution configuration.}\label{tab:current-mixed}
\begin{tabular}{lrrr}
\toprule
Policy & Natural finishes & TTFT (s) & All-task time (s)\\
\midrule
Automatic & 24/24 & 32.40 & 582.72\\
Fixed 128 & 24/24 & 33.56 & 574.83\\
Fixed 256 & 24/24 & 45.58 & 571.53\\
Fixed 512 & 20/24 & 224.95 & unavailable\\
\bottomrule
\end{tabular}
\end{table}

Fixed 512 increases sampled active CPU KV to 20--28 layers, compared with 8--9 in automatic operation. At this budget, permanently selecting the widest execution setting can therefore leave less capacity available for growing histories and result in more host-side work. Automatic width completes all 24 tasks; fixed 512 leaves four unfinished, and also has much higher observed TTFT. Fixed 128 and 256 are viable and modestly improve all-task time in this workload. The advantage of automatic configuration is thus not that changing the width always outperforms a well-chosen intermediate fixed width. Rather, it can adapt workspace demand as the workload changes, without the user's having to select one such width in advance. Separate mixed traces identify four same-request transitions from 8 to 256 funded prefill rows, demonstrating recovery of execution capacity during service instead of permanently imposing the narrowest requirement.

\begin{table}[!htbp]
\centering\small
\caption{Fresh-process Llama native prefill span (ms), F32 GPU KV, 14,720 MiB, 32 output tokens, three processes per cell; ordinary reader/pipeline settings. First-use recording and tuning are included.}\label{tab:current-width}
\begin{tabular}{lrrrrr}
\toprule
& \multicolumn{2}{c}{512 input tokens} & \multicolumn{3}{c}{2,048 input tokens}\\
\cmidrule(lr){2-3}\cmidrule(lr){4-6}
Device & W16 & W512 & W16 & W512 & Auto\\
\midrule
RTX & 4,325 & 11,396 & 15,170 & 12,503 & 5,073\\
A770 & 3,728 & 2,201 & 17,308 & 5,872 & 5,075\\
\bottomrule
\end{tabular}
\end{table}

\begin{figure}[!htbp]
\centering
\includegraphics[width=\linewidth]{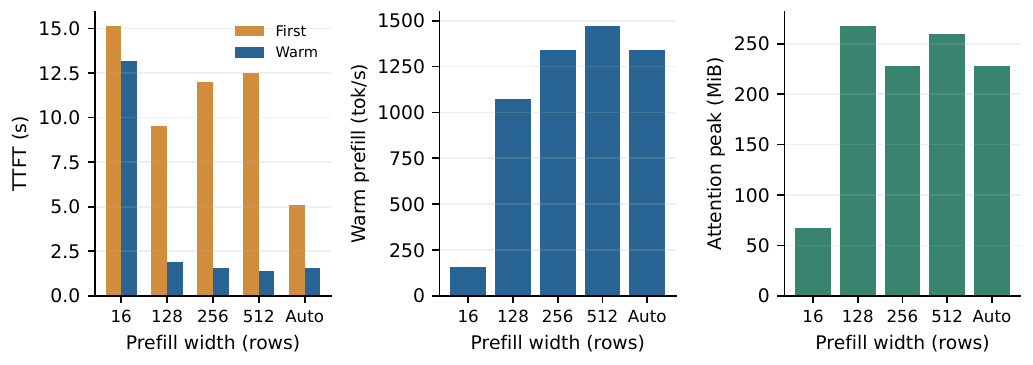}
\caption{Ordinary isolated Llama controls: first-use and confirmed warm TTFT, warm prefill rate, and observed attention-workspace allocation peak. Each width has three independent processes; automatic executes 256-row chunks in this fitting case. Workspace counters are allocation peaks, not the whole device footprint.}\label{fig:warm-width}
\end{figure}

To examine the complementary fitting regime and distinguish first-use cost from sustained execution, each isolated RTX width is also tested in three independent processes with six independent 2,048-ID requests, no prefix reuse and separate command-cache counters. In these runs, requests 4--6 follow two consecutive requests with zero cache misses and zero evictions. Table~\ref{tab:warm-width} reports medians of process medians; Figure~\ref{fig:warm-width} shows the corresponding performance and measured attention-workspace peak. The automatic controller in this case executes 256-row chunks. It achieves 91.0\% of fixed-512 warm prefill throughput, and the observed first-use TTFT is 5.08 s versus 12.53 s with fixed 512. Both width and initial preparation can affect the cold result; the cause of this difference is not isolated. The measurements characterize the observed configurations, whereas the same automatic controller chooses differently under mixed pressure as Table~\ref{tab:current-mixed} shows.

\begin{table}[!htbp]
\centering\small
\caption{Ordinary RTX configuration, 2,048 input IDs, Llama F32 KV, 14,720 MiB. Three independent processes per configuration, three confirmed warm requests per process. Prefill rate is input count divided by native prefill span.}\label{tab:warm-width}
\begin{tabular}{lrrr}
\toprule
Width & First TTFT (s) & Warm TTFT (s) & Warm prefill (tok/s)\\
\midrule
16 & 15.171 & 13.202 & 155.15\\
128 & 9.545 & 1.917 & 1,070.81\\
256 & 12.016 & 1.537 & 1,338.17\\
512 & 12.527 & 1.402 & 1,473.87\\
Automatic & 5.084 & 1.533 & 1,341.42\\
\bottomrule
\end{tabular}
\end{table}

The measured attention-workspace allocation peaks in the confirmed warm control are 67.03 MiB for width 16, 227.50 MiB for automatic (executing 256 rows), and 260.00 MiB for width 512. These values are derived from the existing warm-control records used in Figure~\ref{fig:warm-width}; they are not total workspace sizes or measurements of bytes simultaneously released. They give a scale for the capacity trade-off. For the same F32-KV Llama model, Equation~\ref{eq:capacity-kv-per-token} gives 256 KiB of valid KV per token across all stored layers. A release of 192.97 MiB (the difference between the two extreme attention-allocation peaks), if fully available to valid KV, would therefore correspond to about 772 additional token positions. This is an illustrative capacity conversion, not a measured maximum-context increase, and actual attainable length also depends on other workspaces, transition peaks, alignment and placement. The mixed-workload and width-recovery observations above demonstrate realized changes in configuration; a direct controlled comparison of the maximum context attainable with static workspace reservation and with joint resizing remains to be measured.

History retention is exercised separately. In three matched G/G0 processes per arm with the same live parent and child inputs, G reuses a median 507 input tokens and has median child TTFT 0.905 s; G0 reuses none and requires 9.778 s. Output hashes agree in the child control. The AQ control reuses 507 tokens with median child TTFT 0.895 s. The G0 option disables idle eviction as well as relocation, so this is evidence for the integrated retention policy's benefit, not a stand-alone compaction speedup.

\subsubsection{Joint resizing during service}\label{sec:joint-resize-trace}
\begin{figure}[!htbp]
\centering
\includegraphics[width=\linewidth,height=0.79\textheight,keepaspectratio]{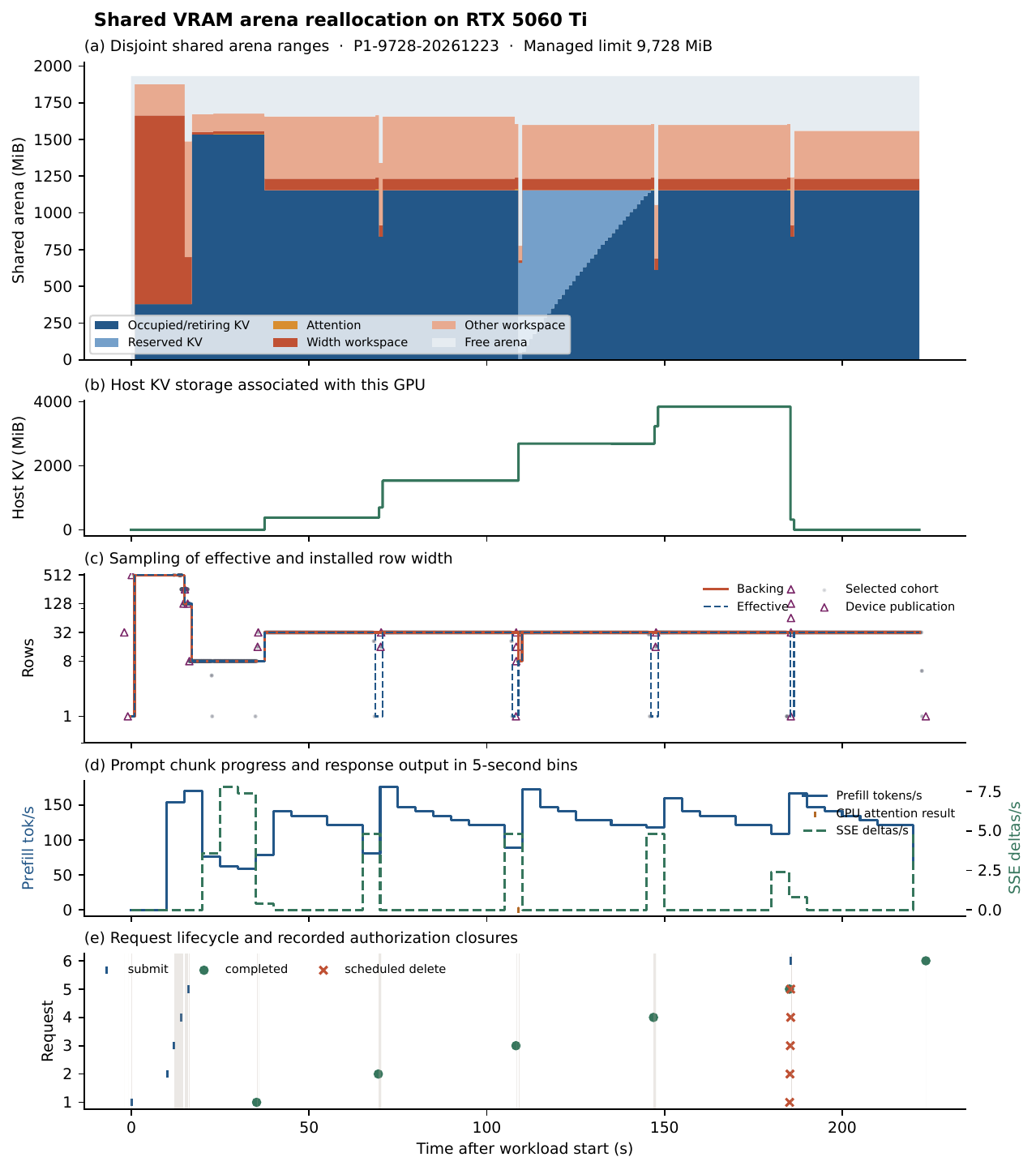}
\caption{Joint buffer resizing in a normal Release run on RTX 5060 Ti, Gemma 4 12B Q4\_K\_M, managed limit 9,728 MiB. (a) Disjoint allocated and free ranges in the shared GPU arena, not total GPU consumption; (b) associated host KV storage; (c) sampled effective and installed row widths, selected cohorts and publications; (d) five-second prefill and output-delivery rates; (e) request arrivals, completions, history deletions and authorization closures. All panels share the host monotonic time axis.}\label{fig:joint-resize-trace}
\end{figure}

To observe actual redistribution of capacity rather than compare peaks from separate executions, we run Gemma 4 12B on the RTX 5060 Ti at a 9,728-MiB managed limit, with adaptive KV residency, queued admission and automatic width (8--512 rows for prefill). After a common warm-up, five saved inputs arrive according to a fixed trace. After all five complete, their retained histories are explicitly released and a sixth long input is submitted. All three independent Release processes on the later implementation complete all six requests, each with 27,049 native prefill tokens and 208 output tokens, in 222.1--223.5 s from workload start to completion. Figure~\ref{fig:joint-resize-trace} shows the first normal run satisfying the predeclared trace criteria.

The width begins at 512 rows, contracts to 8 rows as KV demand rises, and settles predominantly at 32 rows during the remaining workload. GPU KV allocations replace much of the initial width-dependent workspace; as the GPU inventory becomes constrained, host KV storage grows to approximately 3,844 MiB. After the five retained histories are deleted, host allocation falls, and the backing briefly grows from one row to 256 before returning to 32 for the final prefill. This publication is not a sustained 256-row execution. The trace distinguishes occupied or retiring KV allocations, reserved KV, attention workspace, width-dependent workspace, other execution storage and free ranges in the common arena. These disjoint allocations do not include all device memory, and allocated KV is not necessarily valid payload.

We additionally instrument the same workload in a separate diagnostic Release build to identify changes of purpose at exact offsets in the same physical arena buffer. All six requests again finish. At layout publication 10, the execution workspace decreases by 384,500,736 bytes (366.69 MiB). We track 80,153,600 released workspace bytes that subsequently become occupied KV by publication 20. From the separate before/after comparison at publication 11, 338,821,120 bytes (323.12 MiB) are similarly tracked into KV by publication 20. These extents are disjoint within each comparison but may overlap across comparisons, so their counts must not be added. Publication 176 includes 1,215,385,600 bytes of physical copies and a directly observed same-publication reassignment of 11,264 workspace bytes to occupied KV; its host-observed interval from copy submission to fence confirmation is 6.235 ms. This interval is not a GPU-timestamp copy-body measurement. The before/after range inventory provides direct evidence that physical memory previously used as a non-KV workspace becomes available for KV: the new capacity is obtained from the same arena rather than from an independently provisioned KV pool. The diagnostic does not recover exact valid-payload sizes at every publication.

\subsection{Canonical Placement (C1.1): source-independent targets and tier changes}\label{sec:canonical-results}
We exercise the canonical tier planner of Section~\ref{sec:canonical-placement} on the later implementation by holding logical demand, resource budget and candidate eligibility fixed while varying the four requests' initial tier, source allocation size and retained ranges, owner and generation, and input order. The test enumerates 24 permutations and 16 source-tier vectors, for 384 inputs to the same deterministic fixture. For all 384 it selects requests 1, 2 and 4 for GPU residency and request 3 for host residency. This tests the source-independent tier-target property; it is not an assertion that the absolute byte offsets or fixed-region constraints of independently running services coincide. It also does not measure the migration rate of a different placement policy.

The separate shared-arena diagnostic of Section~\ref{sec:joint-resize-trace} observes 216 GPU-to-host and 38 host-to-GPU physical-layer residency publications. All 38 promotions can be correlated with prior CPU attention and a subsequent completed all-GPU decode operation for the same request and epoch; these events concern two requests, rather than 38 independent trials. For example, request 4 completes attention on the CPU at physical layer 25, transfers 45,056 bytes to GPU storage, and publishes the new placement after a 53-microsecond transfer-settlement interval. It subsequently completes the all-GPU token path and finishes with 24 generated tokens. The recorded all-GPU completion requires all its applicable KV layers to be GPU-resident. The result demonstrates that a tier change is followed by a corresponding change in computation, rather than treating host memory only as a suspended-history store. Not every demotion can be joined to a later CPU invocation in the trace; evictions and host scratch for physical relocation are excluded. These two observations separately test the placement rule and its use in dynamic per-layer execution.

\subsection{Vulkan Command Reuse (C1.2): cache and cohort shape}\label{sec:cache-results}
We compare the default 4,096-entry cache and an explicit 16,384-entry cache on RTX using two matched pairs of independent 720-s processes using the ordinary execution configuration. Six waves, scheduled 120 s apart, each contain six independent requests with varied input lengths. All 36 finish in every run; no generation warm-up is excluded. Arrival-group TTFT and cache-counter deltas for predeclared windows are separate metrics.

\begin{figure}[!htbp]
\centering
\includegraphics[width=\linewidth]{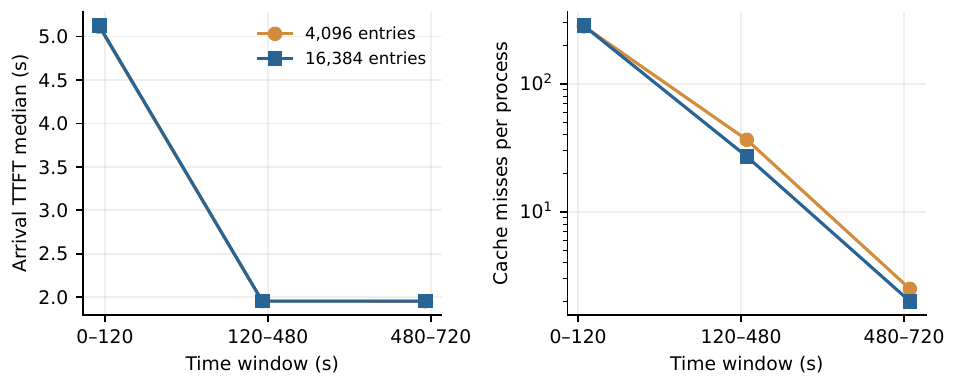}
\caption{The same 12-minute mixed workload with the default and enlarged command cache (two paired processes per arm). Early TTFT is higher as the service begins recording; late misses become sparse. All four processes have zero evictions.}\label{fig:cache}
\end{figure}

Median TTFT for the first 120-s arrival group is 5.10--5.14 s across the four runs, compared with 1.953--1.955 s at 480--720 s. Initial-window misses number 280--284 per run; late misses number 1--4, with hit fractions above 99.99\%. All four complete without eviction. Enlarging the cache gives no measurable benefit in this workload, and the improvement through time cannot be assigned solely to recording rather than other first-use work. The default suffices for this trace; the explicit 16,384-entry setting is not a claim of optimality for arbitrary traffic.

The limited scheduler traces identify 16,068 actual entrances: 13,648 prefill-only, 2,339 decode-only and 81 mixed. No observed entrance contains more than one prefill member. In the measured subset, 60 mixed entrances occur on RTX and 21 in the dual-device control. This demonstrates the shape restriction and use of mixed roles. The fraction of all eligible opportunities filled is not recoverable uniquely. A separate command diagnostic contains 300 misses and 300 distinct complete per-device key fingerprints, all absent keys. These are observed misses, not an inventory of every realized or possible shape. The composition bound in Equation~\ref{eq:cohort-diversity} and the scheduler restriction motivate regularized grouping; a separate throughput ablation of the rule or full re-recording is not present.

\subsubsection{Vulkan command reuse across physical relocation}\label{sec:relocation-replay-trace}
Aggregate command-cache hit fractions do not establish that a recording survives relocation of its operands. We therefore instrument the standard split-attention execution fixture on the physical RTX 5060 Ti in the later Release diagnostic build. Two cases, F32 and Q10 KV, exercise the relocation of a non-KV workspace used for compiled attention partial outputs. One compatible post-relocation selection per format is traced. We correlate the operand's actual old and new byte offsets, allocation generation, copy, recording identity and generation, exact compatibility encoding, recording capacity and execution result.

\begin{table}[!htbp]
\centering\small
\caption{Direct reuse after physical relocation of an attention workspace on RTX. One compatible execution per KV format; generation identifies the retained recording, and New counts new compatible recordings. Offset and total physical copy bytes are distinct. Each output satisfies the independent attention oracle (absolute tolerance 0.001).}\label{tab:relocation-replay-trace}
\begin{tabular}{@{}lrrrrrr@{}}
\toprule
KV & Old off. (B) & New off. (B) & Copy (B) & Generation & New & Oracle values\\
\midrule
F32 & 459,008 & 393,216 & 144,960 & $3\to3$ & 0 & 2,048\\
Q10 & 211,200 & 178,176 & 71,776 & $16\to16$ & 0 & 1,024\\
\bottomrule
\end{tabular}
\end{table}

\begin{figure}[!htbp]
\centering
\includegraphics[width=\linewidth]{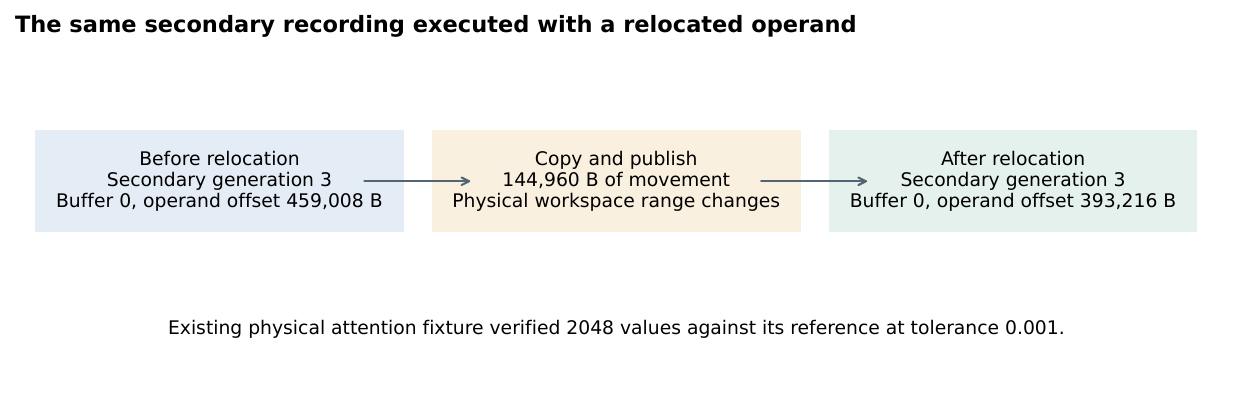}
\caption{The F32 physical relocation and reuse witness. The split-attention output operand changes extent and offset while the retained compute recording generation remains unchanged. The post-relocation result agrees with the independent oracle on all 2,048 checked values. Table~\ref{tab:relocation-replay-trace} also reports the Q10 fixture.}\label{fig:relocation-reuse-witness}
\end{figure}

In both cases the physical location and extent generation change, while the compatible recording and its generation remain unchanged (3 to 3 for F32 and 16 to 16 for Q10). Both executions use updated argument ranges, avoid new compatible compute recordings, and pass their independent numerical comparisons (Table~\ref{tab:relocation-replay-trace}). Figure~\ref{fig:relocation-reuse-witness} illustrates the directly observed change in operand ranges. These are two uses of a current retained secondary, not shared-LRU retrievals. They specifically demonstrate the preservation of compatible recorded computation after physical relocation of a non-paged workspace, rather than unchanged-address reuse. The fixture does not establish how frequently this occurs during service, nor does it exercise relocation of a KV operand in a distinct secondary. Changes that require incompatible launch geometry remain separate from relocation of the operands.

\subsection{Physical relocation and placement costs (C1--C2)}\label{sec:relocation-results}
The preceding capacity, placement and recording-reuse experiments demonstrate the kinds of adaptation provided by the storage architecture. A concern with implementing that adaptation using contiguous regions in place of paged allocation is whether moving a large payload is an acceptable cost. In the instrumented serving traces, including the synchronization-scope controls, 18 movement records report a GPU write amplification value (median 1.000, maximum 1.044); the instrument uses logical GPU writes per declared moved-extent byte. Eight identified observer copy bodies have median 6.07 ms and maximum 18.39 ms. Of these, the three under the ordinary scope policy take 1.12, 2.30 and 8.91 ms. These copy durations are not the entire inference interruption and do not bound unobserved events. Section~\ref{sec:maintenance-cost} reports the synchronization and inference-gap costs separately.

To quantify larger moves independently of inference, we use six captured placement geometries and replay them with the host-assisted defragmentation cycle-cutting procedure (DCC; Appendix~\ref{app:copy-details}) and the GPU-only general-permutation lowerer in the same executable. DCC resolves overlapping moves in dependency order, using granted device scratch or temporarily saving selected unread data in CPU memory when device scratch is insufficient. Such host staging is distinct from KV demotion: the saved contents are restored to their final GPU locations before publication. This is a supporting copy-lowering choice, not a different architecture. Three geometries contain high-amplification dependent moves, one is simple fitting relocation, and two are small controls (an isolated shift and a single cycle). Each geometry has five matched trials with identical source/destination intervals and initial scratch grants. Byte verification takes place outside the timed region, which spans planning through the copy fence. This experiment evaluates a supporting copy-lowering optimization in the same architecture, not alternative end-to-end serving systems. Both arms predate the integration of the compressed planner~\cite{shibata-interval-relocation}. In particular, the GPU-only control executes the general permutation algorithm, not the compressed dependency graph.

\begin{table}[!htbp]
\centering\small
\caption{Absolute physical relocation costs and matched lowering controls (five pairs per layout). GPU write amplification is logical GPU writes divided by changed payload. Payload and staging use decimal MB. Host staging is payload in each direction, not their sum. Time includes planning, scratch allocation, recording, submission and copy fence.}\label{tab:current-movement}
\begin{tabular}{lrrrrrr}
\toprule
& Payload & \multicolumn{2}{c}{GPU write amp.} & \multicolumn{2}{c}{Total time (ms)} & Host MB\\
\cmidrule(lr){3-4}\cmidrule(lr){5-6}
Layout & (MB) & GPU only & DCC & GPU only & DCC & DCC\\
\midrule
Pressure A & 4,023.14 & 17.526 & 1.005 & 591.27 & 80.74 & 211.8\\
Pressure B & 4,027.62 & 17.215 & 1.003 & 503.11 & 110.41 & 334.4\\
Pressure C & 4,072.34 & 17.823 & 1.028 & 408.83 & 92.38 & 289.7\\
Fitting & 461.73 & 1.000 & 1.000 & 2.93 & 2.91 & 0\\
Isolated shift & 0.016 & 1.001 & 1.001 & 0.59 & 0.60 & 0\\
Single cycle & 100.66 & 2.667 & 1.000 & 2.08 & 9.80 & 33.6\\
\bottomrule
\end{tabular}
\end{table}

\begin{figure}[!htb]
\centering
\includegraphics[width=\linewidth]{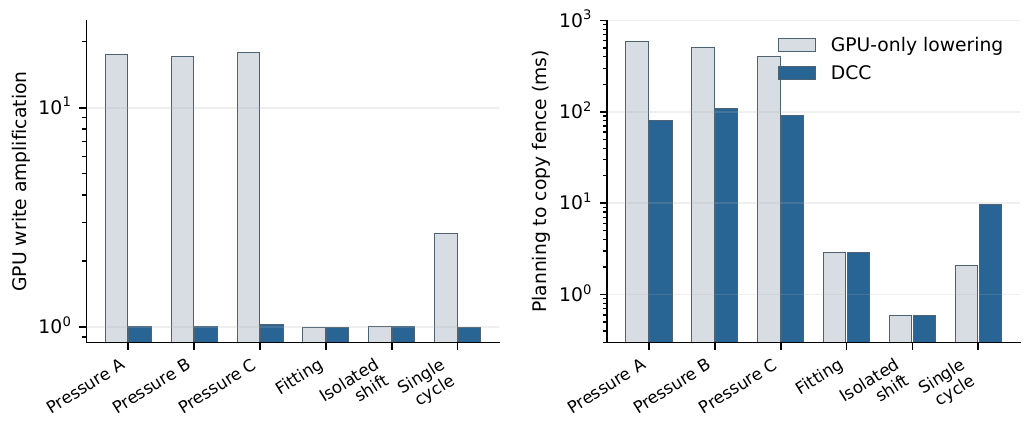}
\caption{Median logical GPU write amplification and end-to-fence time for the supporting copy-lowering control. The three pressure geometries benefit from avoiding repeated permutations; the single-cycle control is slower with host staging. Logarithmic axes retain the small controls.}\label{fig:dcc}
\end{figure}

Moving 461.73 MB in the fitting replay takes 2.91 ms. The three pressure layouts each move approximately 4 GB, roughly one quarter of nominal 16-GB device capacity, in 80.74--110.41 ms with DCC. Pressure A changes 4.023 GB of valid payload, but the GPU-only program emits 70.508 GB of writes. DCC writes 4.043 GB and stages 211.8 MB in each host-transfer direction. Time falls from 591.27 to 80.74 ms, a 7.3-fold improvement; the other high-amplification geometries improve by 4.6 and 4.4 times. The largest recorded host-scratch allocation among all six replay geometries is 334,411,664 bytes (318.92 MiB, 8.30\% of the corresponding 4.028 GB moved payload in Pressure B), including allocation rounding. This is the observed maximum in the replays, not a general upper bound. The fitting copy is unchanged, whereas host staging slows the single-cycle control. GPU write amplification measures only one part of the cost; host allocation, transfer, and command initialization also affect latency. Together with the ordinary serving results, these replays demonstrate that pathological repeated writes need not be inherent to joint contiguous allocation. The lowering itself is a supporting optimization; the architecture's contribution concerns joint resizing and protected-region-aware inference execution.

\subsubsection{Placement metadata cost}\label{sec:planning-results}
The \textsc{Pack} benchmark covers 80 geometries with three independent processes and 100 timed calls per geometry per process after host warm-up. In the fitting one-buffer, one-free-extent, one-compatibility-group case, median process medians are 0.531 and 96.081 microseconds for 8 and 1,024 streams, respectively. The largest observed process median among fitting 1,024-stream geometries is 576.251 microseconds. This quantifies the practical planning cost for the captured instances rather than deriving complexity from timing. Inventory capture, copy lowering, driver calls, GPU traffic and synchronization remain separate.

\subsection{Concurrent Buffer Maintenance (C2): completion beyond GPU KV capacity}\label{sec:single-capacity}
The previous experiments show how memory allocation can adapt while preserving useful prefill performance. The next question is whether inference can proceed when even reallocating all available managed GPU capacity to histories is insufficient. A comparison between admission policies alone cannot distinguish a true storage-capacity benefit from an implementation that merely rejects an otherwise fundable request. We therefore construct two single-request cases that have more valid KV history than can fit within the managed GPU budget even without other requests or workspace. For the measured Llama model, 32 layers retain the full past sequence, with eight KV heads, 128 elements per K and V head and four bytes per element. Thus the uncompressed persistent history requires
\begin{equation}
b_{\mathrm{KV}}=32\cdot 8\cdot(128+128)\cdot4
=262{,}144\ \mathrm{bytes/token}.
\label{eq:capacity-kv-per-token}
\end{equation}
This geometry is obtained from the same model file in the GGUF format (a model-weight and metadata container) used in both arms. For a managed GPU budget $B$ and GPU weights $W$, an optimistic upper bound on GPU-resident valid KV is $B-W$, since all workspaces, alignment slack and other demands only reduce the capacity available to histories. Here $B=6{,}144$ MiB, $W=4{,}685.30$ MiB and $B-W=1{,}458.70$ MiB. This is the configured model-resource budget, not the physical installed VRAM or every driver/runtime allocation. The model's context limit is 131,072 and the test permits 12,288 prompt and completion tokens; neither of the input lengths approaches these limits. No prompt history is reused.

The 5,888- and 8,192-token inputs require 1,472 and 2,048 MiB of valid input KV, respectively. The same ordinary reader/pipeline configuration is used in the GPU-only and adaptive services. Both long GPU-only requests are refused by the empty physical-layer pool's lifetime-capacity check and both services close normally. A 2,048-token GPU-only control also encounters this check in the ordinary configuration: that shorter history is below the optimistic bound, but the actual pool and workspace accounting are more restrictive. The upper bound and the history-size calculation in Equation~\ref{eq:capacity-kv-per-token}, rather than the short-case refusal, establish why the two longer complete histories exceed the available managed capacity. The short adaptive control generates 32 IDs matching a separate numerical qualification on the same release.

\begin{table}[!htbp]
\centering\small
\caption{Single-request capacity test, RTX 5060 Ti, managed GPU budget 6,144 MiB, Llama 3.1 8B, F32 KV. The optimistic valid GPU-KV bound is 1,458.70 MiB. Each long adaptive request is allowed to finish without a fixed deadline. CPU KV peaks describe observed active storage allocations, not necessarily completely valid history.}\label{tab:single-capacity}
\begin{tabular}{r r l r r r}
\toprule
 Input & Input KV & GPU-only & Output & TTFT & Request total\\
 tokens & MiB & admission & tokens & (s) & (s)\\
\midrule
5,888 & 1,472 & Refused & 32 & 238.81 & 241.87\\
8,192 & 2,048 & Refused & 32 & 714.88 & 720.45\\
\bottomrule
\end{tabular}
\end{table}

\begin{figure}[!htb]
\centering
\includegraphics[width=\linewidth]{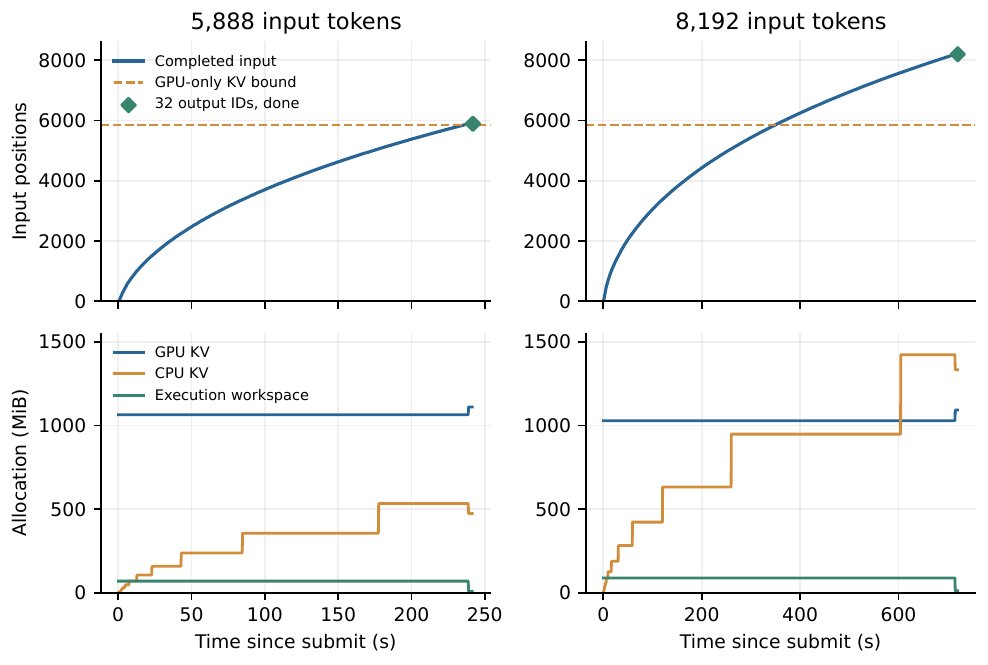}
\caption{Progress of the two separate single-request adaptive runs. The upper panels show completed input positions and mark output completion; the optimistic GPU-only history limit (5,834 complete input positions) is crossed during prefill. The lower panels show simultaneously sampled active GPU and CPU KV storage allocations and execution workspace; allocations are not the same as valid history and are not added to the bound. The running width is eight rows in both runs.}\label{fig:single-capacity}
\end{figure}

Table~\ref{tab:single-capacity} and Figure~\ref{fig:single-capacity} demonstrate actual completion, not merely progress at a timeout. Both adaptive runs process the entire input, cross the history bound by the completed 5,840-token chunk, generate 32 output IDs, report normal terminal and close with return code zero. The peak active CPU-KV allocations are 533.25 and 1,422.00 MiB. Recorded CPU-attention layer completions total 6,624 and 16,384 in prefill, plus 248 and 465 in decode, respectively; the traces thus establish actual CPU use rather than merely unused CPU reservations. The observed eight-row execution mode and substantial CPU work characterize a slow, highly constrained operating regime. We do not claim that latency at this budget is comparable to an all-GPU case with more capacity. The examples demonstrate that the service can adjust its configuration and continue without restarting or requesting a different user-specified width. They do not imply that every GPU-only system using other KV encodings or budgets would reject the same text, nor do they establish numerical equivalence of long-input outputs to an unavailable all-GPU control.

\subsection{Admission with uncertain output length (C1--C2)}\label{sec:capacity-results}
The operational experiment compares full-task completion rather than a single successful generation attempt. A GPU-only policy that reserves capacity for an explicit maximum sequence length requires a user estimate. We give capped configurations a coarse preassigned expected generation length $E$, initial limit $2E$, and successive limits $4E$ and $8E$ on an observed length termination. A retry starts over from the original input after synchronous reclamation of the previous response and rejoins the queue. Failed output, repeated prefill and waiting are charged to the original task. A capacity wait is not a new attempt; a loop suspicion, capacity failure or model-limit failure does not automatically trigger a length retry.

Each process receives eight finite tasks (two short, three medium, three long), with preassigned $E$ of 128, 512 and 1,024 tokens, respectively. These include explanations, comparisons and finite translations; three longer translation tasks can exceed the initial estimate. Input, estimates and arrival trace are frozen before measurement. Every arm uses the same 600-s window from first scheduled arrival. A natural completion denotes the observed stop reason with output, not an independent semantic correctness judgment. The suite deliberately exercises underestimation, not its prevalence in all workloads.

\begin{table}[!htbp]
\centering\small
\caption{Admission configurations. All four queue on capacity; G0 disables relocation and idle GPU-KV eviction under the implemented experiment option. AI uses immediate adaptive admission in known-quota or diagnostic controls.}\label{tab:admission-policy}
\begin{tabular}{lp{0.29\linewidth}p{0.47\linewidth}}
\toprule
Arm & Residency and relocation & Output-bound policy (operational workload)\\
\midrule
AQ & Adaptive, enabled & Request bound omitted; server and model limits remain\\
AQR & Adaptive, enabled & $2E$, then $4E$, then $8E$ on length\\
G & GPU-only, enabled & Same guessed bound and retry rules as AQR\\
G0 & GPU-only, disabled & Same guessed bound and retry rules as AQR\\
\bottomrule
\end{tabular}
\end{table}

The AQR arm controls for the same guessed bounds and restarts under adaptive placement, isolating the operational advantage of allowing accepted history to grow from a comparison that changes both placement and limits. GPU-only funds the declared lifetime; adaptive admission uses presently known demand and can revise residency as it grows. Completed retained history and temporary host copy scratch are not active CPU attention.

\begin{table}[!htbp]
\centering\small
\caption{Natural finishes within each 600-s window, over three matched eight-task processes per budget (RTX). AQ/AQR use ordinary-configuration runs from one campaign; G/G0 use matched execution settings from the other. All 24 tasks remain in the denominator.}\label{tab:admission-tradeoff}
\begin{tabular}{lrrrr}
\toprule
Budget (MiB) & AQ & AQR & G & G0\\
\midrule
12,288 & 24/24 & 15/24 & 18/24 & 18/24\\
14,720 & 24/24 & 15/24 & 15/24 & 15/24\\
\bottomrule
\end{tabular}
\end{table}

\begin{figure}[!htbp]
\centering
\includegraphics[width=\linewidth]{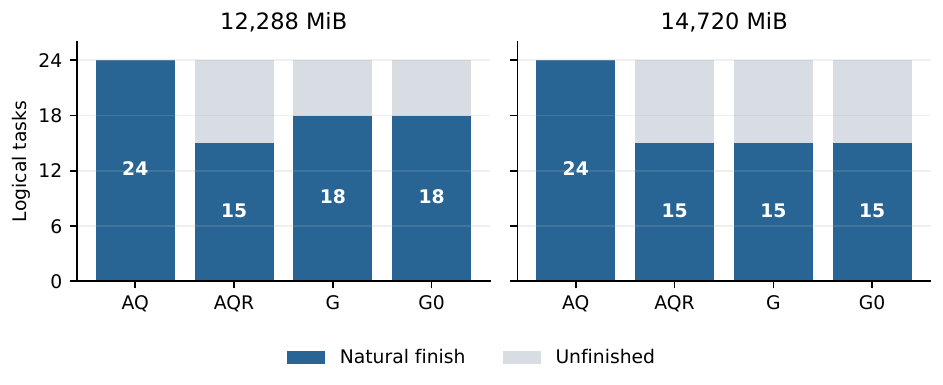}
\caption{Natural completions and unfinished tasks in the controlled unknown-length workload. Each bar represents three paired processes; the deadline is not reset for failed attempts.}\label{fig:operational}
\end{figure}

In each budget and capped arm there are 33 attempts for 24 logical tasks and 18,432 discarded output tokens. AQ has 24 attempts and no discarded output. AQ completes all eight tasks per process in 558.75--588.31 s at the lower budget and 535.60--557.07 s at the higher budget. Peak sampled active CPU KV layers for AQ are 8--9 at the lower budget and zero at the higher budget. The high-budget benefit therefore comes from not imposing a guessed short output bound, rather than from CPU attention. The G/G0 relocation intervention alone does not raise the completion count in these runs. For tasks completing on both G/G0 arms, 24 of 32 text hashes and 25 of 32 generated-token counts match; the completion result measures the whole policy and is not a fixed-token numerical equivalence test. The A770 control at 12,288 MiB completes 13/24 (AQ) versus 11/24 (G).

A second workload presents 24 requests per process with identical 32/64/96-token quotas, no length retries and the same 600-s observation window. At 12,288 MiB, AQ, G and G0 each complete 72/72; AI completes 64/72. At 14,720 MiB all four complete 72/72. At the lower budget the median of process TTFT medians is 44.72 s (AQ), 61.66 s (G), 47.00 s (G0) and 167.84 s (AI). AI reaches 46--48 sampled active CPU layers, whereas AQ and G have none. The G/G0 quota controls match generated-token counts for all 144 common completed requests, with 129 matching text hashes. Adaptive queuing can avoid funding excessive slow CPU work concurrently; it need not make equal known-length work faster than GPU-only. A separate effect is that the realized compiled-reader fraction can differ when the memory policy changes eligibility and execution shape, despite matching the requested pipeline settings. We therefore report this as a whole-policy comparison, rather than attributing every latency difference to copying. These results distinguish operational flexibility concerning the lifetime bound from performance with known finite work.

\subsection{Concurrent Buffer Maintenance (C2): inference progress and synchronization}\label{sec:inference-pause-results}\label{sec:serving-relocation-results}\label{sec:maintenance-cost}
To evaluate the synchronization cost of rearranging contiguous storage, we compare normal scope with forced full drain under matched reader, bank, layer-composition and overlap settings. In the fitting RTX GPU-only control, six finite requests are run in three independent processes for each scope policy. Normal scope grants and publishes three local growth repairs and records 36 exclusive entries; forced full drain grants none and records 39 exclusive entries. All three defragmentations in the normal fitting control use the local route, and all three in the forced-drain control use the required-layout full gate. All 18 requests complete in both arms, and their median process TTFTs are both about 4.26 s. The A770 normal-scope control also observes one local growth publication per process, with three defragmentations in total. In the CPU-pressure queued adaptive control, both arms finish 15/15 without sampled active CPU attention or local growth grants, and neither performs defragmentation. The immediate-admission pressure control (one paired seed) instead finishes five of five in normal scope and two of five in forced drain; the other three meet a transport deadline without completion. Active CPU residency and realized work differ there; this is a whole-policy observation and not an isolated effect of scope on equal output. A scoped grant changes the synchronization boundary, not the GPU's physical ability to execute copy and compute simultaneously.

\begin{table}[!htbp]
\centering\small
\caption{Observed repair and maintenance counts in the normal (non-observer) scope controls. Defrag is the device defragmentation-counter delta, local is the number of published local growth repairs, and width and other-full are full-scope gates classified by their trigger. Unknown denotes a required-layout gate whose scope is unobserved. The A770 control is from the first measurement campaign; the RTX arms are configuration-matched controls.}\label{tab:scope-counts}
\begin{tabular}{lrrrrrr}
\toprule
Control & Runs & Defrag & Local & Width & Other-full & Unknown\\
\midrule
RTX fitting, normal & 3 & 3 & 3 & 36 & 0 & 0\\
RTX fitting, forced & 3 & 3 & 0 & 36 & 3 & 0\\
RTX queued, normal & 3 & 0 & 0 & 12 & 0 & 0\\
RTX queued, forced & 3 & 0 & 0 & 12 & 0 & 0\\
RTX immediate, normal & 1 & 2 & 0 & 12 & 1 & 1\\
RTX immediate, forced & 1 & 2 & 0 & 12 & 2 & 0\\
A770 fitting, normal & 3 & 3 & 3 & 36 & 0 & 0\\
\bottomrule
\end{tabular}
\end{table}

Table~\ref{tab:scope-counts} separates the frequency of changing the shared execution width from that of physical repair. In the ordinary-scope RTX subset, 60 of the 61 classified full-scope gates are width changes; the remaining full-scope gate concerns a required layout. These counts are not a denominator of failed local repair attempts. The fitting RTX local repairs each copy 461.73 MB and their observed scoped-repair host elapsed intervals are 2.86--3.00 ms; the three A770 fitting repairs of the same payload take 3.70--3.88 ms. Two additional independent detailed RTX processes observe one local publication each (461.73 and 213.84 MB, with host intervals 2.92 and 1.70 ms). The latter is the immediate-admission pressure observer, although the corresponding normal pressure process records no local growth publication. These measurements demonstrate successful scoped execution on the observed instances, but the normal pressure sample is small, and the traces do not enumerate every local feasibility probe or refusal. In particular, two physical submission cutoffs in the normal immediate-admission process cannot be counted as two successful scoped repairs.

\begin{table}[!htbp]
\centering\small
\caption{Absolute inference-gap and GPU-copy durations of identified events in detailed observer runs, including a full-drain boundary control. Each row is one observed event, not an aggregate over all repairs.}\label{tab:current-gaps}
\begin{tabular}{lrr}
\toprule
Control & Inference gap (ms) & Copy (ms)\\
\midrule
RTX fitting, normal scope & 14.621 & 2.297\\
RTX fitting, forced full drain & 22.445 & 2.295\\
RTX pressure, normal scope & 30.975 & 1.115\\
RTX pressure, forced full drain & 41.023 & 18.393\\
\bottomrule
\end{tabular}
\end{table}

Table~\ref{tab:current-gaps} separates moving bytes from the surrounding queue interval. In the fitting details, output and work agree with their corresponding normal runs. The observed fitting gap is shorter under normal scope despite nearly identical copy time, providing a direct witness of the difference in execution boundaries. In the three corresponding normal fitting processes per arm, each has 265 SSE delivery intervals outside observed maintenance and one overlapping interval. The outside median is about 40.0--40.2 ms and p99 ranges from 95.8 to 99.2 ms across the six processes. The three overlapping intervals are 55.6--56.0 ms (normal scope) and 61.6--64.3 ms (forced drain). This gives the comparison a nonmaintenance baseline, but three attached events per arm cannot establish a general tail-latency improvement. The CPU-pressure observations have different realized work and are not a matched-copy timing comparison. The number of requests affected by a gate and the duration of that gate are likewise distinct from an observed GPU idle interval.

\begin{figure}[!htbp]
\centering
\includegraphics[width=\linewidth]{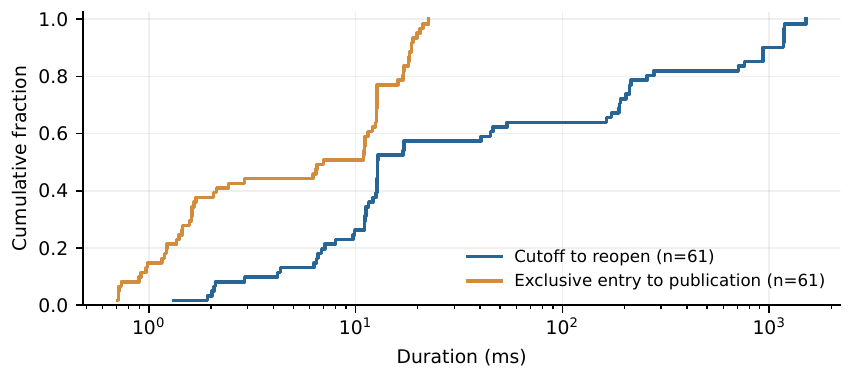}
\caption{Empirical cumulative distributions of 61 full-scope maintenance gates in normal runs using the ordinary synchronization-scope policy. The gate interval includes previously authorized work that drains before exclusivity. Forced-full-drain and detailed-observer runs are excluded from this distribution.}\label{fig:maintenance}
\end{figure}

A full-scope gate closes new entrances, drains prior authorized work, obtains exclusive authority, publishes the replacement layout and reopens. We summarize the 61 complete gates from normal RTX fitting and pressure runs using the ordinary scope policy (60 width changes and one required-layout repair). This subset excludes forced-full-drain controls and detailed-observer runs. Table~\ref{tab:gate-durations} reports drain, exclusive work and the complete gate, and Figure~\ref{fig:maintenance} shows the distribution of the whole gate and its exclusive interval.

\begin{table}[!htbp]
\centering\small
\caption{Absolute full-scope gate timing in normal runs under the ordinary scope policy ($n=61$ events across the observed RTX fitting and pressure configurations). Values are milliseconds; p95 uses nearest rank. Event observations are not independent process repetitions.}\label{tab:gate-durations}
\begin{tabular}{lrrr}
\toprule
Interval & Median & p95 & Maximum\\
\midrule
Drain prior authorized work & 5.88 & 1,160.40 & 1,488.98\\
Exclusive entry to publication & 7.01 & 19.81 & 22.59\\
Cutoff to reopen & 12.79 & 1,179.38 & 1,507.01\\
\bottomrule
\end{tabular}
\end{table}

The longest ordinary-scope gate is a width transition spending 1,488.98 ms draining earlier work and 18.02 ms from exclusive entry to publication; no movement marker is recorded during it. Thus a long entrance closure is not equivalent to a long compaction or to a wholly idle GPU. Independent detailed runs under normal scope observe 24 additional complete gates, with exclusive-interval median 4.59 ms and maximum 32.96 ms. We retain the two observation classes separately. These results show that the exclusive maintenance work can be short even when the synchronization tail is long. Local repair avoids the common drain where its grant conditions hold. The preceding measurements are from the earlier implementation with exclusive all-layer width replacement; the following matched comparison quantifies the integrated scope policy in the device-local implementation.

\subsubsection{Authorized future work and progress during a device-local transition}\label{sec:future-work-evidence}
The inference-specific maintenance contract also covers work granted before its next device operation has been submitted. To test this contract, we hold an old traversal before its downstream entrance in two directed two-physical-GPU fixtures, using a small model. We request expansion from 64 to 128 rows in one fixture and contraction from 128 to 64 in the other. In both, the upstream device publishes its new workspace while the downstream hold is still active, and a subsequent authorized prefill chunk reaches an upstream export before the hold is released. No all-layer stop is counted and the old request subsequently completes its two generated tokens. The upstream publication is observed about 2.1 ms after the cutoff and the successor export about 4.2 ms later. These event times characterize directed test execution, not a statistical service latency distribution.

\begin{figure}[!htbp]
\centering
\includegraphics[width=\linewidth]{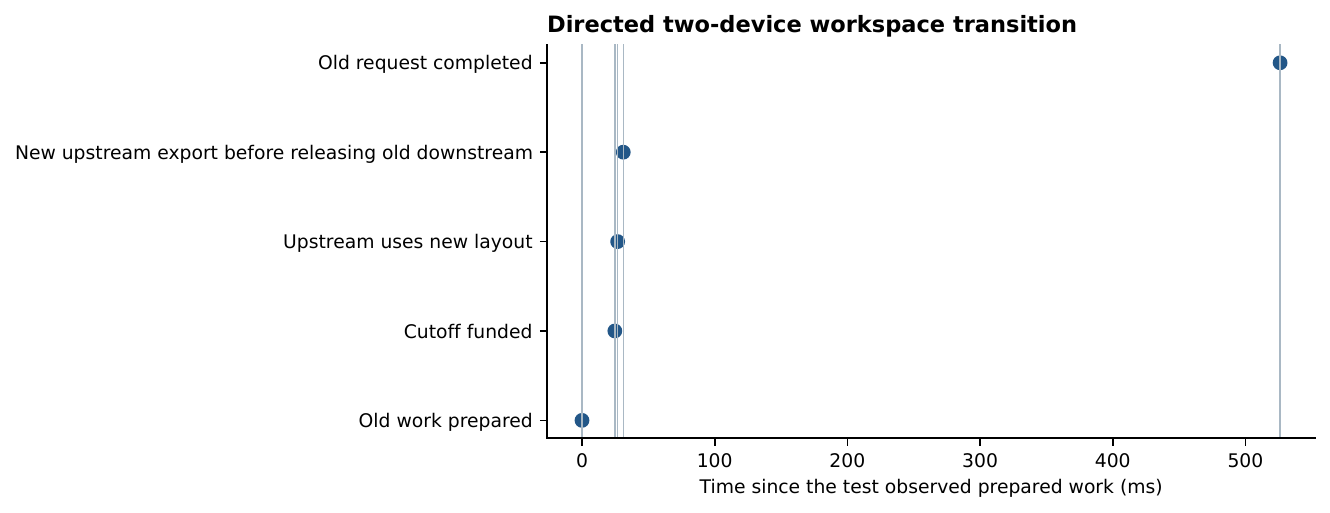}
\caption{Progress while an authorized downstream visit remains outstanding in the two-device 64-to-128-row expansion fixture. The upstream device publishes its new backing and an eligible successor reaches export while the old traversal is held downstream; releasing the hold permits old work to complete. The hold is imposed by the fixture.}\label{fig:protected-maintenance-witness}
\end{figure}

A separate scoped-growth fixture illustrates future capacity protection. Request 2 immediately demands 12 tokens, but the plan funds its already-known prefill horizon of 127 tokens. Both GPUs copy 8,192 bytes and publish under the scoped grant, with no global stop. In the fragmented fixture the forecast instead refuses the scoped path and selects a joint layout, observing one exclusive entry and copy publications on both devices. Forcing full drain also prevents the scoped path. These outcomes test preservation of already-committed future demand and the escalation condition, not merely movement around GPU work currently on the queue. The usual serving trace does not expose every future protected physical interval; the directed fixture supplies direct evidence for this part of the protocol.

\subsubsection{Matched service comparison with device-local width transitions}\label{sec:lwt-service}
We repeat the finite six-request trace on the later Release using an RTX 5060 Ti and Arc A770, with model layers split 26/22 and the same managed limit of 4,864 MiB per device. An initial pilot with a 512-row ceiling is refused during initialization in both arms; for the measured comparison, both use the same 64-row ceiling and automatic width. One arm uses the ordinary scope policy, which permits scoped repairs and device-local workspace transitions; the matched control forces full drain for maintenance. We compare two paired process repetitions of the same workload and history-release rule. Each process completes all six requests and executes the same 27,049 prefill and 208 output tokens; the completed texts also agree within each pair.

\begin{table}[!htbp]
\centering\small
\caption{Matched two-device service comparison on the later implementation, 4,864 MiB/device, same Gemma workload and 64-row ceiling. Completion and text agree in each pair. TTFT is the per-process request median; maximum gap is the p95 of six per-request maximum SSE intervals.}\label{tab:lwt-paired}
\begin{tabular}{llrrrr}
\toprule
Pair & Scope & Finished & Wall (s) & TTFT (s) & Max gap (s)\\
\midrule
1 & Automatic & 6/6 & 574.44 & 269.25 & 0.299\\
1 & Full drain & 6/6 & 740.94 & 349.62 & 0.290\\
2 & Automatic & 6/6 & 573.47 & 269.10 & 0.288\\
2 & Full drain & 6/6 & 741.97 & 349.48 & 0.282\\
\bottomrule
\end{tabular}
\end{table}

Table~\ref{tab:lwt-paired} shows that concurrent maintenance reduces mean all-task elapsed time from 741.46 to 573.95 s (22.6\% shorter, or 1.29 times the rate of completing the fixed work). The mean of the two process TTFT medians decreases by 23.0\%, from 349.55 to 269.17 s. Each normal process records 32 device-local width closures and eight exclusive entries, whereas each forced process records 45 forced width closures and 55 exclusive entries. Normal sampled simultaneous workspace peaks total 696.07 MiB across the two devices versus 649.92 MiB for forced drain, consistent with a more permissive resource lifetime. These samples do not recover the exact extra peak charge for coexisting old and new layouts. The per-request maximum SSE intervals in the last column are slightly worse in the automatic arm, and the six-request sample is too small to estimate the service tail precisely.

\begin{figure}[!htbp]
\centering
\includegraphics[width=\linewidth]{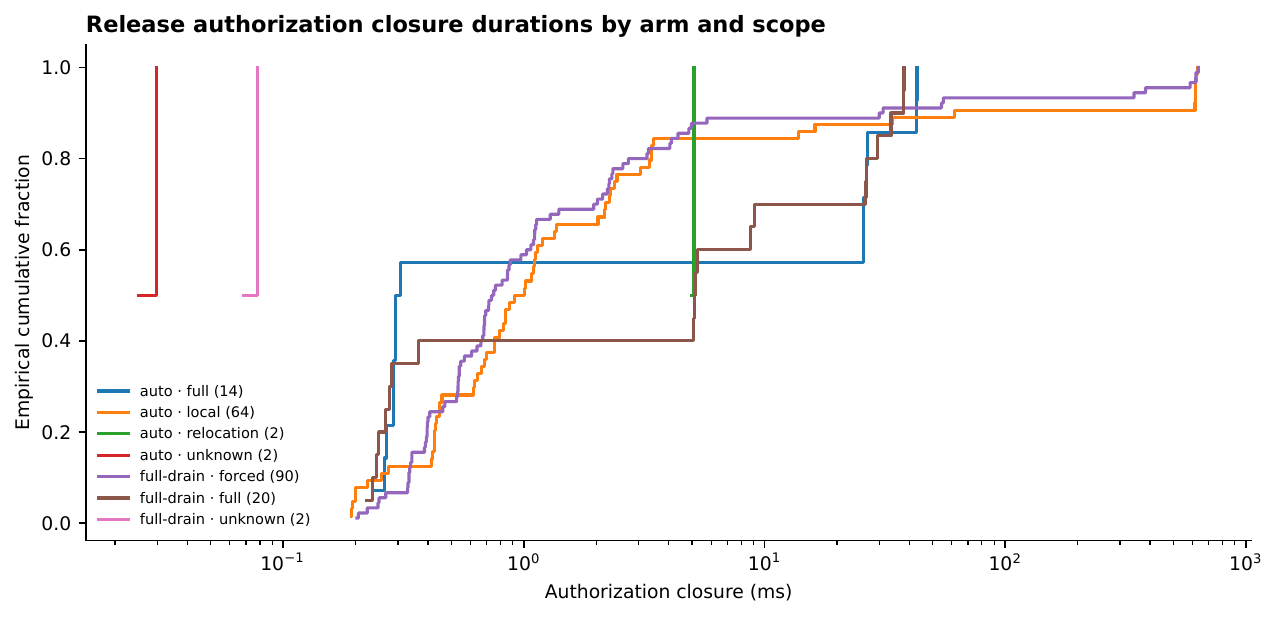}
\caption{Maintenance authorization-closure duration by policy and scope in the matched two-device service processes. The intervals include any preceding work required for the selected boundary and are not GPU idle times. The sample includes local and residual full-scope closures as well as the forced control.}\label{fig:lwt-maintenance-latency}
\end{figure}

Figure~\ref{fig:lwt-maintenance-latency} separates the closure distributions. Across the two automatic processes, local shrink has per-process medians of 0.64--0.67 ms, with maxima of 33.99 and 61.73 ms. Local expansions can be slower: the corresponding medians are 2.32--2.74 ms and the maxima exceed 0.61 s. Forced width closures have process medians of 0.73--0.75 ms and maxima of 0.62--0.63 s. Locality removes unnecessary waiting for other devices, but does not eliminate waiting for the changed device or the system's resource commitments. The improvement in end-to-end time is evidence for the ordinary concurrent-maintenance policy relative to forced full drain under this specific workload; forcing scope affects KV maintenance as well as width and therefore does not isolate LWT alone. The separate held-work fixtures in Section~\ref{sec:future-work-evidence} establish LWT's particular execution property. Neither gate duration nor SSE timing measures GPU idle time.

\subsection{Out-of-Order Layer Execution (C3): progress during CPU attention}\label{sec:wave-results}
The scheduler can exploit ready work from a GPU-resident request while another is blocked by CPU attention. The opportunity may be much smaller if all requests reach the same CPU-resident layer together. To see the distinction in operation, we repeat the 18-request, 300-s Gemma workload on RTX with 14,720 MiB in the ordinary configured reader/pipeline, three independent processes per arm. The GPU-only control uses automatic pool size. The uniform control forces the same two physical layers onto the CPU for every request; the selective adaptive control instead allows differing per-request residency and uses the same configured GPU pool as the uniform control. Both are evaluated under the same time window; actual execution eligibility and CPU work are recorded. The 18 requests are arrivals over each window, not simultaneous requests. The median of the three process-level mean executing-request counts is 2.19 (GPU-only), 1.95 (uniform), and 1.47 (selective); the maximum observed counts are 6, 5, and 5, respectively.

\begin{table}[!htbp]
\centering\small
\caption{CPU-KV distribution controls, RTX; three 18-request processes per arm. Mean CPU KV is time-weighted active storage. TTFT and ITL are medians of process medians; executing requests are the median of process-level means, and completed-output rate is the median over processes. CPU work and realized concurrency differ.}\label{tab:small-cpu}
\begin{tabular}{lrrrrrr}
\toprule
Policy & Completed & CPU KV & TTFT & ITL & Exec. reqs. & Output\\
 & & (MiB) & (s) & (ms) & & (tok/s)\\
\midrule
GPU-only & 54/54 & 0.00 & 5.400 & 140.82 & 2.19 & 4.60\\
Uniform CPU & 50/54 & 55.41 & 5.101 & 236.50 & 1.95 & 4.28\\
Selective & 51/54 & 117.72 & 4.247 & 63.96 & 1.47 & 4.28\\
\bottomrule
\end{tabular}
\end{table}

Table~\ref{tab:small-cpu} compares placement policies, not schedulers: the same out-of-order scheduler is active in all three arms. The selective control's median inter-output interval is 63.96 ms, compared with 236.50 ms (a descriptive 73.0\% reduction) under uniform placement; it also holds more host KV and has fewer concurrently executing requests (1.47 versus 1.95). The aggregate completed-output rate is identical at 4.28 tok/s, while GPU-only, with the highest realized concurrency, finishes the most tasks. Thus the latency difference is an observation under two different realized workloads and may reflect batch size and execution eligibility as well as placement; it is not evidence of an isolated throughput or latency improvement from C3. In an additional attempted volume match, selective and uniform average 177.27 and 30.92 MiB, respectively. No otherwise-identical in-order scheduler arm is available. The direct trace below, rather than the latency difference, establishes the out-of-order execution capability.

To witness the mechanism directly, we match CPU dependencies by request, epoch, layer and token range with physical GPU submissions attributed to independent peers on the same runtime. Calibrated timestamps are conservatively shortened by clock uncertainty. In the separate 80-s selective observer, 20 of 235 candidate CPU waits have confirmed positive GPU execution overlap, with a total conservative overlap union of 261.708 ms. The uniform observer has 31 of 1,174 candidate waits with such overlap, union 47.394 ms. These figures are trace observations of different amounts and durations of CPU work, not an estimate of the fraction of all waiting time hidden. Unjoined intervals are unobserved, not proof of zero overlap.

\begin{figure}[!htbp]
\centering
\includegraphics[width=\linewidth]{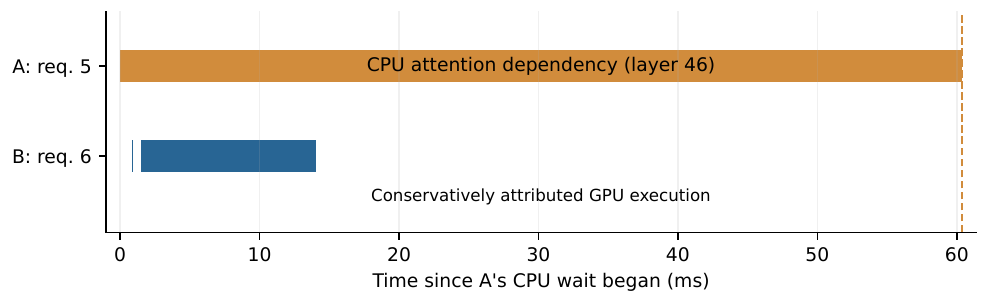}
\caption{Observed same-GPU execution during one selectively placed request's CPU-attention dependency. A's CPU wait and B's conservative attributed GPU execution spans are shown on the same clock. One wait may contain multiple submissions; this is an execution witness, not a typical time or simultaneous copy/compute claim.}\label{fig:wave-timeline}
\end{figure}

Figure~\ref{fig:wave-timeline} directly demonstrates the execution property motivated by independent layer placement: another request can execute on the GPU before a CPU-dependent request becomes ready. Equation~\ref{eq:wait-coverage} describes one CPU wait. For a trace, we take the union of the confirmed overlap intervals after matching each wait to independent work on its device. When reporting a share, we divide this duration by the duration of the union of CPU waits in the same trace. This counts coincident intervals once and differs from averaging the individual $h_A$ values. These controls examine selective versus uniform layer placement inside our engine, rather than emulate the whole-request assignments or scheduling strategies of NEO and APEX (Section~\ref{sec:related-neo-apex}); they do not provide a matched comparison with those systems, an otherwise identical in-order scheduler, or the performance impact of target-local tier movement in isolation. The retained heterogeneous run assigns 23 and 25 layers to A770 and RTX, respectively. Three processes observe 135 same-request successor entrances before the preceding chunk settles. Those are host progression witnesses for chunk pipelining across devices, distinct from the calibrated single-device CPU-wait observations. Three-stage functional fixtures include a software Vulkan device, not three discrete GPUs.

To complement the selective/uniform comparison, we reanalyze the archived calibrated GPU trace for two additional pressure runs of the earlier implementation. In the ordinary adaptive diagnostic, 146 of 8,048 recorded CPU dependencies have confirmed peer GPU progress. The conservative union of their overlapping GPU intervals is 0.182 s against a CPU-wait union of 37.325 s. In the forced-scope diagnostic the corresponding figures are 268 of 2,614, 0.262 s and 6.382 s. The verified overlap shares (0.49\% and 4.11\%) are lower bounds imposed by attribution and clock coverage, not estimates of total hidden latency. The two scope policies realize different host work, and the second is not an in-order scheduling control. We do not treat intervals without attributed overlap as idle GPU time. These records and the selective-placement witnesses establish the mechanism behind the opportunity for lower inter-output latency, while Table~\ref{tab:small-cpu} characterizes its practical consequences jointly with placement.

\subsection{Warm execution timing}\label{sec:performance-results}\label{sec:startup-results}
Limited observer runs of the confirmed warm fourth request measure calibrated GPU queue intervals and host events for ordinary 128, 256 and 512 rows. Table~\ref{tab:warm-ttft-breakdown} uses conservative unions of same-runtime GPU start-to-end intervals, not sums of individual kernel durations, and reports valid versus candidate envelopes. These spans cover execution and any command-internal waiting. The host submit and GPU spans can overlap. Ordinary Release speed comparisons do not pool these observer timings.

\begin{table}[!htbp]
\centering\small
\caption{Warm fourth-request breakdown, RTX, limited observer, same input/budget as Table~\ref{tab:warm-width}. GPU time is the calibrated conservative union of observed queue execution intervals.}\label{tab:warm-ttft-breakdown}
\begin{tabular}{rrrrr}
\toprule
Width & TTFT (s) & Prefill span (s) & GPU union (s) & Valid/candidate\\
\midrule
128 & 1.9242 & 1.9202 & 1.7904 & 528/529\\
256 & 1.5393 & 1.5328 & 1.4613 & 264/265\\
512 & 1.4041 & 1.3926 & 1.3408 & 132/133\\
\bottomrule
\end{tabular}
\end{table}

At width 512, the union occupies 95.5\% of TTFT, and the host queue-submit call union is only 2.749 ms. The result is evidence of a predominantly queued-execution interval in this warmed fitting condition, not of 95.5\% arithmetic utilization or a measured breakdown between kernels, barriers and driver-generated work. Once compatible recordings are present, kernel and device-side execution rather than simply initial command creation remain optimization targets.

\subsubsection{Limited external reference measurement}\label{sec:external-reference}
We use an existing llama.cpp Vulkan executable~\cite{ref7}, the same Llama weights, F32 GPU KV, 4,096-token context request, 2,048 input IDs, one active request, 512-row prefill setting and 32 output tokens, with speculation disabled. Both use the same client event boundary, and the initial numerical qualification matches the first prefix's top-four IDs and 32 output IDs. In three independent pairs of 12-request processes, input and generated-token work counts agree in all 36 requests, with no cached input, but output ID and finish reason agree in 27/36; each full series has the same three disagreements. We retain the fixed, predeclared later window of positions 9--12, where all 12 sequences agree, and the first-use measurements. The later window is a useful descriptive same-work comparison, not a qualified full-series or generalized performance ratio.

\begin{table}[!htbp]
\centering\small
\caption{External control with common client boundary. Three independent process pairs, 12 requests per process; later values are medians of the per-process medians over positions 9--12. All 12 later outputs match. Full-series exact-output qualification fails (27/36 match).}\label{tab:external-status}
\begin{tabular}{lrr}
\toprule
Boundary & Vulformer & llama.cpp\\
\midrule
First TTFT (ms) & 12,442 & 643\\
Later TTFT (ms) & 1,396 & 866\\
Later input/TTFT (tok/s) & 1,467 & 2,365\\
Later first-to-terminal (ms) & 748 & 477\\
\bottomrule
\end{tabular}
\end{table}

The descriptive late-window input/TTFT ratio is about 62\%, and the ratio inferred from the later 31 inter-output intervals is about 64\%. These are measured common-client-rate comparisons at one model and device, not pure general matrix multiplication (GEMM) throughput or proof of generally equivalent outputs. First-use TTFT remains much higher than the external executable's; the comparison describes one fitting configuration. Broader external capacity, throughput and numerical comparisons remain outside this evidence.

\subsection{Evidence for the three principal contributions}
The evidence for pageless buffer relocation (C1), concurrent buffer maintenance (C2), and out-of-order layer execution (C3), including the two supporting techniques of C1, is summarized below. The functional demonstrations, absolute costs and control comparisons answer different questions and should not be treated as interchangeable.

\begin{description}[leftmargin=1em,labelsep=.5em,style=nextline,font=\normalfont\bfseries]
\item[C1. Pageless Buffer Relocation.] The shared-arena time series and publication-aligned inventories identify workspace ranges subsequently occupied by KV (Section~\ref{sec:joint-resize-trace}). Automatic width adapts to workload demands and is competitive with fixed intermediate widths. Physical-copy replays quantify the cost of redistribution.
\item[C1.1. Canonical Placement (supports C1).] The same tier target is verified in 384 initial-state variations, and actual CPU attention is followed by layer promotion and GPU execution in service (Section~\ref{sec:canonical-results}). The effect on migration churn relative to another policy is not isolated.
\item[C1.2. Vulkan Command Reuse (supports C1).] In two fixtures (F32 and Q10 KV) on a physical RTX 5060 Ti, compatible retained secondaries survive actual workspace relocation, with changed operands and correct output (Section~\ref{sec:relocation-replay-trace}). Cache warming and shape observations establish the operational context; the fixture does not estimate production reuse frequency across moves or shared-LRU retrieval.
\item[C2. Concurrent Buffer Maintenance.] Two individual requests complete beyond the optimistic GPU-only KV capacity bound through host residency (Section~\ref{sec:single-capacity}). Directed observations establish guarded future KV demand and successor progress while older downstream work remains authorized (Section~\ref{sec:future-work-evidence}). In one matched later-release two-device workload (two paired runs, 64-row ceiling), ordinary scope reduces all-task elapsed time by 22.6\% relative to forced full drain with identical completed work (Section~\ref{sec:lwt-service}); it does not improve the observed per-request maximum SSE-gap percentile. The mapped-storage fixture verifies growth without invalidating existing mappings.
\item[C3. Out-of-Order Layer Execution.] Calibrated GPU activity during a CPU-attention dependency establishes progress by independent work (Section~\ref{sec:wave-results}). The selective and uniform placement controls use the same scheduler, different realized concurrency and CPU workloads, and the same aggregate completed-output rate; they do not isolate the effect of out-of-order scheduling.
\end{description}
These findings support the integrated architecture without establishing a universal optimum or an engine-wide speed advantage. The companion evidence map identifies the underlying observations and their timing boundaries.

%% file: sections/discussion.tex
\section{Discussion and Limitations}\label{sec:discussion}

\subsection{Pageless Buffer Relocation (C1): practical outcome relative to existing approaches}\label{sec:practical-outcome}
The most important outcome of pageless buffer relocation (C1) is the ability to adjust the inference configuration to the memory that is actually available; C3 complements it by scheduling computations whose dependencies have been resolved even when other requests use host-resident KV. In a provisionable serving environment, adding GPU capacity or distributing work across instances may be preferable for satisfying strict service-level objectives. Our target is the complementary setting in which the user seeks to complete inference on the hardware already available. The user need not fix an aggregate allocation for a predetermined number of maximum-length histories or independently choose a workspace width that will remain fundable throughout service. When available GPU capacity decreases, the engine can reduce its workspace demand, revise placement, delay new admissions or move history to the host, then continue an accepted request. The joint-resizing time series and range inventory show the physical realization of this interface: a range formerly used by a workspace can become occupied KV, and workspace capacity can be recovered when completed histories are released. The two long single-request tests provide a complementary illustration: input KV alone exceeds the optimistic managed GPU-KV bound, yet both requests finish. They run slowly (approximately four and twelve minutes) under an intentionally tight managed budget. This demonstrates an expanded operating envelope on the same hardware, not all-GPU performance at that envelope. The shorter GPU-only refusal reflects the actual lifetime and workspace constraints rather than a mathematical lower bound.

Queued GPU-only admission is a useful comparison, since waiting instead of immediate rejection could otherwise explain completion counts. When generation length is known, both adaptive and GPU-only admission can complete the same workload. With uncertain generation length, adaptive admission can extend an accepted history and revise its residency without discarding output. The AQR control demonstrates how imposing an identical guessed generation bound on adaptive execution forfeits much of the operational advantage. This concerns the tested lifetime-reservation and retry interface, not a fundamental inability of every GPU-only system to extend a context under a different interface.

Paging and VMM retain important benefits: incremental KV growth without moving payload, scattered backing, and block-level sharing or stable virtual addresses. SGLang Unified Memory demonstrates safe page relocation for exchanging capacity between state sub-pools, and its page mappings allow live pages already within a new sub-pool span to remain in place (Section~\ref{sec:related-sglang}); eLLM and TensorRT-LLM demonstrate elastic memory mechanisms relying on VMM or separate workspace reclamation. The architectural distinction is joint, VMM-independent reconstruction of individual KV and workspace buffer ranges, preserving each moved buffer's internal layout rather than exploiting the freedom to reorder its pages. This provides a common mechanism for non-paged buffers and corresponding decisions about execution width and layer residency, at the cost of potentially greater copying. Concurrent buffer maintenance (C2) and Vulkan command reuse (C1.2) enable this interface during inference; C3 allows independent requests to overtake another request waiting for CPU attention. The trade-off is especially pertinent to heterogeneous existing hardware and uncertain request lifetimes; services with strict worst-case token latency may prefer mechanisms that avoid bulk moves.

\subsection{Canonical Placement (C1.1): adaptation policy}
The current policy selects feasible layouts, rather than predicting the fastest configuration. Canonical placement addresses placement-induced oscillations under unchanged logical demand and resource constraints (Section~\ref{sec:canonical-placement}). The 384-input planner fixture verifies the intended tier-target property, and the service trace shows the resulting placement changes used by CPU and GPU execution. Quantifying the reduction in migration volume against a hysteresis-only alternative remains a separate question. Automatic width attains 91\% of fixed-512 sustained prefill speed in a fitting single-request case with a shorter observed first-use TTFT (cause not isolated). Under mixed pressure it completes all tasks while the fixed-wide control does not, and exhibits recovery from narrow to wider execution within the same request. Fixed intermediate widths are competitive and can be faster when chosen well. This is consistent with the observation in Elastic KV Cache~\cite{elastic-kv} that simply reducing chunk width may reclaim useful capacity without a large performance penalty. Our result supports the ability to vary width with demand as an alternative to manual provisioning, not universal performance superiority over a suitable fixed setting. The joint trace establishes actual capacity redistribution; measuring the maximum-context advantage relative to fixed workspace reservation would require a separate controlled experiment. Reducing width can avoid moving KV to the host, but may reduce computational efficiency and prolong prefill; retaining a wider workspace with selective demotion may instead be faster when out-of-order execution can hide CPU-attention overhead. The preferable choice depends on the workload, model, available memory and heterogeneous device speeds, not just on the number of free bytes. A future performance model could jointly select width, admission and residency by predicted prefill, decode, transfer and CPU-attention costs.

\subsection{Vulkan Command Reuse (C1.2): remaining performance costs}
For Vulkan command reuse (C1.2), the two fixtures (F32 and Q10 KV) on a physical RTX GPU in Section~\ref{sec:relocation-replay-trace} establish that a compatible retained secondary can survive relocation of an actual workspace operand without rerecording, with correct execution afterward. This removes the necessity of invalidating a compatible recording solely because such an operand has moved. The shared LRU and ordinary cache measurements characterize reuse in service, but they do not identify how often a secondary is retrieved from that cache after a move. Directly evaluating the frequency and CPU preparation savings of that specific reuse path, including relocated KV operands, remains useful.

The entrance policy regularizes prefill shapes and retains dense compatible projection work when decode rows join a prefill. In the continuous-workload comparison the default cache has no evictions; increasing its bound to 16,384 does not benefit that workload. Other traffic may realize more keys. These observations motivate regularized grouping rather than an independently measured speedup of the grouping rule or an assumption that every legal composition must be retained.

\subsection{Concurrent Buffer Maintenance (C2): tail latency}
Concurrent buffer maintenance (C2) addresses the synchronization cost of changing state, including GPU-only configurations as well as fine-grained heterogeneous residency. A fundable target-local demotion or promotion can preserve unrelated execution, but it must wait for affected CPU and GPU users and retain the commitment through transfer and publication. A CPU attention return can create further workspace demand even after such a movement finishes. The direct local workspace transition reduces the required width-change boundary to the relevant last use on each GPU, leaving an independently required global repair unchanged. A restricted successor does not eliminate the service-wide quota cutoff. In the matched current two-device comparison (Section~\ref{sec:lwt-service}), ordinary scope reduces total service time by 22.6\% and TTFT by about 23\%, completing identical work with fewer entries into global exclusivity. The independent held-work fixtures establish that an upstream successor can progress before an old downstream visit retires. However, the longest local expansions still exceed 0.6 s in the service trace, and maximum per-request output intervals are slightly worse in the normal arm. The historical development measurements in Section~\ref{sec:lwt-qualification} also show shorter width-shrink waits with worse maximum output intervals. These facts are consistent with a narrower maintenance boundary not necessarily selecting a faster execution geometry or guaranteeing smoother output. The matched service result is a benefit of the ordinary scope policy as a whole, not an isolated estimate for width transitions or target-local tier changes.

The copy-lowering strategy limits repeated writes in the demanding replay layouts. Host staging introduces allocation and transfer costs, and the best movement route can depend on the geometry and hardware. The ordinary-path byte bound does not apply indiscriminately to rotations or host-allocation fallback; packing completeness and optimality likewise are not claimed. Estimating total movement time and choosing an appropriate lowering, including allocation and transfer, is a useful further optimization.

The measured relocation times establish a practical scale for the cost of the joint storage interface. The fitting replay moves approximately 462 MB in 2.91 ms, and the more demanding approximately 4-GB layouts take 81--110 ms from planning to copy fence. In the earlier serving measurements, the three identified copy bodies under ordinary scope take 1.12--8.91 ms, and the median across all eight identified copy bodies (including scope controls) is 6.07 ms. The earlier normal full-scope maintenance runs have a median exclusive interval of 7.01 ms and a p95 of 19.81 ms, while cutoff-to-reopen has a p95 of 1,179.38 ms. The longest gate lasts 1.51 s, predominantly because earlier authorized work must finish before the width transition; its exclusive interval is about 18 ms and no movement is recorded. A matched fitting scope control witnesses a shorter inference gap with a similar copy time; both arms complete all 18 requests. Scoped repair avoids compulsory whole-service synchronization when an admissible layout is found and its grant is established, while independent submissions can still queue behind copies. These observations distinguish physical copying, actual exclusive maintenance and waiting for useful in-flight work. Compared with SGLang's page-based opportunistic and urgent compaction, preserving buffers required by authorized computations can constrain feasible placement and requires explicit coordination of future device visits and CPU returns. In exchange, maintenance can resize supported contiguous workspace and KV buffers under a common plan and reconfigure computation as well as storage. The current traces establish the protocol and its benefit relative to forced full drain within Vulformer; no direct service-time advantage over SGLang is measured. A broader study should vary pressure and concurrency, collect calibrated GPU idle intervals and measure the exact peak cost of coexisting layouts. The existing measurements do not establish a general worst-case latency bound.

\subsection{Out-of-Order Layer Execution (C3): independent progress and resource reservations}
Out-of-order layer execution (C3) addresses the host-KV execution trade-off, whether or not maintenance is currently active. Layer-wise placement allows the runtime to free a portion of an individual request's memory footprint while retaining GPU attention for other layers, rather than transferring the request's entire KV as in NEO's request classification. For a single long request, this can limit the number of layer-level CPU transfers and attention calls per generated token compared with whole-request decode-attention offload, even when no other request can hide the host wait. A matched comparison of these specific paths remains to be conducted. Different requests may instead encounter host dependencies at different layers, enabling the scheduler to advance ready work through the GPU. If all requests have the same CPU-resident layers, they may reach the same unresolved dependency and leave less independent work. Table~\ref{tab:small-cpu} compares selective and uniform placement with the same out-of-order scheduler in both cases. Selective placement has a shorter observed median inter-output interval, but also different CPU work and lower realized concurrency; both have the same aggregate completed-output rate. The latency difference cannot be attributed to out-of-order scheduling or to placement alone. Calibrated traces directly observe attributed peer GPU execution during individual CPU waits, explaining how independent layer frontiers provide the opportunity for progress. The CPU workloads, execution shapes and completion outcomes differ, so these observations do not isolate a causal speedup for a fixed amount of CPU attention. A matched in-order execution control and a matched comparison with NEO and APEX would further separate the contributions of placement and scheduling.

\subsection{Integrated performance and further evaluation}
In the fitting warmed case, the conservative GPU execution union accounts for about 95.5\% of TTFT at width 512. First-use recording and configuration remain important, while execution within the device-command intervals offers separate opportunities for kernel optimization. The architectural evaluation deliberately measures movement, synchronization, capacity adjustment and execution reuse rather than general cross-engine token-rate rankings. The limited llama.cpp comparison documents the cost of current first-use and warm execution at one fitting model/device operating point, with the explicit numerical qualification in Section~\ref{sec:external-reference}. Paging and VMM may be preferable where avoiding physical copies is paramount, particularly under strict latency requirements; the measured cost and functional outcomes provide evidence for the alternative common-resizing interface. Broader matched cross-engine capacity and service comparisons remain future work. Further evaluation should repeat the immediate-admission pressure control across more seeds, measure concurrency specifically during CPU-attention intervals, isolate the causes of the G/G0 latency difference (including eviction and realized execution shape), and repeat the F32-KV capacity and width controls with other KV formats.

%% file: sections/appendix_copy.tex
\section{Implementation of physical buffer relocation}\label{app:copy-details}

The inference engine supplies a target layout and a maintenance grant. The copy procedure must preserve all live values and stay within the granted ranges. We first describe the paths measured in Section~\ref{sec:relocation-results}, then explain how a later implementation uses compressed interval relocation~\cite{shibata-interval-relocation} under the same contract.

\paragraph{Copy preparation.}
The maintenance plan supplies equal-length source and destination byte ranges for the valid data that must change location. Unchanged buffers remain protected. All copy endpoints, including temporary locations, must lie within the granted footprint. The evaluated lowerer uses the established overwrite-dependency approach~\cite{burns-inplace}: ready copies are emitted first, and cyclic dependencies are resolved by temporarily preserving selected unread ranges. Ordinary Vulkan buffer copies cannot overlap~\cite{vulkan-spec}, so isolated overlapping shifts use a rotation-based lowering. Complex dependency components use fragment-based cycle cutting; when no final write is ready, the smallest unread fragment is selected, with ties broken by source address.

\paragraph{Device and host scratch.}
In addition to dedicated device scratch, the lowerer can borrow retired source regions and disposable workspace ranges when the maintenance grant permits them. This avoids reserving a large permanent scratch buffer at the expense of KV or workspace capacity. If suitable GPU scratch is insufficient, the selected fragments may be staged temporarily in host memory. The host allocation is secured before any destructive move begins, and its scratch offsets are reused between successive dependency components (groups of mutually dependent moves). A failure to secure staging resources before dispatch discards the unsubmitted copy program and selects a validated GPU-only fallback. Unlike KV demotion, this temporary staging does not change the device executing attention: all staged data return to their designated GPU destinations before publication. Concurrent device plans retain their own staging capacity and protect outstanding accesses through the protocol in Appendix~\ref{app:repair-details}.

\paragraph{Accounting for the measured copy paths.}
For the ordinary one-save-per-fragment path, let $D$ be the valid payload that changes location, $G$ the bytes saved to device scratch, and $H$ the bytes saved to host scratch. Final device writes total $D$, so logical GPU write amplification is $(D+G)/D$ for $D>0$. Each staged host byte is transferred once in each direction. Within a dependency component $c$, the implementation assigns distinct host offsets totaling $H_c$; it reuses those offsets after restoring the component. Thus cumulative host traffic per direction is $H=\sum_c H_c$, whereas planned peak logical host scratch is $\max_c H_c\leq H\leq D$. The actual allocation can be larger because of alignment and allocation granularity. The ordinary path saves each original fragment at most once, giving $G+H\leq D$ and logical GPU amplification at most two. These accounting bounds do not cover rotation-based or general-permutation fallbacks, whose repeated writes are counted separately. Section~\ref{sec:relocation-results} compares the measured paths and reports the actual host staging and logical GPU write amplification, using the declared moved-extent denominator.

\paragraph{Subsequent Vulkan implementation.}
The host builds a compressed directed acyclic graph of transfer dependencies for the valid ranges. An open path ends at a destination whose old value no move needs. The executor can fill such destinations in parallel, then reuse the sources just read as destinations for the next wave. This reverse traversal can eliminate the need to save data even when the original whole-range copies depend cyclically on one another.

For short cycles a shader can hold a word privately. Given sufficient scratch and write allowance, the planner also considers Snapshot, which saves the starts of the remaining paths before overwriting them, and, for closed permutations, Reuse, which processes successive slices with the same scratch space. Reuse may write intermediate values to managed storage. The planner charges these provisional writes and all external scratch saves against the extra write allowance. It can group dependent copies of equal width into one dispatch when distinct word offsets are independent. If the ordered program exceeds its bounds, the executor can traverse the complete graph directly. Selection precedes destructive execution. The engine retains the granted ranges through completion and publishes the layout only after the required copies finish.

\paragraph{Standalone replay.}
The public Vulkan sample\footnote{\href{https://github.com/shibatch/inplace-interval-relocation/tree/82e160303d03bf17357239c7675e45a9cee2e5c4/vulkan}{Source and instructions} and \href{https://github.com/shibatch/inplace-interval-relocation/blob/82e160303d03bf17357239c7675e45a9cee2e5c4/VULKAN_BENCHMARKS.md}{benchmarks} at \url{https://github.com/shibatch/inplace-interval-relocation}.} used reverse waves without external payload scratch for all three captured Vulformer layouts (Capture-109, Capture-254 and Capture-261) on both the RTX 5060 Ti and the Arc A770. These replays start from fixed mappings. They neither compare against DCC under matched conditions nor measure inference throughput.

%% file: sections/appendix_packing.tex
\section{Constrained placement heuristic}\label{app:packing-details}

This appendix documents the supporting fit heuristic used in Section~\ref{sec:packing}; the placement abstraction is extracted from the common packing and registry implementation.

\paragraph{Inputs and feasible output.}
A backing buffer is one application-visible storage buffer with a usable byte range. Locations are pairs of backing identity and byte offset. Aliases of the same storage are accounted for by their actual owner and range, not counted as independent capacity. Each placement object $i$ describes one K array, one V array, or one workspace, with charged capacity $c_i$, required alignment $a_i$, a set of compatible backings $\mathcal B_i$, and a stable logical key $\iota_i$. Charged capacity includes required padding and spare capacity; it is not necessarily the number of valid bytes that must be copied. A K/V object also records its stride and plane role. Its desired capacity may exceed its current allocation. New objects have no old payload.

The scope supplies movable objects $M$, new capacity demands $U$, and protected regions $P$. Let $F$ be the current free ranges. The candidate inventory is the union of $F$ and the old physical ranges explicitly made available by $M$, excluding $P$. A selected CPU evacuation may additionally provide conditional capacity, but its ranges do not become reusable until the transfer and its last source users have completed. Treating such ranges as candidates is a planning statement, not permission to overwrite them. Existing stable workspaces are protected; the caller determines which other workspaces may move.

A feasible output assigns each object $i\in M\cup U$ a single interval $D_i=[x_i,x_i+c_i)$ in some backing $b_i\in\mathcal B_i$. The absolute starting address must satisfy $a_i$. Destinations must lie within the candidate inventory, must be pairwise disjoint, and must not intersect $P$. These constraints include backing roles and interval geometry, not just a total-byte inequality. Sufficient total free bytes do not imply that a compatible aligned interval exists.

\paragraph{Example.}
Consider a backing of 32 aligned units, with fixed regions $[8,12)$ and $[28,32)$. K currently occupies $[2,8)$ and V occupies $[16,24)$; the free ranges are $[0,2)$, $[12,16)$ and $[24,28)$. Suppose K needs capacity 8, V needs 8, and a new workspace needs 8. The current largest free interval has only 4 units. Once the two movable sources are included, the candidate inventory is $[0,8)\cup[12,28)$, which admits the layout in Table~\ref{tab:packing-example}. With equal compatibility and alignment, logical order K, V, workspace produces this placement. Only K's six valid units and V's eight valid units need preservation; K's two extra units have no old contents. The old and new V ranges overlap, so the destination layout alone is not an executable copy order. This is an explanatory example, not a device measurement.

\begin{table}[tbp]
\centering
\caption{Illustrative placement around fixed regions. Units are multiples of an alignment quantum, not KV storage pages.}
\label{tab:packing-example}
\begin{tabular}{lrrl}
\toprule
Object & Old capacity & Required capacity & New interval \\
\midrule
K array & 6 & 8 & $[0,8)$ \\
V array & 8 & 8 & $[12,20)$ \\
New workspace & 0 & 8 & $[20,28)$ \\
\bottomrule
\end{tabular}
\end{table}

\paragraph{Deterministic two-pass packing.}
Algorithm~\ref{alg:pack} gives the common placement heuristic. Compatibility, alignment and charged size prioritize objects that are harder to place. A backing preference compares stride compatibility and K/V-plane affinity; workspaces have no source-derived plane preference. Among equal-preference candidates, the first attempt selects the smallest fitting free extent and the second selects the largest. Both use the same object order and a deterministic backing/extent traversal. Selection uses the containing extent's size, with an aligned start inside it. The second attempt starts from the original inventory rather than the first attempt's residual gaps.

\begin{algorithm}[H]
\caption{\textsc{Pack}: common constrained placement heuristic}
\label{alg:pack}
\small
\textbf{Input:} objects $M\cup U$, compatible backings, candidate inventory $\mathcal A$.\\
\textbf{Output:} a feasible destination layout, or \textsc{NotFound}.
\begin{enumerate}[leftmargin=*,label=\arabic*:,itemsep=2pt,topsep=4pt]
\item Build one placement record per K array, V array and workspace. Reject an object with no compatible backing.
\item If all compatibility sets are identical, optionally reject a total charged-byte shortfall in that backing set. This is only a necessary bound.
\item Sort by: fewer compatible backings; larger alignment; larger charged size; logical key; then payload size.
\item \textbf{For} extent rule in \{smallest fitting, largest fitting\}: start with a private copy $R\leftarrow\mathcal A$ and an empty layout.
\item \quad \textbf{For each} object in sorted order: scan its compatible backings and all current free extents; compute an aligned fit in each.
\item \quad Choose a fit by backing preference, then the extent rule, with deterministic tie handling. If none exists, abandon this attempt.
\item \quad Remove the chosen charged interval from $R$ and record that object's destination.
\item \quad If every object was placed, match interchangeable workspaces to already selected equal-position targets where possible; return the layout.
\item Return \textsc{NotFound} after both attempts fail.
\end{enumerate}
\end{algorithm}

Once destinations have been chosen, geometrically interchangeable workspaces with the same logical role may be matched to their existing positions. This matching does not change the target interval set or the objects' roles. It avoids unnecessary exchanges among equivalent slots; it is not a search that prefers old source addresses when selecting the target layout. Under identical packing inputs the target interval set is deterministic, up to this interchangeable-object assignment. A changed free inventory or protected set is a changed input, even if logical histories have not advanced.

\paragraph{Placement soundness.}
\textbf{Soundness on success.} Assuming the candidate inventory and compatibility declarations are valid, every layout returned by \textsc{Pack} satisfies the destination constraints above. \emph{Proof.} Initially the private inventory contains only admissible intervals and excludes $P$. Each selected fit is compatible, aligned, in bounds and contained in one remaining free extent. Removing its entire charged interval prevents any later destination from overlapping it and preserves the inventory invariant. Induction over the object order proves the result for a complete attempt. Restarting the second attempt changes no invariant. Matching interchangeable workspaces preserves the selected interval set and their equivalent geometry.\hfill$\square$

This proposition is soundness on success, not completeness or optimality. Two greedy failures do not prove that no feasible layout exists, nor does a successful result minimize bytes moved. The repair controller may wait for changed facts, widen its scope or revise the tier target rather than interpreting \textsc{NotFound} as a proof of capacity exhaustion.

\paragraph{Time and metadata space.}
Let $S=|M\cup U|$, let $B$ be the number of backing buffers in this device's inventory, and let $E_0$ be the total number of candidate free extents at the start of an attempt. Let $W\le S$ be the number of workspace objects and $w_g$ the size of an interchangeable-workspace group. We use a fixed-word RAM model, constant-time geometry checks, an $O(S\log(S+1))$ comparison sort, and ordered interval maps with logarithmic lookup/update. The analysis concerns one call to \textsc{Pack} and the final workspace matching, with a captured inventory already available.

Compatibility construction costs $O(SB)$. At step $i$, removing an aligned contiguous interval from one free extent can increase the total number of extents by at most one. Therefore $E_i\le E_0+i$. Scanning every compatible backing and its extents costs at most $O(B+E_i)$ for that object; the logarithmic map update is absorbed by this bound. Summing over one attempt gives
\begin{equation}
\sum_{i=0}^{S-1}O(B+E_0+i)
  =O\bigl(S(B+E_0)+S^2\bigr).
\label{eq:packing-scan}
\end{equation}
The two attempts contribute a constant factor. Copying the initial interval maps costs $O(B+E_0)$ per attempt. The implementation's position matching searches selected workspace destinations within each group, costing $O(\sum_g w_g^2)$ after sorting. Consequently, for $S\ge1$,
\begin{equation}
T_{\mathrm{Pack}}=
O\!\left(S\log(S+1)+SB+S(E_0+S)+\sum_g w_g^2\right).
\label{eq:packing-complexity}
\end{equation}
Since $\sum_g w_g^2\le W^2\le S^2$, this is $O(N^2)$ for $N=S+B+E_0$. The empty-object case only initializes or returns the inventory. A product of object count, buffer count and maximum per-buffer extent count is a looser bound: extents belong to individual backings and should be counted in total, not replicated for every backing. The quadratic bound is in these input metadata sizes, not solely in the number of requests.

Compatibility lists require at most $O(SB)$ entries. Private extent maps, placement records, sorting storage and workspace matching require $O(B+E_0+S)$ additional metadata, giving $O(SB+B+E_0+S)$ auxiliary space. Neither bound scans every byte of KV capacity. Increasing one array's capacity changes its scalar geometry, whereas additional objects or fragmented extents increase metadata work. Capturing ownership/state intervals, validating generations, generating copies and waiting for GPU users are separate costs; the $O(N^2)$ result is not a bound on an entire repair episode.

%% file: sections/appendix_repair.tex
\section{Concurrent buffer maintenance: protocol and conditional guarantees}\label{app:repair-details}

This appendix gives the detailed conditions, safety arguments and cost accounting for the inference-specific protocol of Section~\ref{sec:scoped-repair}.

\paragraph{Formal headroom condition.}
More precisely, for each participating device $d$, let $P_d$ contain the independent requests' protected regions and all other fixed obstacles. Let $\mathcal A_d$ contain current free intervals and the affected request's explicitly movable source intervals, excluding $P_d$. Selected CPU evacuations may contribute conditional intervals only through the retirement handoff below. For the locally movable and new objects $M_d\cup U_d$, the geometric condition is a complete placement satisfying
\[
 D_i\subseteq\mathcal A_d,\qquad
 |D_i|=c_i,\qquad b_i\in\mathcal B_i,\qquad
 \operatorname{addr}(D_i)\equiv0\pmod{a_i},
\]
with pairwise-disjoint destinations and no intersection with $P_d$. The demand includes the selected KV growth horizon and the required execution workspace, not just current valid KV bytes. In particular, $P_d$ includes bound regions that future operations of unaffected authorized traversals can still access; authorized future appends and granted capacity not yet assigned a particular bank are accounted for in the demand and capacity constraints. Merely unselected future intents do not pin byte ranges. As explained in Section~\ref{sec:authorized-future-work}, this distinction allows the planned layout to remain valid as already-authorized work progresses. Geometric feasibility must be accompanied by two execution conditions: the complete lowered read/write footprint, including intermediate rotations and scratch, is safe under the local grant; and all required movement, staging and publication resources are retained on every participating device before destructive relocation. Existing shared scratch may be reused with its established queue ordering rather than duplicated, but it is not unconditionally free capacity.

\textbf{Sufficient condition for avoiding a shared wait.} Under the safety assumptions below, if the local planner finds such a layout and the registry retains the corresponding sources, exact reservations and complete execution resources on every participating device after the affected request's conflicting users retire, repair requires neither a service-wide drain nor closure of independent requests' submission entrances. \emph{Proof sketch.} The retained grants exclude conflicting acquisition and preserve the captured layout. Every other request's protected storage remains unchanged, and every destructive footprint is either disjoint from independent accesses or ordered under the existing shared-resource dependencies. Copy completion and publication can therefore be awaited by the affected request alone. No step requires independent requests to finish their logical traversals or stop submitting.\hfill$\square$

The implemented admission test is constructive: \textsc{Pack} must return a complete local layout, and copy preparation and all-device grant acquisition must succeed. Existence of a mathematically feasible layout alone is insufficient for this heuristic to accept it; a failed local trial does not prove that a shared wait is unavoidable. Conversely, a high total free-byte count is insufficient if alignment, backing compatibility or protected gaps prevent a required contiguous fit. For example, two fixed-separated free extents of four units cannot hold one six-unit object unless the local scope makes additional intervening space movable. Thus the relevant margin is usable, safely claimable capacity for the complete repair, rather than aggregate free VRAM.

This condition is evaluated for the selected repair and current observations; it is not a guarantee that all future growth will remain local. Avoiding a shared wait also does not mean zero waiting: the affected request may wait for its own readers and copies, and independent GPU commands may queue behind relocation on the established compute queue. The claim concerns removal of the service-wide synchronization requirement, not zero token-gap impact or simultaneous device execution.

\paragraph{Capturing and granting a plan.}
Algorithm~\ref{alg:grant} describes the per-registry operation. Source validation, inventory capture, placement and the exact claim observe one registry state. In the local implementation they share the registry monitor. Other routes supply the corresponding placement borrows and exclusive boundary. The registry lock is released before device calls or fence waits. A group spanning devices retains each successful private grant while preparing the others, so a later refusal cannot leave an unfunded partial destructive move.

\begin{algorithm}[H]
\caption{\textsc{PlanAndGrant}: retain the preconditions of a placement}
\label{alg:grant}
\small
\textbf{Input:} a selected demand/tier target, repair scope and valid boundary.\\
\textbf{Output:} private movement grants for every device, or a scoped refusal.
\begin{enumerate}[leftmargin=*,label=\arabic*:,itemsep=2pt,topsep=4pt]
\item For each participating device, under its registry monitor:
\item \quad Validate the source owners, address/capacity generations and the scope's access exclusions. Reject a stale or still-conflicting source.
\item \quad Capture movable/new objects and admissible intervals. Keep protected regions outside that inventory. Record evacuation-dependent intervals as conditional, not ordinary free space.
\item \quad Run \textsc{Pack}. On failure, leave the monitor before unwinding other private grants and return a reason; no published binding changes.
\item \quad Validate the complete layout; reserve its exact free destinations; retain the selected source owners and prevent new conflicting ordinary pins. Authorized evacuation pins remain tracked.
\item Retain all device grants. Fund required transfer, staging, scratch and publication resources before their destructive use. Refusal releases unpublished claims on every device.
\item Return the retained group; geometric feasibility alone never authorizes dispatch.
\end{enumerate}
\end{algorithm}

When a planned CPU evacuation releases capacity, the GPU source remains owned through D2H completion and its last pin. The registry then transfers the exact required intersections into the repair grant under the same monitor; other retired bytes become ordinary free capacity. A competing allocator cannot take the intersections in between release and reservation. The grant's source observations are advanced only for the retirements it actually owns. An already published CPU placement may survive abandonment of the subsequent repair; cancellation is not a rollback of all earlier useful tier changes.

\paragraph{From destinations to executable copies.}
Movement operates on valid payload ranges, not uninitialized reserved capacity. A layout may require overlapping in-place moves, so copying objects in their packing order is unsafe. For move $i$ with source $S_i$ and destination $D_i$, create a dependency $j\rightarrow i$ whenever $D_i$ overwrites still-needed bytes in $S_j$. Identity moves remain obstacles during validation even if they emit no copy. Source and destination families are checked separately for overlap and bounds before scheduling.

The implementation emits dependency-free moves first. Isolated self-overlap is lowered to a directionally valid rotation/reversal program. Dependent moves are separated into strongly connected components, meaning sets of moves connected in both dependency directions. The cycle-cutting lowerer in Appendix~\ref{app:copy-details} fragments dependent intervals and saves selected sources before overwriting them. If the required temporary host allocation cannot be funded, a GPU-only fallback uses a range permutation over its participating intervals, distinguishing live payload from disposable filler. Untouched KV and stable workspace regions remain protected. Scratch save/restore and the final kernel/copy endpoints must satisfy the grant's complete footprint, not merely its final destination list.

\textbf{Copy-preservation lemma.} With stable source contents and valid copy/rotation primitives, the lowered program places each valid source payload at its selected destination without changing protected contents. \emph{Proof sketch.} A dependency-free destination overwrites no remaining source. Saving a source breaks the corresponding cycle without losing its bytes; restoring it completes that cycle. Isolated rotations implement the required overlapping shift within the declared union. For a general component, give each live payload and each filler piece an identity and size. The initial and target layouts have the same identity/size inventory. Stable partition and rotation order these pieces by target rank; each rotation is a byte permutation, so induction over the partition tree preserves every live piece and terminates in target order. Mapping the virtual tape to participating extents excludes protected gaps. Apply this argument to components in dependency order.\hfill$\square$

This is a proof of the abstract schedule under explicit primitive contracts, not a machine-checked proof of shaders or driver behavior. The implementation also validates emitted endpoints, uses the existing queue dependencies for shared scratch, and tests data against independent references. A changed backend primitive or access footprint requires re-establishing that refinement.

\paragraph{Repair, publication and fallback.}
Algorithm~\ref{alg:repair} combines scopes with the common planner. It is an event-driven abstraction: a wait is registered on relevant owner/capacity changes, not implemented as unrestricted polling. A failed optional forecast does not create a mandatory global pause. The runtime retains one selected target and distinguishes stale selection, a source-reader wait, scoped-fit failure and real capacity pressure.

\begin{algorithm}[H]
\caption{\textsc{Repair}: select the least restrictive applicable boundary}
\label{alg:repair}
\small
\textbf{Input:} required KV/workspace capacity and the canonical tier target.
\begin{enumerate}[leftmargin=*,label=\arabic*:,itemsep=2pt,topsep=4pt]
\item Try request-local repair, then the physical-boundary route, then full drain where applicable. Establish the chosen boundary and protected set before granting movement.
\item Run \textsc{PlanAndGrant}. If the scope cannot be proved or packed, release its private preparation and choose a broader route or await a relevant change.
\item Complete any selected CPU evacuation, settle its last source users, and transfer the required retired ranges directly into the grant.
\item Prepare and validate every participating device's copy program and publication resources before the first destructive relocation. A pre-dispatch refusal/cancellation unwinds unpublished work.
\item On each device, submit the prepared program, await its completion and publish that device's ranges/generations. After destructive copying begins, settle this protocol before reclaiming on cancellation.
\item Wait for all required device results; adopt dependent workspace/tier bindings and reissue the exact affected continuation. Restore parked owners and reopen the relevant entrance.
\item If no scope succeeds, use the existing tier policy or defer on changed blocking facts. Retire superseded optional promotions and give required capacity-releasing demotions priority over optional returns.
\end{enumerate}
\end{algorithm}

Per-device publication need not be simultaneous across GPUs. The affected continuation is held until all its required device results and dependent bindings have been adopted. Independent requests continue using unchanged bindings. A stopped unsubmitted unit retains its logical epoch, token interval and rows; repair changes physical capacity and bindings, not which tokens that unit has committed.

\paragraph{Safety invariants.}
The following assumptions define the protocol's scope. GPU access declarations include KV, activations, workspaces, transfer endpoints, argument buffers and indirect references; unknown intervals are conservatively protected by allocation or owner. All ordinary acquisition respects the registry and boundary rules. Device operations complete according to their queue dependencies, and the copy primitives satisfy the preservation lemma. Unexpected device/process failure is outside this recovery model.

\textbf{Non-interference.} A granted repair does not invalidate the declared accesses of an independent admitted operation. \emph{Proof sketch.} Protected objects are excluded from placement and the lowered destructive footprint. Selected changing sources have retired conflicting users, and the grant prevents new conflicting ordinary pins until publication. Destination reservations exclude competing allocation. Authorized evacuation readers must finish before their bytes enter destructive repair. Shared scratch conflicts are ordered by the queue, not treated as freely concurrent use. Hence every potentially conflicting access is either excluded or ordered before reuse. The protections remain live through device completion and publication, so an initially safe plan cannot become unsafe merely because an independent request is submitted.\hfill$\square$

\textbf{History and continuation consistency.} Under these invariants, a completed repair preserves committed history and gives the resumed affected continuation a consistent set of bindings. \emph{Proof sketch.} The accepted prefix is stabilized before destructive use; the copy lemma preserves its representation and required live temporary values. Destination capacity does not itself advance logical token progress. Device publication follows completed copying, and the affected multi-device continuation waits for every required result. Unsubmitted recordings are revalidated or rebuilt before use. Cancellation before destructive work releases unpublished claims; cancellation afterward waits for settlement rather than exposing a half-moved history. This proves consistency at the affected continuation's re-entry, not a global atomic switch of every request or device.\hfill$\square$

Reuse of a compute recording is an additional conditional claim: if its fixed kernels, bindings and launch geometry remain compatible, supplying the newly published origins in a protected per-execution argument frame gives the selected operands without re-recording that computation. The frame cannot be overwritten while in use. Section~\ref{sec:command-reuse} specifies that boundary; a successful placement does not make an incompatible recording valid.

\paragraph{Conditional progress and cost boundaries.}
Assume relevant issued operations and callbacks finish, scheduler service is fair, the target eventually stabilizes, and some allowed route obtains a layout and all required resources. It then has a finite prepared copy program and can publish and resume. Failed local trials do not own a permanent global pause; broader-boundary fallback and blocking-fact tracking avoid repeating an identical failed trial without new information. This is conditional progress, not a guarantee of admission under unbounded demand, completeness of the heuristic, or a starvation bound for arbitrary changing workloads. Merely widening a scope is not proof that its heuristic will find every feasible layout.

The quadratic result in Appendix~\ref{app:packing-details} applies to each captured packing instance. A complete episode adds inventory capture, source/lease validation, copy lowering, publication and waits. For $Q$ normalized moves and $E_c$ overwrite-dependency edges, constructing the graph costs $O(Q\log(Q+1)+E_c)$; a strongly connected component pass costs $O(Q+E_c)$. With $C_{\mathrm{op}}$ emitted operations, the declared-range endpoint validation costs $O((Q+C_{\mathrm{op}})\log(Q+1))$. These are per-invocation/phase bounds, not a single quadratic bound on all repair.

For one general permutation component, let $R$ count its live/filler pieces after boundary normalization and let $D_t$ be the bytes in its participating tape. Target-rank sorting has $O(\log(R+1))$ levels. Each stable partition has another $O(\log(R+1))$ levels; at one such level its disjoint subproblems rotate at most a constant multiple of their combined bytes. The resulting destination-write bound is $O(D_t\log^2(R+1))$. ID-array partition/rotation work is $O(R\log^2(R+1))$. If splitting reversals at physical extents emits $C_j$ operations for that component, their interval lookups add $O(C_j\log(R+1))$ metadata work. These are conservative component bounds, not a prediction of common write amplification. Simple copies, isolated shifts and scratch-resolved cycles avoid this general route. The cost of the complete lowerer composes the work over the component invocations it actually makes; its recursive graph work and emitted operations are not silently included in $T_{\mathrm{Pack}}$.

CPU planning work, command count, physical bytes moved and wall-clock waiting are reported separately. Shared-monitor hold time is also separate from off-monitor preparation and device waits. Neither a small asymptotic metadata bound nor a high bandwidth estimate bounds a wait for a long conflicting operation. Conversely, keeping independent submissions eligible does not prove simultaneous execution of their kernels and copies. This separation is the reason for both the percentage-based bandwidth model and the source-qualified observations in Sections~\ref{sec:relocation-results} and~\ref{sec:inference-pause-results}.

%% file: sections/appendix_execution.tex
\section{Supporting implementation details}\label{app:execution-details}
The following details document the implementation of the interfaces in Section~\ref{sec:method}; they are not additional algorithmic contributions.

\subsection{Lifetime bookkeeping for replacement storage}

An append can reuse the current arrays while they have spare capacity. Fixed GPU storage can sometimes extend into an adjacent free range. Otherwise growth requires replacement arrays. The engine must first check that old arrays, replacements and overlapping workspaces can coexist; charging only the final array size would underestimate the peak.

The difficult case is a calculation still writing the next part of the history. Copying only the prefix that was complete when growth was first planned could omit those writes. The writer must finish, and its accepted output must be included in the valid prefix, before replacement storage can become current.

There can also be calculations still reading the old arrays. Each prepared or submitted calculation therefore holds a reference that prevents its backing storage from being freed. This lifetime reference is called an allocation \emph{lease}. A lease does not make an address permanently fixed; it preserves that address only for the calculation that captured it.

Once the destination data is ready, the engine switches the current binding used by new calculations. This switch is called \emph{publication}. A binding describes the buffer, starting address, stride and accessible range. Publication does not redirect an already running reader. Old storage is reclaimed only after its last lease is released, so both copies remain charged while they coexist.

Each replacement or relocation changes an address revision, also called an address \emph{generation}. A prepared move checks that its source still has the expected identity and revision. This prevents a plan built from an earlier allocation from overwriting a newer decision. Address revision is distinct from committed token length: an array can move without acquiring any new tokens.

Cancellation or refusal during fallible preparation discards unpublished destinations and leaves the old committed prefix available. Once a destructive in-place move starts, it must settle its copying and publication before cancellation can reclaim its resources; it is not rolled back by abandoning the destination. If a transition needs several GPUs, every required destination must be obtained before the destructive group starts, and the affected continuation waits for every required device result. Preparing later work in advance is permitted within existing capacity and ordering rules, but work that needs replacement storage waits for publication.

The resulting transition has separate preparation, data-readiness, publication and retirement stages. Publication changes the binding for new work; retirement releases storage only after old users finish. A plan can therefore be feasible in its final layout yet temporarily infeasible, or have its destination prepared while the source is still writable. The engine must distinguish these states rather than treat a successful allocation or submitted copy as completion of the move.

Workspace replacement follows the same binding and lifetime discipline but not KV's history semantics. Dead temporary values need not be preserved; values still needed by unfinished work must remain accessible until that work completes or be transferred under the applicable ordering rules. A larger workspace allocation also does not make an old launch shape suitable for a new operation. Storage publication and selection of a compatible recorded computation remain distinct decisions.

\subsection{Additional recording compatibility and retention details}
The shared backend lookup indexes candidates by recording kind and immutable dispatch fingerprint rather than scanning its entire inventory. Ordinary attention retains its applicable decode or summary/reduction sequence; compiled attention groups its writer, reader and optional reduction. Quantized projections compare ordered tile pipelines, kernel revisions, dispatch geometry and fixed shader parameters (Vulkan push constants), with additional checks for conversion and scratch dependencies. Compatible compiled attention variants are selected by capacity. These indices accelerate candidate selection without replacing exact compatibility checks.

A current program can reuse its primary or immediately retained compute body without a shared-lookup search. On a hit, the recording remains pinned by the current program through the applicable lifetime. Eviction or clear removes lookup ownership, not the leases of unfinished users. Thus occupancy, live recording count, lookup hit rate and actual submitted reuse are different quantities. New copy ranges or a changed ordered secondary selection can still require a new primary while compatible compute secondaries are retained. The cache does not eliminate argument updates, host preparation or GPU computation.

The combinatorial example in Equation~\ref{eq:cohort-diversity} describes logical row layouts rather than cache keys. Lowering can map different layouts to the same projection geometry; attention or conversion may retain more of the layout. Conversely, fixed argument roots, pipeline choices and tile geometry can distinguish records even at the same total rows. A table of per-request lengths in a paged engine can likewise be mutable data rather than part of a graph key, and a padded shape can cover several logical layouts. Thus neither the logical count nor the observed secondary-cache occupancy directly measures the number of CUDA Graphs another engine needs.

A bounded trace can fit with zero evictions. Once this happens, increasing capacity cannot remove compulsory new-signature misses by eviction avoidance. Section~\ref{sec:cache-results} reports current lookup observations without treating hit counters as an independent latency ablation.

\subsection{Supporting cohort and completion details}
Entrance selection prefers eligible members absent from the immediately preceding actual cohort, when independent work fits, while preserving service to both roles. A pending decode result does not hold an independent prefill at the entrance. A confirmed decode prefix may wait for its single compatible prefill range under the mixed rule, but other independent prefill work continues. During decode-only service, the active population is sized over a GPU-count-plus-one cadence to distribute traversals, with currently eligible members admitted without waiting for the target group size. The scheduler reserves capacity for ready CPU returns as described below. Once handed off, the cohort retains its exact membership and rows through the traversal; a changed eligibility before handoff can retire an unentered entrance without altering an executing predecessor. This boundary prevents a shape optimization from changing the dependencies or ownership of already authorized work.

CPU attention and projections are decomposed into runnable numerical tasks. Dependency completion makes continuations runnable; separate completion handling and applicable compensating workers avoid blocking numerical workers on unfinished tasks. Physical completion is validated and delivered once, then resources retire under their owners. Cancellation suppresses new logical output while physical work settles.

%% file: sections/references.tex
\begingroup
\small
\raggedright

\endgroup

%% file: main.bbl
\begin{thebibliography}{99}
\setlength{\itemsep}{0pt}
\bibitem{ref2}
W. Kwon, Z. Li, S. Zhuang, Y. Sheng, L. Zheng, C. H. Yu, J. Gonzalez, H. Zhang, and I. Stoica, ``Efficient Memory Management for Large Language Model Serving with PagedAttention,'' in \emph{Proceedings of the 29th ACM Symposium on Operating Systems Principles (SOSP '23)}, 2023. doi:10.1145/3600006.3613165.

\bibitem{distserve}
Y. Zhong, S. Liu, J. Chen, J. Hu, Y. Zhu, X. Liu, X. Jin, and H. Zhang, ``DistServe: Disaggregating Prefill and Decoding for Goodput-optimized Large Language Model Serving,'' in \emph{18th USENIX Symposium on Operating Systems Design and Implementation (OSDI 24)}, 2024, pp.~193--210. \url{https://www.usenix.org/conference/osdi24/presentation/zhong-yinmin}.

\bibitem{ref5}
Y. Sheng, L. Zheng, B. Yuan, Z. Li, M. Ryabinin, B. Chen, P. Liang, C. Ré, I. Stoica, and C. Zhang, ``FlexGen: High-Throughput Generative Inference of Large Language Models with a Single GPU,'' in \emph{Proceedings of the 40th International Conference on Machine Learning (ICML 2023)}, PMLR 202, 2023, pp.~31094--31116.

\bibitem{ref6}
Y. Song, Z. Mi, H. Xie, and H. Chen, ``PowerInfer: Fast Large Language Model Serving with a Consumer-grade GPU,'' in \emph{Proceedings of the ACM SIGOPS 30th Symposium on Operating Systems Principles (SOSP '24)}, 2024, pp.~590--606. doi:10.1145/3694715.3695964.

\bibitem{d2l-kv}
A. Zhang, Z. C. Lipton, M. Li, and A. J. Smola, \emph{Dive into Deep Learning}, 2nd ed., online version 2026.11.26, 2026, Section~11.3, ``The KV Cache and Cache Reduction,'' including Section~11.3.2.1, ``Prefill vs. Decode on the Roofline,'' accessed November 29, 2026. \url{https://d2l.ai/chapter_transformers/kv-cache.html}.

\bibitem{vattention}
R. Prabhu, A. Nayak, J. Mohan, R. Ramjee and A. Panwar, ``vAttention: Dynamic Memory Management for Serving LLMs without PagedAttention,'' ASPLOS 2025, pp.~1133--1150. doi:10.1145/3669940.3707256. \url{https://arxiv.org/abs/2405.04437}.

\bibitem{ellm}
J. Xu et al., ``eLLM: Elastic Memory Management Framework for Efficient LLM Serving,'' in \emph{63rd ACM/IEEE Design Automation Conference (DAC '26)}, 2026. doi:10.1145/3770743.3804144. Version inspected: arXiv:2506.15155v2, May 6, 2026. \url{https://arxiv.org/html/2506.15155v2}.

\bibitem{elastic-kv}
S. Sivashanmugam, ``Elastic KV Cache for LLM Serving: A Working Reclamation Mechanism, and Why Chunked Prefill Already Closes the Gap,'' arXiv:2608.23658, 2026, preprint. \url{https://arxiv.org/abs/2608.23658}.

\bibitem{trtllm-kvcm2}
NVIDIA, \textquotedblleft KVCacheManagerV2: Redesigning KV Cache Management in TensorRT LLM,\textquotedblright{} TensorRT LLM 1.4.0rc7 developer documentation, accessed December 22, 2026. \url{https://nvidia.github.io/TensorRT-LLM/1.4.0rc7/blogs/tech_blog/blog35_KVCacheManagerV2_Redesigning_KV_Cache_Management_in_TensorRT-LLM.html}.

\bibitem{ref23}
X. Jiang, Y. Zhou, S. Cao, I. Stoica, and M. Yu, ``NEO: Saving GPU Memory Crisis with CPU Offloading for Online LLM Inference,'' in \emph{Proceedings of Machine Learning and Systems 7 (MLSys 2025)}, 2025. Design discussion: arXiv:2411.01142, \url{https://arxiv.org/abs/2411.01142}.

\bibitem{apex}
J. Fan, Y. Zhang, X. Li, and D. S. Nikolopoulos, ``APEX: Asynchronous Parallel CPU-GPU Execution for Online LLM Inference on Constrained GPUs,'' in \emph{2026 IEEE International Parallel and Distributed Processing Symposium (IPDPS)}, 2026. doi:10.1109/IPDPS65963.2026.00099. Scheduling discussion: arXiv:2506.03296v4, \url{https://arxiv.org/html/2506.03296v4}.

\bibitem{sglang-unified-design}
SGLang contributors, ``Unified Memory Design,'' official SGLang documentation, accessed December 22, 2026. \url{https://docs.sglang.io/docs/advanced_features/unified_memory_design}.


\bibitem{sglang-arena202611}
C. Wan, C. Li, Y. Zhuang, S. Song, S. Wang, and L. Zheng, ``Unified Memory in SGLang: One Arena for Every Token Lifetime,'' LMSYS, November 11, 2026, accessed December 22, 2026. \url{https://www.lmsys.org/blog/2026-11-11-unified-memory}.

\bibitem{sglang-floatband-code}
SGLang contributors, \textquotedblleft Unified memory band allocator,\textquotedblright{} implementation of \texttt{FloatBand.relocate\_into}, source inspected December 22, 2026, file blob \texttt{e715d424011a28e5781e6a7d997ed2cbbedf2ff4}. \url{https://github.com/sgl-project/sglang/blob/main/python/sglang/srt/mem_cache/kv/alloc/band.py}.

\bibitem{vulkan-spec}
Khronos Group, \emph{Vulkan Specification}, chapters ``Command Buffers,'' ``Resource Creation,'' ``Memory Allocation,'' and ``Copy Commands'' (including \texttt{vkGetBufferDeviceAddress}, \texttt{vkMapMemory} and buffer-copy valid-usage rule 00117), accessed December 24, 2026. \url{https://docs.vulkan.org/spec/latest/index.html}.

\bibitem{opengl-lists}
M. Segal and K. Akeley, \emph{The OpenGL Graphics System: A Specification}, version~1.2.1, April 1, 1999, Section~5.4, ``Display Lists,'' pp.~175--178. \url{https://registry.khronos.org/OpenGL/specs/gl/glspec121.pdf}.

\bibitem{cuda-graphs}
NVIDIA, ``CUDA Graphs,'' \emph{CUDA Programming Guide}, Section~4.2, official documentation, accessed November 29, 2026. \url{https://docs.nvidia.com/cuda/cuda-programming-guide/04-special-topics/cuda-graphs.html}.


\bibitem{flashinfer}
Z. Ye, L. Chen, R. Lai, W. Lin, Y. Zhang, S. Wang, T. Chen, B. Kasikci, V. Grover, A. Krishnamurthy, and L. Ceze, ``FlashInfer: Efficient and Customizable Attention Engine for LLM Inference Serving,'' in \emph{Proceedings of Machine Learning and Systems 8 (MLSys 2025)}, 2025. \url{https://arxiv.org/abs/2501.01005}.


\bibitem{vtoken}
Y. Gao, X. Yang, Y. Chen, H. Chen, Q. Lv, W. Wu and D. Li, ``vToken: Token-Level Virtualization for Reclaimable KV Caches,'' arXiv:2608.13263v1, August 13, 2026, preprint. \url{https://arxiv.org/abs/2608.13263v1}.

\bibitem{te-gemma}
NVIDIA, ``Accelerating Hugging Face Gemma Inference with Transformer Engine,'' \emph{Transformer Engine 2.15.0 User Guide}, Optimization~2, accessed November 29, 2026. \url{https://docs.nvidia.com/deeplearning/transformer-engine-releases/release-2.15/user-guide/examples/te_gemma/tutorial_generation_gemma_with_te.html}.

\bibitem{trtllm-workspace}
NVIDIA, \textquotedblleft Performance Analysis,\textquotedblright{} TensorRT LLM 1.4.0rc2 developer documentation, Workspace Reclamation, accessed December 22, 2026. \url{https://nvidia.github.io/TensorRT-LLM/1.4.0rc2/developer-guide/perf-analysis.html}.

\bibitem{vllm-graphs-design}
vLLM contributors, ``CUDA Graphs,'' official vLLM V1 design documentation, full/piecewise capture, execution descriptors and runtime dispatch, accessed December 4, 2026. \url{https://docs.vllm.ai/en/latest/design/cuda_graphs/}.



\bibitem{ref22}
S. Na, G. Jeong, B. H. Ahn, A. Jezghani, J. Young, C. J. Hughes, T. Krishna, and H. Kim, ``FlexInfer: Flexible LLM Inference with CPU Computations,'' in \emph{Proceedings of Machine Learning and Systems 7 (MLSys 2025)}, 2025.

\bibitem{dualpace}
Y. Lin, K. Wu, and K. Chow, \textquotedblleft DualPace: Decoupled Scheduling and Cooperative GPU--CPU Decoding for LLM Serving,\textquotedblright{} arXiv:2610.33501, 2026. \url{https://arxiv.org/abs/2610.33501}.

\bibitem{loongserve}
B. Wu, S. Liu, Y. Zhong, P. Sun, X. Liu, and X. Jin, \textquotedblleft LoongServe: Efficiently Serving Long-Context Large Language Models with Elastic Sequence Parallelism,\textquotedblright{} arXiv:2404.09526, 2024. \url{https://arxiv.org/abs/2404.09526}.

\bibitem{hetis}
Z. Mo, J. Liao, H. Xu, Z. Zhou, and C. Xu, \textquotedblleft Hetis: Serving LLMs in Heterogeneous GPU Clusters with Fine-grained and Dynamic Parallelism,\textquotedblright{} arXiv:2509.08309, 2025. \url{https://arxiv.org/abs/2509.08309}.

\bibitem{remp}
H. Yuan, K. Zheng, Y. Bai, Y. Zhang, Y. Zhang, B. Wu, X. Gao, and D. Cheng, \textquotedblleft ReMP: Low-Downtime Runtime Model-Parallelism Reconfiguration for LLM Serving,\textquotedblright{} arXiv:2606.18741, 2026. \url{https://arxiv.org/abs/2606.18741}.

\bibitem{ref25}
Y. Xiong, H. Wu, C. Shao, Z. Wang, R. Zhang, Y. Guo, J. Zhao, K. Zhang, and Z. Pan, ``LayerKV: Optimizing Large Language Model Serving with Layer-wise KV Cache Management,'' arXiv:2410.00428, 2024.

\bibitem{ref12}
Z. Zhang, Y. Sheng, T. Zhou, T. Chen, L. Zheng, R. Cai, Z. Song, Y. Tian, C. Ré, C. Barrett, Z. Wang, and B. Chen, ``H2O: Heavy-Hitter Oracle for Efficient Generative Inference of Large Language Models,'' in \emph{Advances in Neural Information Processing Systems 36 (NeurIPS 2023)}, 2023.

\bibitem{ref13}
Z. Liu, A. Desai, F. Liao, W. Wang, V. Xie, Z. Xu, A. Kyrillidis, and A. Shrivastava, ``Scissorhands: Exploiting the Persistence of Importance Hypothesis for LLM KV Cache Compression at Test Time,'' in \emph{Advances in Neural Information Processing Systems 36 (NeurIPS 2023)}, 2023, pp.~52342--52364.

\bibitem{ref14}
Z. Liu, J. Yuan, H. Jin, S. Zhong, Z. Xu, V. Braverman, B. Chen, and X. Hu, ``KIVI: A Tuning-Free Asymmetric 2bit Quantization for KV Cache,'' in \emph{Proceedings of the 41st International Conference on Machine Learning (ICML 2024)}, PMLR 235, 2024, pp.~32332--32344.

\bibitem{vtensor}
J. Xu, R. Zhang, C. Guo, W. Hu, Z. Liu, F. Wu, Y. Feng, S. Sun, C. Shao, Y. Guo, J. Zhao, K. Zhang, M. Guo and J. Leng, ``vTensor: Flexible Virtual Tensor Management for Efficient LLM Serving,'' arXiv:2407.15309, 2024. \url{https://arxiv.org/abs/2407.15309}.

\bibitem{gmlake}
C. Guo, R. Zhang, J. Xu, J. Leng, Z. Liu, Z. Huang, M. Guo, H. Wu, S. Zhao, J. Zhao and K. Zhang, ``GMLake: Efficient and Transparent GPU Memory Defragmentation for Large-scale DNN Training with Virtual Memory Stitching,'' in \emph{ASPLOS '24}, vol.~2, 2024. doi:10.1145/3620665.3640423. \url{https://arxiv.org/abs/2401.08156}.

\bibitem{prism}
S. Yu et al., ``Prism: Cost-Efficient Multi-LLM Serving via GPU Memory Ballooning,'' in \emph{20th USENIX Symposium on Operating Systems Design and Implementation (OSDI 26)}, 2026, pp.~75--93. \url{https://www.usenix.org/conference/osdi26/presentation/yu-shan}.

\bibitem{tidecache}
J. Luo, X. Yao, S. Yang, Z. Liu, S. Han and Q. Hu, ``TideCache: Efficient Hybrid LLM Serving with Transparent Cache Management and Layer-Wise Streaming,'' arXiv:2611.26619v1, November 19, 2026, preprint. \url{https://arxiv.org/abs/2611.26619v1}.

\bibitem{baker-coffman-compaction}
B. S. Baker and E. G. Coffman, Jr., ``Insertion and Compaction Algorithms in Sequentially Allocated Storage,'' \emph{SIAM Journal on Computing}, vol.~13, no.~3, 1984. doi:10.1137/0213037.

\bibitem{spoonhower-gc}
D. Spoonhower, G. E. Blelloch, and R. Harper, ``Using Page Residency to Balance Tradeoffs in Tracing Garbage Collection,'' in \emph{Proceedings of the First International Conference on Virtual Execution Environments (VEE '05)}, 2005. doi:10.1145/1064979.1064989.

\bibitem{compactgpu}
M. Springer and H. Masuhara, ``Massively Parallel GPU Memory Compaction,'' in \emph{Proceedings of the ACM SIGPLAN International Symposium on Memory Management (ISMM 2019)}, 2019, pp.~14--26. doi:10.1145/3315573.3329979. \url{https://prg.comp.isct.ac.jp/papers/pdf/ismm2019.pdf}.

\bibitem{vma}
AMD GPUOpen, \emph{Vulkan Memory Allocator Documentation}, sections ``Defragmentation'' and ``Memory Mapping,'' accessed December 23, 2026. \url{https://gpuopen-librariesandsdks.github.io/VulkanMemoryAllocator/html/}.

\bibitem{burns-inplace}
R. Burns, L. Stockmeyer, and D. D. E. Long, ``In-place reconstruction of version differences,'' \emph{IEEE Trans. Knowl. Data Eng.}, vol. 15, no. 4, pp. 973--984, 2003, doi: \href{https://doi.org/10.1109/TKDE.2003.1209013}{10.1109/TKDE.2003.1209013}.

\bibitem{hofmann-runger}
M. Hofmann and G. R\"unger, ``An in-place algorithm for irregular all-to-all communication with limited memory,'' in \emph{Recent Advances in the Message Passing Interface (EuroMPI 2010)}, LNCS, vol.~6305, Springer, 2010, pp.~113--121, doi: \href{https://doi.org/10.1007/978-3-642-15646-5_12}{10.1007/978-3-642-15646-5\_12}.

\bibitem{fich-permute}
F. E. Fich, J. I. Munro, and P. V. Poblete, ``Permuting in place,'' \emph{SIAM J. Comput.}, vol.~24, no.~2, pp.~266--278, 1995, doi: \href{https://doi.org/10.1137/S0097539792238649}{10.1137/S0097539792238649}.

\bibitem{tpp}
H. Al Maruf, H. Wang, A. Dhanotia, J. Weiner, N. Agarwal, P. Bhattacharya, C. Petersen, M. Chowdhury, S. Kanaujia, and P. Chauhan, \textquotedblleft TPP: Transparent Page Placement for CXL-Enabled Tiered-Memory,\textquotedblright{} in \emph{Proceedings of the 28th ACM International Conference on Architectural Support for Programming Languages and Operating Systems (ASPLOS '23)}, vol.~3, pp.~742--755, 2023. \url{https://arxiv.org/abs/2206.02878}.

\bibitem{naor-history}
M. Naor and V. Teague, \textquotedblleft Anti-persistence: History Independent Data Structures,\textquotedblright{} in \emph{Proceedings of the 33rd Annual ACM Symposium on Theory of Computing (STOC '01)}, 2001. doi:10.1145/380752.380844.


\bibitem{foundry}
X. Liu, Y. Wu, Y. Yao, D. Zhuo, I. Stoica and Z. M. Mao, ``Foundry: Template-Based CUDA Graph Context Materialization for Fast LLM Serving Cold Start,'' arXiv:2604.06664, 2026. \url{https://arxiv.org/abs/2604.06664}.

\bibitem{ref1}
G.-I. Yu, J. S. Jeong, G.-W. Kim, S. Kim, and B.-G. Chun, ``Orca: A Distributed Serving System for Transformer-Based Generative Models,'' in \emph{16th USENIX Symposium on Operating Systems Design and Implementation (OSDI 22)}, 2022, pp.~521--538.

\bibitem{ref3}
A. Agrawal, N. Kedia, A. Panwar, J. Mohan, N. Kwatra, B. S. Gulavani, A. Tumanov, and R. Ramjee, ``Taming Throughput-Latency Tradeoff in LLM Inference with Sarathi-Serve,'' in \emph{18th USENIX Symposium on Operating Systems Design and Implementation (OSDI 24)}, 2024, pp.~117--134.

\bibitem{ref4}
L. Zheng, L. Yin, Z. Xie, C. Sun, J. Huang, C. H. Yu, S. Cao, C. Kozyrakis, I. Stoica, J. E. Gonzalez, C. Barrett, and Y. Sheng, ``SGLang: Efficient Execution of Structured Language Model Programs,'' in \emph{Advances in Neural Information Processing Systems 37 (NeurIPS 2024)}, 2024, pp.~62557--62583. doi:10.52202/079017-2000.

\bibitem{ref11}
T. Xu, L. Xue, Z. Lu, J. Deng, H. Xiao, Y. Jiang, C. He, M. Sandor, L. Xu and L. Mai, ``BatchGen: An Architecture for Scalable and Efficient Batch Inference,'' in \emph{20th USENIX Symposium on Operating Systems Design and Implementation (OSDI 26)}, 2026, pp.~1125--1141. \url{https://www.usenix.org/conference/osdi26/presentation/xu-tairan}.

\bibitem{ref20}
P. Jaillet, J. Jiang, K. Mellou, M. Molinaro, C. Podimata, and Z. Zhou, ``Online Scheduling for LLM Inference with KV Cache Constraints,'' arXiv:2502.07115, 2025, revised 2026.

\bibitem{ref21}
R. Ao, G. Luo, D. Simchi-Levi, and X. Wang, ``Optimizing LLM Inference: Fluid-Guided Online Scheduling with Memory Constraints,'' arXiv:2504.11320, 2025, revised 2026.

\bibitem{ref7}
ggml-org, ``llama.cpp,'' open-source inference engine. \url{https://github.com/ggml-org/llama.cpp}. Exact benchmark revision is recorded per experiment.


\bibitem{ref8}
A. Borzunov, D. Baranchuk, T. Dettmers, M. Riabinin, Y. Belkada, A. Chumachenko, P. Samygin, and C. Raffel, ``Petals: Collaborative Inference and Fine-tuning of Large Models,'' in \emph{Proceedings of the 61st Annual Meeting of the Association for Computational Linguistics, System Demonstrations}, 2023, pp.~558--568. doi:10.18653/v1/2023.acl-demo.54.

\bibitem{ref28}
T. Dettmers, M. Lewis, Y. Belkada, and L. Zettlemoyer, ``LLM.int8(): 8-bit Matrix Multiplication for Transformers at Scale,'' in \emph{Advances in Neural Information Processing Systems 35 (NeurIPS 2022)}, 2022.

\bibitem{ref29}
G. Xiao, J. Lin, M. Seznec, H. Wu, J. Demouth, and S. Han, ``SmoothQuant: Accurate and Efficient Post-Training Quantization for Large Language Models,'' in \emph{Proceedings of the 40th International Conference on Machine Learning (ICML 2023)}, PMLR 202, 2023, pp.~38087--38099.

\bibitem{ref30}
Z. Yao, R. Y. Aminabadi, M. Zhang, X. Wu, C. Li, and Y. He, ``ZeroQuant: Efficient and Affordable Post-Training Quantization for Large-Scale Transformers,'' in \emph{Advances in Neural Information Processing Systems 35 (NeurIPS 2022)}, 2022. doi:10.52202/068431-1970.

\bibitem{ref27}
H. Ootomo, K. Ozaki, and R. Yokota, ``DGEMM on integer matrix multiplication unit,'' \emph{The International Journal of High Performance Computing Applications}, 2024. doi:10.1177/10943420241239588.

\bibitem{qwen3-report}
A. Yang et al., ``Qwen3 Technical Report,'' arXiv:2505.09388, 2025. \url{https://arxiv.org/abs/2505.09388}.














\bibitem{sarathi-original}
A. Agrawal, A. Panwar, J. Mohan, N. Kwatra, B. S. Gulavani, and R. Ramjee, ``SARATHI: Efficient LLM Inference by Piggybacking Decodes with Chunked Prefills,'' arXiv:2308.16369, 2023. \url{https://arxiv.org/abs/2308.16369}.

\bibitem{omniserve}
Z. Mo, J. Chen, H. Xu, and C. Xu, ``Serving Hybrid LLM Loads with SLO Guarantees Using CPU-GPU Attention Piggybacking,'' \emph{Proc. ACM Manag. Data}, vol. 4, no. 3, article 230, 2026. doi:10.1145/3802107. \url{https://arxiv.org/abs/2603.12831}.

\bibitem{legion}
M. Bauer, S. Treichler, E. Slaughter, and A. Aiken, ``Legion: Expressing Locality and Independence with Logical Regions,'' in \emph{SC}, 2012. doi:10.1109/SC.2012.71.


\bibitem{shibata-interval-relocation}
N. Shibata, \textquotedblleft Compressed Planning for In-Place Interval Relocation: Unit Write Amplification and Bounded-Scratch Parallelism,\textquotedblright{} arXiv:2612.41375, December 2026. \url{https://arxiv.org/abs/2612.41375}.

\end{thebibliography}
